\documentclass[aps,10pt,pra,twocolumn,superscriptaddress,floatfix]{revtex4-2}
\usepackage{appendix}
\usepackage{graphicx}
\usepackage{braket}
\usepackage{amssymb}
\usepackage{makecell}
\usepackage{float}
\usepackage{amsmath}
\usepackage{amsthm}
\usepackage{diagbox}
\usepackage{threeparttable}
\usepackage{bm}
\usepackage[colorlinks,
linkcolor=blue,      
anchorcolor=pink, 
citecolor=brown]{hyperref}
\usepackage{color,xcolor}
\usepackage{subfigure}
 \usepackage{algpseudocode}
\usepackage{soul}
\usepackage{algorithm}
\usepackage{algorithmicx}
 \usepackage{lineno}
\usepackage{soul,xcolor}
\usepackage{color}
\usepackage{multirow}
\usepackage{hhline}
\usepackage{booktabs}
\usepackage{array}

\usepackage{rotating}
\usepackage{tabularray}
\usepackage{placeins}
\usepackage{listings}
\usepackage{xcolor}
\definecolor{codegreen}{rgb}{0,0.6,0}
\definecolor{codegray}{rgb}{0.5,0.5,0.5}
\definecolor{codepurple}{rgb}{0.58,0,0.82}
\definecolor{backcolor}{rgb}{0.95,0.95,0.92}
\definecolor{lstmerrorbg}{HTML}{F8E4DF}
\definecolor{iqmlimprovedbg}{HTML}{E3F1EA}
\definecolor{gainbg}{HTML}{EEF3F8}

\lstdefinestyle{mystyle}{
    backgroundcolor=\color{backcolor},   
    commentstyle=\color{codegreen},
    keywordstyle=\color{magenta},
    numberstyle=\tiny\color{codegray},
    stringstyle=\color{codepurple},
    basicstyle=\ttfamily\footnotesize,
    breakatwhitespace=false,         
    breaklines=true,                 
    captionpos=b,                    
    keepspaces=true,                 
    numbers=left,                    
    numbersep=5pt,                  
    showspaces=false,                
    showstringspaces=false,
    showtabs=false,                  
    tabsize=2
}

\renewcommand{\thetable}{\arabic{table}}

\newcommand{\mainwidefigwidth}{0.92\textwidth}

\hypersetup{pdftitle={Interactive Quantum Machine Learning with Recurrence-Regulated Entanglement},
  pdfauthor={Tailong Xiao, Xiaoyang Deng, Jingkun Liu, Yiwei Sun, Yi Yang, Hao Xiong, Jianping Fan, Guihua Zeng}}

\begin{document}

\title{Interactive Quantum Machine Learning with Recurrence-Regulated Entanglement}

\author{Tailong Xiao}
\email{tailong\_shaw@sjtu.edu.cn}
\affiliation
{State Key Laboratory of Photonics and Communications, and Institute for Quantum Sensing and Information Processing, Shanghai Jiao Tong University, Shanghai 200240, China
}
\affiliation{Hefei National Laboratory, Hefei 230088, China}
\affiliation{Shanghai Research Center for Quantum Sciences, Shanghai 201315, China}

\author{Xiaoyang Deng}
\affiliation
{State Key Laboratory of Photonics and Communications, and Institute for Quantum Sensing and Information Processing, Shanghai Jiao Tong University, Shanghai 200240, China
}

\author{Jingkun Liu}
\affiliation{School of Physics and Astronomy, Shanghai Jiao Tong University, Shanghai 200240, China}

\author{Yiwei Sun}
\affiliation{State Grid Shandong Electric Power Research Institute, Jinan 250001, China}
\author{Yi Yang}
\affiliation{State Grid Shandong Electric Power Research Institute, Jinan 250001, China}

\author{Hao Xiong}
\affiliation{Artificial Intelligence Innovation and
Incubation Institute, Fudan University, Shanghai 201203, China}%

\author{Jianping Fan}
\affiliation{AI Lab, Lenovo Research, Beijing 100085, China}
\affiliation{Institute of Trustworthy Embodied Artificial Intelligence, Fudan University, Shanghai 200433, China}

\author{Guihua Zeng}%
\affiliation
{State Key Laboratory of Photonics and Communications, and Institute for Quantum Sensing and Information Processing, Shanghai Jiao Tong University, Shanghai 200240, China
}
\affiliation{Hefei National Laboratory, Hefei 230088, China}
\affiliation{Shanghai Research Center for Quantum Sciences, Shanghai 201315, China}

\date{\today}

\begin{abstract}
Quantum machine learning offers a route to learning models that exploit quantum superposition and entanglement, but its practical scalability is hindered by barren plateaus, limited coherence times, and the high training cost of parameterized quantum circuits. Here we introduce an interactive quantum machine learning framework that couples recurrent neural networks with parameterized quantum circuits through data encoding, circuit control, and objective design. Multimodal classical inputs are serialized and processed by recurrent networks to generate latent control variables, which are then mapped to the parameters of consecutive quantum layers. This recurrent control transfers temporal memory correlations into the quantum circuit and regulates entanglement growth without imposing a predefined control rule. We quantify this mechanism using two physical diagnostics: the adjacent-layer parameter correlation approaches unity under recurrent control, while the half-chain entanglement entropy grows in a regulated rather than saturated manner. The framework supports both classical data and quantum-state inputs, and we demonstrate its applicability to nonlinear forecasting, sequence-to-sequence translation, and quantum ground-state estimation. These results establish recurrent quantum control as a trainability-aware route to programmable quantum feature maps for hybrid learning.
\end{abstract}
\maketitle

\section*{Introduction}
Artificial intelligence (AI) has achieved remarkable success across domains ranging from scientific discovery to industrial applications \cite{lecun2015deep}. Quantum machine learning (QML), by exploiting quantum superposition and entanglement, has the potential to enhance classical machine learning in terms of training speed, sample efficiency, and robustness \cite{huang2021information, huang2022quantum, li2024blind, xiao2023practical, xiao2024quantum, liu2021rigorous,xu2025toward, ren2022experimental, banchi2021generalization, banchi2024statistical}. Current QML algorithms in the noisy intermediate-scale quantum (NISQ) era are primarily based on parameterized quantum circuits (PQCs), whose training resources depend on circuit evaluations, measurement precision, and the gradient estimator. Under specified assumptions on the circuit, cost function, depth, and initialization, parameter gradients can concentrate near zero with variance decreasing exponentially with qubit number, a phenomenon known as a barren plateau \cite{mcclean2018barren, larocca2025barren,cerezo2021cost}. These assumptions determine whether a given model exhibits this behavior. This presents a major obstacle to the practical deployment of large-scale QML algorithms \cite{li2025pitfalls}.

Several approaches have been proposed to mitigate this training bottleneck. One direction is to develop new paradigms of QML, such as quantum automated learning machines, which avoid explicit gradient calculation by leveraging the intrinsic time evolution of quantum dynamics for circuit optimization \cite{lopez2023self, ye2025quantum}. Another promising strategy is to integrate classical AI into QML, using machine learning to generate or optimize quantum parameters \cite{miao2024neural, cheng2024quantum}. Neural-network-encoded variational quantum algorithms (NN-encoded VQAs) employ feed-forward parameter generators \cite{miao2024neural}, while TensorHyper-VQC uses a tensor-train-guided hypernetwork \cite{qi2026tensorhyper}. TITAN instead selects parameters through adaptive freezing \cite{peng2025titan}. Our interactive quantum machine learning (IQML) framework introduces an explicit recurrent-memory pathway: gated hidden and cell states propagate information across the input or circuit-layer coordinate, and a shared map converts the resulting trajectory into quantum controls. This design complements tensorized angle generation, as tested below. Quantum measurement and concentration limitations remain relevant to these hybrid approaches \cite{huang2023post, thanasilp2024exponential}.

When longer input sequences are mapped to additional quantum layers, finite gate fidelity and limited coherence times constrain the useful circuit depth \cite{StilckFranca2021Limitations, Dalton2024Quantifying}. Thermalization and information scrambling also motivate studying the quantum state under sequential control \cite{Gherardini2021Thermalization, Dowling2024Operational}. Quantum reservoir computing addresses part of this problem by replacing trainable PQCs with fixed quantum dynamics and a classical readout, thereby avoiding explicit quantum-parameter optimization \cite{hu2024overcoming, kornjavca2024large}. However, this stability comes by sacrificing the programmability and task-adaptive expressivity that motivate the use of PQCs.
 The central challenge is therefore to keep the programmability of PQCs while making them trainable on large or structured inputs.

In this work, we propose an IQML framework that couples PQCs with recurrent neural networks (RNNs) at the levels of data encoding, network architecture, and loss-function optimization. Previous studies have explored quantum recurrent architectures and quantum--classical adaptive gates for sequence modeling \cite{nikoloska2023timewarping}. In contrast, IQML uses the recurrent network to generate the quantum-control parameters themselves. Structured inputs are first serialized and passed through an RNN. The resulting hidden-state trajectory is then mapped onto the programmable parameters of the PQC. In this way, each recurrent cell supplies the parameters of one quantum layer. The RNN learns a task-dependent control trajectory, while the PQC acts as a quantum feature module whose measured observables enter the loss.

The defining mechanism of IQML is adaptive inter-layer correlation. Each recurrent cell carries memory of preceding inputs, which is the basis of the success of recurrent models in sequence learning \cite{Graves2013Speech,Hochreiter1997Long}. By mapping the hidden-state trajectory to successive quantum layers, IQML transfers this memory structure into the PQC parameter space. The recurrent parameterization shapes the angle distribution and its cross-layer dependence. In the tested deep-circuit initialization ensembles, it produces lower mean half-chain entanglement than the native parameter-matched feed-forward generator. At 16 qubits and 64 layers, removing cross-layer dependence while preserving layer-block marginals in distribution increases entropy and reduces angle-gradient variance. This control shows that cross-layer structure contributes to gradient retention. In contrast to correlation-informed qubit permutations~\cite{tkachenko2021correlation} or prescribed correlations between gate layers~\cite{volkoff2021large}, IQML learns its inter-layer parameter correlation end to end from the task loss. The architecture prescribes the memory pathway, while training determines the generated correlations. In the tested native initialization ensembles, the recurrent generator shows slower decay of quantum-angle gradient variance with increasing qubit number at 32, 48, and 64 layers than the parameter-matched feed-forward generator.

We make this mechanism physically transparent using two diagnostics. The first is the adjacent-layer parameter correlation coefficient \(r_\ell\), which measures the correlation between neighboring quantum layers. In the reported circuits driven by long short-term memory (LSTM) networks on nonlinear autoregressive moving-average (NARMA) tasks, \(r_\ell\) approaches unity, whereas direct-input encoding produces nearly uncorrelated parameters across layers. The second is the half-chain entanglement entropy \(S_{\mathrm{half}}\), which tracks how entanglement builds up along the circuit. Under recurrent control, the NARMA entropy grows in a regulated manner and remains below saturation. These diagnostics play different roles: parameter correlation is associated with predictive performance, whereas the entropy fraction records state structure and is not an independent predictor of accuracy. Together, they show that IQML does not simply maximize entanglement. Direct gradient-variance and training-trajectory measurements further test the connection between recurrent control, entanglement, and trainability \cite{ortiz2021entanglement}.

Through the RNN encoder, IQML can process structured classical inputs similar to those used in modern sequence and multimodal learning. The PQC then provides a quantum inference layer that can exploit entanglement and other quantum resources to capture fine-grained correlations \cite{Laskar2025Entanglement, Chen2020Temporal, Schuld2021Machine, Ivaki2025Dynamical, Moore2024MatrixProduct,Bremner2011ClassicalCollapse}. We demonstrate this idea in nonlinear forecasting, sequence-to-sequence translation, and quantum ground-state estimation. The same principle also applies when the learning objective is quantum. In the ground-state task, the circuit-layer index acts as the recurrent coordinate, and the adaptive inter-layer correlation is driven by a structured input sequence. This suggests that IQML may be extended to quantum-data settings, where states generated by quantum sensors or transducers are directly processed by PQCs. Our benchmarks show gains in nonlinear forecasting, translation, and deep-circuit optimization, while gradient and entanglement diagnostics support the role of recurrent parameter correlations.

\section*{Results}

\subsection*{Interactive Quantum Machine Learning Framework}

The central design principle of IQML is to replace the independently optimized parameter vector of a deep PQC with a structured sequence generated by a classical recurrent network. In general, this generator can be any RNN that produces a hidden-state trajectory with memory of preceding inputs. In the experiments, we instantiate it with LSTM cells for their gated handling of long sequential dependencies.

\begin{figure*}[!t]
    \centering
    \includegraphics[width=\mainwidefigwidth]{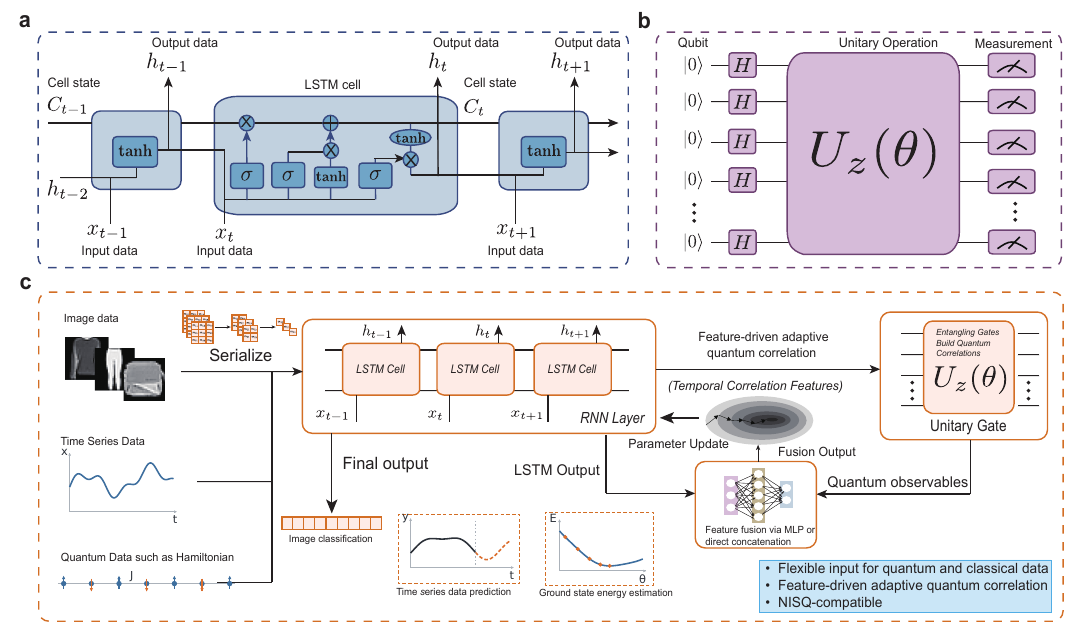}
    \caption{Main architectural design of interactive quantum machine learning. (a) Long short-term memory network (LSTM), a recurrent neural network (RNN). (b) Parameterized quantum circuits (PQCs). HE denotes the hardware-efficient family; the IQP label denotes the layered IQP-inspired diagonal-block family defined in Supplementary Note~\ref{supp-app:circuit_families}. (c) Interactive quantum machine learning (IQML), in which recurrent hidden states $\mathbf{H}$ generate the parameters $\boldsymbol{\theta}$ of consecutive PQC layers. A fusion multilayer perceptron (MLP) combines the classical output and measured quantum observables and is optimized jointly with the recurrent encoder. Arrows indicate information flow and parameter updates; NISQ denotes noisy intermediate-scale quantum devices. The time-series, spin-chain, forecasting, and energy-minimization insets in panel (c) are schematic illustrations rendered from explicit mathematical functions and geometric primitives. The Python drawing code was prepared with OpenAI Codex assistance; no image-generation model was used. The clothing images are from Fashion-MNIST~\cite{xiao2017fashionmnist} (\copyright\ 2017 Zalando SE), used under the MIT License.}
    \label{fig:iqml_architecture}
\end{figure*}

\noindent \textbf{Architecture.} 
Consider a classical dataset $\{\mathbf{x}_i,\mathbf{y}_i\}_{i=1}^M$ with input sequences $\mathbf{x}_i$ and label vectors $\mathbf{y}_i$. The IQML model (Fig.~\ref{fig:iqml_architecture}) processes each sample through three coupled stages, comprising recurrent encoding, quantum feature extraction, and classical--quantum fusion.

In the first stage, the LSTM instance of the recurrent generator encodes the input sequence into a hidden-state trajectory,
\begin{equation}
(\mathbf{h}_i^1,\mathbf{h}_i^2,\ldots,\mathbf{h}_i^L)
=
\mathrm{LSTM}\!\left(
\mathbf{x}_i^1,\mathbf{x}_i^2,\ldots,\mathbf{x}_i^L;
\{\mathbf{c}_t\},\{\mathbf{h}_t\}
\right),
\end{equation}
where $L$ denotes the sequence length, $\mathbf{h}_t\in\mathbb{R}^d$ is the hidden state, and $\mathbf{c}_t\in\mathbb{R}^d$ is the LSTM cell state that stores gated memory of preceding inputs. The final hidden state $\mathbf{h}_L$ yields a classical prediction $\hat{\mathbf{y}}_{\mathrm{cls}}$ through a linear readout head.

We use $\mathbf{h}_t$, rather than $\mathbf{c}_t$, to generate the quantum-control angles. The cell state is an internal memory channel that preserves information over long time scales, whereas $\mathbf{h}_t$ is the output-gated representation exposed to downstream modules. Coupling the PQC to $\mathbf{h}_t$ therefore uses the task-relevant recurrent feature without directly constraining the memory-storage state.

In the second stage, a parameter generator maps the hidden-state sequence to the PQC angles. Rotation angles can take any real value; a bounded map is a modeling choice rather than a condition for valid quantum gates. Our default generator applies a bounded nonlinearity,
\begin{equation}
\label{eq:param_encoding}
\boldsymbol{\theta}_t
=
s\,
\tanh\!\left(
\mathbf{W}_{\mathrm{q}}\mathbf{h}_t
+
\mathbf{b}_{\mathrm{q}}
\right),
\end{equation}
where $\mathbf{W}_{\mathrm{q}}$ and $\mathbf{b}_{\mathrm{q}}$ are learnable weights shared across time steps and the scale $s$ sets the angular range, bounding each angle to $(-s,s)$; we use $s=\pi$ by default to span the full rotation circle. This choice is not unique. The affine projection can be replaced by a deterministic normalization before angular scaling. In all variants the recurrent or patch-token structure of $\mathbf{h}_t$ induces correlations across successive layers. Starting from the initial state $\rho_0=\ket{0^N}\!\bra{0^N}$ on $N$ qubits, the $L$-layer PQC produces
\begin{equation}
\label{eq:state_evolution}
\rho_L
=
U_L(\boldsymbol{\theta}_L)
\cdots
U_1(\boldsymbol{\theta}_1)\,
\rho_0\,
U_1^\dagger(\boldsymbol{\theta}_1)
\cdots
U_L^\dagger(\boldsymbol{\theta}_L).
\end{equation}
A set of observables $\{O_\nu\}$ is measured on the output state to extract quantum features,
\begin{equation}
\hat{y}_{\mathrm{q},\nu}
=
\mathrm{Tr}(O_\nu\,\rho_L).
\end{equation}

In the third stage, a fusion network combines the classical and quantum predictions,
\begin{equation}
\label{eq:fusion}
\hat{\mathbf{y}}_{\mathrm{final}}
=
f_{\mathrm{fusion}}\!\left(
\left[
\hat{\mathbf{y}}_{\mathrm{cls}}
\parallel
\hat{\mathbf{y}}_{\mathrm{q}}
\right]
\right),
\end{equation}
where $f_{\mathrm{fusion}}$ is a multilayer perceptron (MLP) and $\parallel$ denotes concatenation. For scalar regression, the minibatch loss is
\begin{equation}
\label{eq:total_loss}
\mathcal{L}
=
\frac{1}{|\mathcal{B}|}
\sum_{i=1}^{|\mathcal{B}|}
\left(
\mathbf{y}_i
-
\hat{\mathbf{y}}_{\mathrm{final},i}
\right)^2.
\end{equation}
The fusion MLP's weights and biases, the classical readout, the LSTM parameters, and the learnable angle projection are optimized jointly from this final prediction loss. In NARMA, a single Adam update acts on the complete parameter tree at each minibatch; the fusion network has no separate pretraining or loss. IQML trains a recurrent controller whose outputs specify successive quantum-layer parameters. Shared weights and propagated hidden states couple these parameters through an explicit memory pathway. Joint optimization adapts this coupling to the task objective, making recurrent memory a structural prior for quantum control. In statevector simulations, derivatives of the quantum observables with respect to the generated angles are obtained by automatic differentiation. On quantum hardware, the quantum device remains in the training loop to evaluate circuit outputs and their sensitivities to the generated angles, for example by parameter-shift or other suitable gradient estimators. The classical recurrent weights are then updated through the remaining chain-rule factors.

\noindent\textbf{Recurrently Constrained Quantum Feature Map.}
The architecture defines a family of recurrently generated quantum-control trajectories. For an input sequence $\mathbf{x}$, the encoder produces $\mathbf{H}(\mathbf{x})=(\mathbf{h}_1,\ldots,\mathbf{h}_L)$, and the angle map of Eq.~(\ref{eq:param_encoding}) converts it into circuit parameters. Denoting the generator by $G_\phi$, with $\phi=\{W_{\mathrm{LSTM}},\mathbf{W}_{\mathrm{q}},\mathbf{b}_{\mathrm{q}}\}$ for this default map, gives
\begin{equation}
\boldsymbol{\Theta}(\mathbf{x})
=
G_\phi[\mathbf{H}(\mathbf{x})]
=
\left(
\boldsymbol{\theta}_1,\ldots,\boldsymbol{\theta}_L
\right).
\label{eq:iqml_parameter_trajectory}
\end{equation}
A directly parameterized PQC can treat $\boldsymbol{\Theta}\in\mathbb{R}^{L d_\theta}$ as independent angles, where $d_\theta$ is the number of angles per layer. For fixed generator weights, IQML produces the input-dependent set
\begin{equation}
\mathcal{M}_{\phi}
=
\left\{
\boldsymbol{\Theta}
\;\middle|\;
\boldsymbol{\Theta}
=
G_\phi[\mathbf{H}(\mathbf{x})],
\;
\mathbf{x}\in\mathcal{X}
\right\}.
\label{eq:iqml_parameter_manifold}
\end{equation}
This input-dependent set changes with the generator weights, distinguishing it from a fixed analytic parameter-correlation rule~\cite{volkoff2021large}.
With $\boldsymbol{\Theta}(\mathbf{x})\in\mathcal{M}_\phi$, the output state $\rho_L(\mathbf{x})$ of Eq.~(\ref{eq:state_evolution}) defines an observable-valued nonlinear feature map
\begin{equation}
\mathbf{z}_{q}(\mathbf{x})
=
\left[
\mathrm{Tr}(O_1\rho_L),
\ldots,
\mathrm{Tr}(O_m\rho_L)
\right],
\label{eq:iqml_quantum_feature_map}
\end{equation}
which the fusion network of Eq.~(\ref{eq:fusion}) combines with the classical prediction derived from $\mathbf{h}_L$. The PQC supplies an additional nonlinear observable channel whose control parameters inherit temporal or layer-wise memory.

\noindent\textbf{Gradient Flow and Trainability.}
Barren-plateau statements concern gradient concentration under a specified circuit, cost function, and sampling ensemble, often characterized by exponentially decreasing gradient variance with qubit number \cite{mcclean2018barren,larocca2025barren,cerezo2021cost}. We therefore evaluate gradient variance directly, separately from final-loss comparisons.

IQML changes the parameterization by optimizing shared generator weights $\phi$. This couples angle updates across layers, but the resulting gradient magnitudes depend on both the circuit sensitivity and the generator Jacobian. Because the LSTM also contributes to the classical prediction in Eq.~(\ref{eq:fusion}), its full gradient contains two paths:
\begin{equation}
\begin{aligned}
\frac{\partial \mathcal{L}}{\partial W_{\mathrm{LSTM}}}
&=
\left.\frac{\partial \mathcal{L}}{\partial W_{\mathrm{LSTM}}}\right|_{\boldsymbol{\Theta}\,\mathrm{fixed}}
\\ &+
\sum_{t=1}^{L}
\frac{\partial \mathcal{L}}{\partial \boldsymbol{\theta}_t}
\,
\frac{\partial \boldsymbol{\theta}_t}{\partial \mathbf{h}_t}
\,
\frac{\partial \mathbf{h}_t}{\partial W_{\mathrm{LSTM}}}.
\end{aligned}
\label{eq:lstm_gradient_flow}
\end{equation}
The first term follows the classical prediction path while holding the circuit angles fixed. In the second term, $\partial\mathbf{h}_t/\partial W_{\mathrm{LSTM}}$ is obtained by backpropagation through time and $\partial\mathcal{L}/\partial\boldsymbol{\theta}_t$ contains the sensitivity of the measured quantum features. Equivalently,
\begin{equation}
\begin{aligned}
\nabla_{\phi}\mathcal{L}
&=J_\phi^{T}\nabla_{\boldsymbol{\Theta}}\mathcal{L}
+\left.\nabla_\phi\mathcal{L}\right|_{\boldsymbol{\Theta}\,\mathrm{fixed}},\\
J_\phi&=\frac{\partial\boldsymbol{\Theta}}{\partial\phi}.
\end{aligned}
\label{eq:manifold_gradient}
\end{equation}
For a purely quantum objective, such as the energy in a variational quantum eigensolver (VQE) with no classical prediction path, the fixed-angle term vanishes. For supervised fusion it is generally nonzero. The generator Jacobian can attenuate or amplify quantum sensitivity and changes the directions of angle updates. The quantum device remains in the loop, and the RNN imposes adaptive correlations across quantum layers while preserving a programmable quantum feature map. In the spin-chain experiments, same-state tangent kernels show that the generator Jacobian reshapes the local optimization geometry, including the induced angle-space descent direction, while direct gradient statistics quantify gradient retention.

Selective state-space models such as Mamba~\cite{gu2024mamba} offer an alternative sequential controller through the same angle-generation interface; their gradient stability and prediction performance within IQML remain to be tested.

\noindent\textbf{Trajectory Diagnostics.}
We use two complementary measurements to describe the control and state trajectories. First, adjacent-layer correlation and squared angle increments quantify the generated parameter sequence,
\begin{equation}
r_{\ell}
=
\mathrm{corr}
\left(
\boldsymbol{\theta}_{\ell},
\boldsymbol{\theta}_{\ell+1}
\right),
\qquad
\mathcal{R}_{\mathrm{smooth}}
=
\sum_{\ell=1}^{L-1}
\left\|
\boldsymbol{\theta}_{\ell+1}
-
\boldsymbol{\theta}_{\ell}
\right\|_2^2 .
\label{eq:parameter_correlation_smoothness}
\end{equation}
Here $\boldsymbol{\theta}_{\ell}$ denotes the full vector of rotation angles assigned to quantum layer $\ell$ for a given input example. We compute $r_\ell$ by applying the Pearson correlation to the flattened angle vectors of two neighboring layers, and report it after summarizing over adjacent layer pairs and evaluation examples (see Methods). Values close to one therefore indicate a coherent layer-to-layer control pattern, rather than numerically identical angles.
Second, for a bipartition $A|B$, we measure half-chain entropy and its normalized fraction,
\begin{equation}
S_{\mathrm{half}}(\ell)
=
-
\mathrm{Tr}
\left[
\rho_A^{(\ell)}
\log_2
\rho_A^{(\ell)}
\right],
\qquad
\eta_S(\ell)
=
\frac{S_{\mathrm{half}}(\ell)}{S_{\max}} .
\label{eq:entropy_fraction_theory}
\end{equation}
Cross-layer correlations describe the structure of the generated parameters, while half-chain entropy measures the resulting bipartite entanglement. Direct gradient-variance measurements quantify gradient retention in the initialization ensembles. During training, same-state tangent kernels identify the effect of the generator Jacobian, and path averages track the evolving optimization geometry. Together, these measurements show how recurrent parameter generation shapes the circuit-angle distribution and local optimization geometry. In the tested hardware-efficient (HE) spin chains, LSTM shows weaker deep-circuit gradient suppression and reaches lower energies than the native parameter-matched MLP. IQML is expected to assist when the recurrent hidden trajectory contains structure that can be converted into useful quantum-control correlations, and when the PQC readout supplies nonlinear observables not already captured by the classical models.
We do not claim a universal proof of quantum advantage or barren-plateau elimination.

\noindent\textbf{Choice of Circuit Families.}
We use HE and layered instantaneous quantum polynomial-time (IQP)-inspired circuits as two representative QML ansatz families: rotation--entangler layers and Hadamard-interleaved diagonal phase blocks. We retain the label IQP for the latter family; its multilayer implementation is not a single commuting IQP circuit. The exact gate order and parameter tying are specified in Supplementary Note~\ref{supp-app:circuit_families} and Supplementary Figure~\ref{supp-fig:enter-label-2}. A symmetry-preserving ansatz can provide a useful inductive bias when the relevant symmetry and state sector are known. For general datasets, an unsuitable constraint can exclude useful representations. IQML can generate the parameters of either generic or restricted ansatzes: reducing the required angles lowers the size of the angle projection while leaving a fixed-width recurrent backbone unchanged. The choice should follow the task, and the present experiments use HE and IQP-inspired circuits without assuming a task-specific symmetry.

\FloatBarrier
\subsection*{Nonlinear-memory Forecasting}
We first evaluated IQML on the NARMA10, NARMA20, and NARMA30 benchmarks. In these tasks the target at each step depends jointly on a delayed input product and a moving sum of previous targets, with the memory length growing with the NARMA order. They therefore provide a controlled test of our central prediction, namely whether LSTM-generated parameters can transfer recurrent memory correlations into a quantum feature extractor, and whether this advantage strengthens as the required memory length increases.

IQML-HE, implemented with the HE circuit family, achieved the lowest mean test error (mean squared error, MSE) on all three NARMA orders in the best-of-sweep comparison, and its advantage increased with task memory length (Fig.~\ref{fig:narma_qubit_sweep}; detailed values in Supplementary Note~\ref{supp-app:narma_repeat5_best} and Supplementary Table~\ref{supp-tab:narma_repeat5_best_app}). On NARMA10, the best IQML-HE model, obtained at 12 qubits, reached a test MSE of $1.672\times 10^{-3}$, a $34.8\%$ reduction relative to the best parameter-matched LSTM (PM-LSTM). The reduction widened to $68.1\%$ on NARMA20 ($7.787\times 10^{-4}$) and $87.9\%$ on NARMA30 ($4.863\times 10^{-4}$). This ordered trend supports the central prediction of this benchmark, namely that recurrently generated quantum parameters are most useful when the target depends on longer nonlinear memory.

\begin{figure*}[!t]
    \centering
    \includegraphics[width=\mainwidefigwidth]{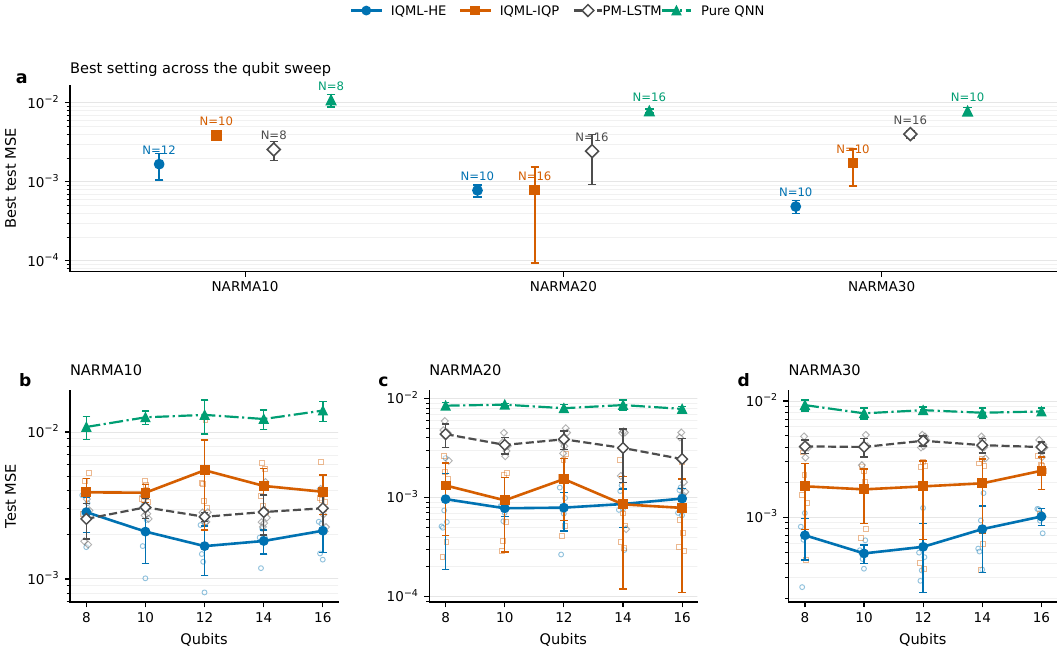}
    \caption{Prediction on nonlinear memory tasks. (a) Best qubit setting for each nonlinear autoregressive moving-average (NARMA) task and model family, with the selected qubit number annotated. These settings are selected from the reported test mean squared error (MSE) sweep and are descriptive best-of-sweep summaries rather than validation-selected estimates. (b--d) Qubit sweeps for NARMA10, NARMA20, and NARMA30, respectively. Blue circles and orange squares denote interactive quantum machine learning (IQML) with hardware-efficient (HE) and layered IQP-inspired circuits; grey open diamonds denote the parameter-matched long short-term memory network (PM-LSTM), and green triangles denote the pure quantum neural network (QNN). Large markers show mean test MSE, small open markers show individual runs, and error bars show one standard deviation, with lower bars truncated where needed on the logarithmic axis. Statistics use five independent training runs, except NARMA10 HE with 8 and 10 qubits, which each have four finite runs. The Pure QNN curve uses the better finite direct-input HE/IQP result at each qubit setting; this baseline has a classical readout head but no recurrent encoder.}
    \label{fig:narma_qubit_sweep}
\end{figure*}

The pure quantum neural network (QNN) baseline provides a direct-input circuit comparison without recurrent parameter generation. Even after selecting the better HE/IQP result, its best MSE remained $1.083\times 10^{-2}$, $7.850\times 10^{-3}$, and $7.833\times 10^{-3}$ on NARMA10, NARMA20, and NARMA30, respectively. These errors are $6.5\times$ to $16.1\times$ larger than IQML-HE and are also worse than the PM-LSTM. This pattern supports coupling the PQC to recurrently structured parameters and fusing the resulting observables with the classical representation. The ablations below examine these contributions separately.

We also conducted two ablations to further support this interpretation. When the recurrent generator is replaced by a memory-reset generator with the same parameter count, or when the quantum observables are replaced by a same-width classical projection, the higher-order NARMA20/30 errors increase in most matched settings (Supplementary Note~\ref{supp-app:narma_recurrent_control_ablation} and Supplementary Table~\ref{supp-tab:narma_recurrent_control_ablation_app}). Additional tests remove both the classical prediction and fusion heads, predicting from the mean quantum observable, or retain both heads and replace the quantum branch with a parameter-matched MLP acting on time-averaged hidden states. Both controls have higher mean test error than complete IQML on NARMA20/30/40, supporting the complementary roles of recurrent quantum features and learned fusion (Supplementary Note~\ref{supp-sec:revision_fusion_ablation} and Supplementary Table~\ref{supp-tab:revision_fusion_ablation}).

Full-window extensions generate all circuit angles from either a learned temporal weighting or a tensor-train (TT) map of the complete LSTM hidden sequence. The temporally weighted LSTM-PQC has lower mean test error than its parameter-matched MLP replacement with the same pooling and prediction heads on NARMA20/30/40. LSTM-TT-PQC achieves the lowest mean error in the comparison with the temporally weighted model and adaptations of TensorHyper-VQC and NN-encoded VQA \cite{qi2026tensorhyper,miao2024neural}, supporting the combination of recurrent memory with full-window angle generation. The models share quantum resources within each task; their parameter budgets, differing learning-rate schedules, and complete statistics are reported in Supplementary Note~\ref{supp-sec:revision_classical_replacements} and Supplementary Tables~\ref{supp-tab:revision_full_window_replacement}--\ref{supp-tab:revision_quantum_resources}.

IQML-IQP also improved over the PM-LSTM baseline on NARMA20 and NARMA30, but was less stable than IQML-HE across qubit settings. Its diagonal $R_Z$ and $R_{ZZ}$ blocks, interleaved with Hadamard layers, provide a different circuit construction. We therefore regard IQML-IQP as a complementary circuit family whose performance is more sensitive to qubit number and initialization, rather than as the strongest NARMA configuration.

\begin{figure*}[!t]
    \centering
    \includegraphics[width=\mainwidefigwidth]{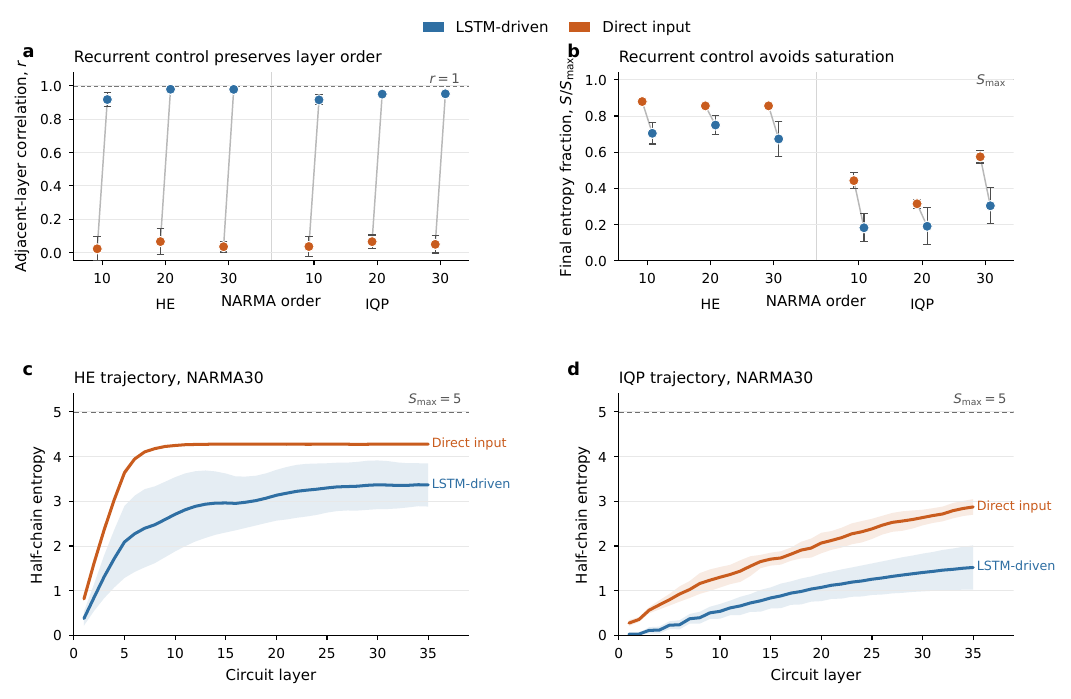}
    \caption{Recurrence-regulated entanglement and inter-layer parameter correlation. (a,b) Adjacent-layer parameter correlation $r$ and final half-chain entropy, respectively, for long short-term memory (LSTM)-driven quantum parameterization (blue) and direct-input fixed encoding (orange) on nonlinear autoregressive moving-average (NARMA) tasks. HE denotes hardware-efficient circuits and IQP denotes the layered IQP-inspired family. Points show means over five independent training runs, error bars show one standard deviation, and grey segments pair the two encodings for the same task and circuit. In (b), entropy is normalized by $S_{\max}=\min(N_A,N_B)$ bits. (c,d) NARMA30 half-chain entropy profiles across circuit layers for HE and IQP circuits, respectively. Lines show means and shaded bands show one standard deviation across the five runs. Dashed reference lines mark $r=1$ in (a) and the entropy upper bound in (b--d).}
    \label{fig:narma_adaptive_quantum_correlation}
\end{figure*}

The diagnostics in Fig.~\ref{fig:narma_adaptive_quantum_correlation} show that the recurrent branch changes how the quantum circuit is driven, not merely how much entanglement it produces. Under LSTM control, neighboring quantum layers received highly correlated parameters, with adjacent-layer Pearson correlations between 0.916 and 0.980 across the displayed tasks and circuit families. In contrast, the direct-input fixed encoding produced almost uncorrelated layer-to-layer parameters. This correlation diagnostic should be read together with the smoothness diagnostic $\mathcal{R}_{\mathrm{smooth}}$ in Eq.~(\ref{eq:parameter_correlation_smoothness}). The coefficient $r_\ell$ measures whether neighboring layers share a common angular pattern, whereas $\mathcal{R}_{\mathrm{smooth}}$ measures the size of the layer-to-layer angular jumps. They describe a coherent control trajectory across circuit depth. This difference is visible at the level of the quantum state. Direct input pushed the circuit closer to entropy saturation, whereas the LSTM-driven circuit followed a more moderate entanglement trajectory. In the 10-qubit NARMA30 HE circuit, for example, direct input reached $\eta_S=85.6\%$ of $S_{\max}=5$, compared with $\eta_S=67.3\%$ under LSTM control.
Across the learned and direct-input NARMA diagnostic settings, stronger adjacent-layer correlation was associated with lower test error, whereas the entropy fraction alone was not predictive (Supplementary Note~\ref{supp-app:narma_diagnostics} and Supplementary Figure~\ref{supp-fig:narma_mechanism_performance_link_app}). Thus, the useful effect is not simply to generate more entanglement. Rather, the recurrent module converts the temporal input into a smoother quantum-control trajectory, allowing the PQC to access entangled features without rapidly saturating the available half-chain entropy. The diagnostic definitions and averaging protocol are given in Methods, and the corresponding training-loss curves are shown in Supplementary Note~\ref{supp-app:narma_training_curves} and Supplementary Figure~\ref{supp-fig:narma_training_curves_app}.

\FloatBarrier
\subsection*{Real-world ETTm1 Forecasting}
\begin{figure*}[!t]
    \centering
    \includegraphics[width=0.895\textwidth]{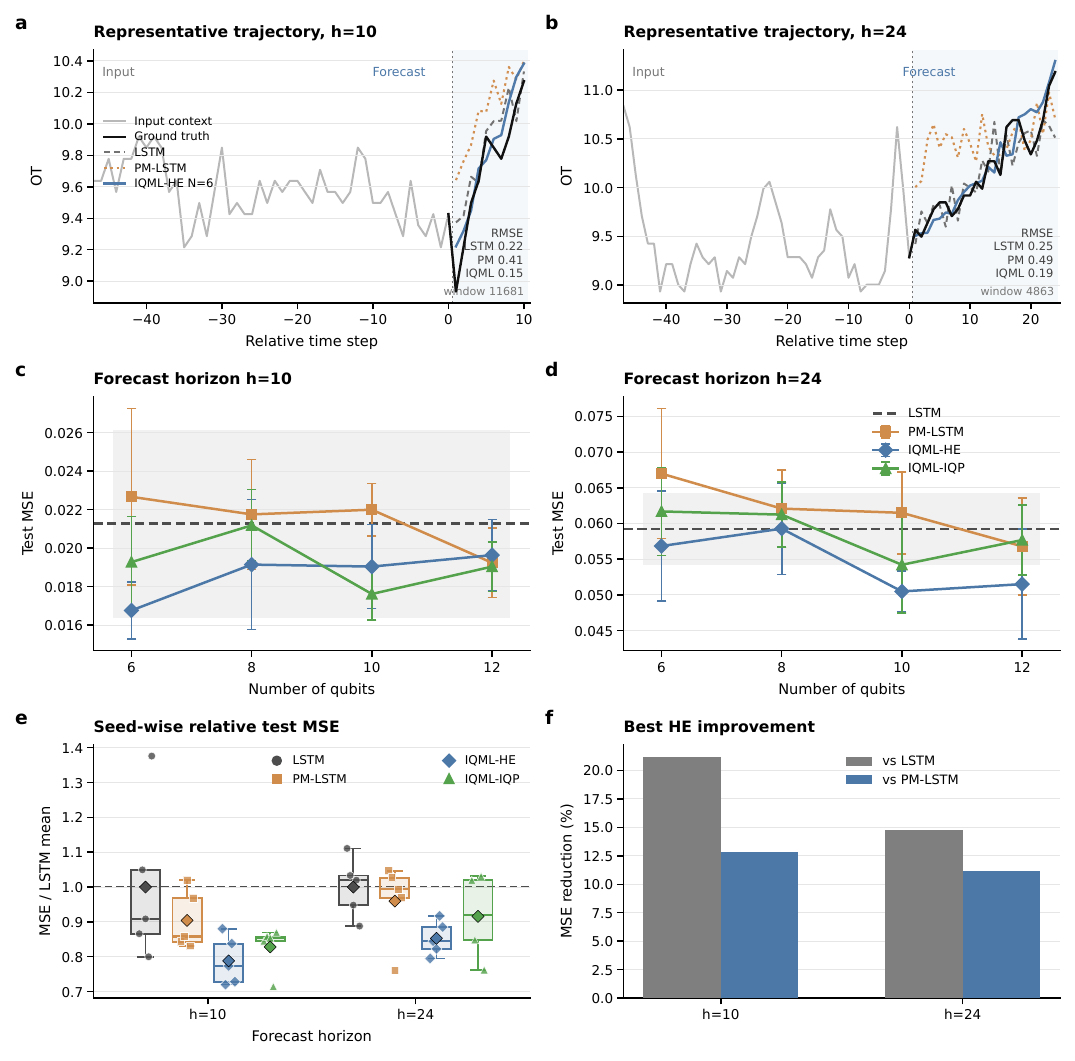}
    \caption{Electricity-transformer temperature forecasting. All panels use the 50-epoch recurrent-model protocol described in Methods. (a,b) Single-window prediction examples for horizons $H=10$ and $H=24$, respectively. Each panel shows one trained instance per model ($n=1$, from the first of five independent training runs), with 48 input time steps and 10 (a) or 24 (b) forecast time steps. Light grey shows the input history, black shows the target, and pale blue shading marks the forecast interval; OT denotes oil temperature and RMSE denotes root mean squared error. Grey dashed, orange dotted, and blue solid lines show long short-term memory (LSTM), parameter-matched LSTM (PM-LSTM), and hardware-efficient interactive quantum machine learning (IQML-HE), respectively. (c,d) Qubit-sweep test mean squared error (MSE) for the two horizons. Markers show means and error bars show one standard deviation across $n=5$ independent training runs per model and setting in each of (c) and (d); the grey dashed line and band show the LSTM mean and standard deviation from $n=5$ runs. Orange squares, blue diamonds, and green triangles denote PM-LSTM, IQML-HE, and IQML with layered IQP-inspired circuits, respectively. (e) Relative test MSE at the best qubit setting of each family, normalized by the corresponding LSTM mean, with $n=5$ independent training runs per model and forecast horizon. Boxes span the interquartile range, centre lines mark medians, whiskers extend to the most extreme points within 1.5 interquartile ranges, overlaid points show individual runs, and diamonds mark means. (f) Relative MSE reduction of the best IQML-HE model against LSTM (grey bars) and PM-LSTM (blue bars).}
    \label{fig:real_forecasting_ettm1}
\end{figure*}

We next evaluated IQML on ETTm1, a noisy multivariate electricity-transformer benchmark (Table~\ref{tab:ettm1_best}, Fig.~\ref{fig:real_forecasting_ettm1}). In the recurrent-model comparison, IQML-HE gave the lowest mean test error at both forecasting horizons. At $H=10$, a 6-qubit IQML-HE model reached a test MSE of $1.405\times10^{-2}$, reducing error by $34.0\%$ relative to the pure LSTM and by $27.0\%$ relative to the best PM-LSTM. At $H=24$, the best setting shifted to 10 qubits and achieved $5.047\times10^{-2}$, corresponding to reductions of $14.7\%$ and $11.1\%$, respectively. Thus, the real-data benchmark preserved the same qualitative pattern as NARMA, but with a horizon-dependent quantum capacity.

We also tested whether the PQCs could improve a stronger classical forecaster. The compact PatchTST reference was already substantially larger than the recurrent models and was especially strong at the longer horizon. Adding the IQML module still lowered the error, with the 8-qubit IQML-PatchTST model reaching $1.239\times10^{-2}$ at $H=10$ and $2.750\times10^{-2}$ at $H=24$. Relative to the corresponding PatchTST baseline, this gave MSE reductions of $12.9\%$ and $8.0\%$ while increasing the parameter count by only $2.0$--$2.4\%$. This result does not make the quantum circuit a replacement for modern time-series Transformers. Instead, it shows that a quantum feature module driven by Transformer patch representations can act as a lightweight enhancement to a stronger backbone.

\begin{table*}[!t]
    \centering
    \caption{ETTm1 forecasting results. The input sequence length is 48, and prediction horizons are $H=10$ and $H=24$. MSE values are reported in units of $10^{-2}$ as mean $\pm$ s.d. IQML and parameter-matched LSTM (PM-LSTM) rows report the best qubit setting within each recurrent model family. The $H=10$ IQML-HE entry uses the additional 80-epoch training configuration described in Methods; Fig.~\ref{fig:real_forecasting_ettm1} shows the 50-epoch recurrent-model sweep. iTransformer is an inverted Transformer baseline that treats variates as tokens for multivariate forecasting~\cite{liu2024itransformer}. PatchTST is a patch-based time-series Transformer that segments the input history into temporal patches~\cite{nie2023time}. IQML-PatchTST keeps the same PatchTST backbone and adds the final-readout HE quantum branch.}
    \label{tab:ettm1_best}
    \vspace{2pt}
    \begin{tblr}{
        width=0.88\textwidth,
        colspec={X[0.45,c] X[1.45,l] X[0.55,c] X[1.1,r] X[0.85,r]},
        row{1}={font=\bfseries},
        hline{1,2,9,Z}={0.6pt},
        colsep=3pt,
        rowsep=1.5pt,
    }
        $H$ & Model & $N$ & MSE ($10^{-2}$) & Params. \\
        10 & IQML-HE & 6 & \SetCell{bg=iqmlimprovedbg}$1.405\pm0.170$ & 944 \\
        10 & IQML-IQP & 10 & $1.762\pm0.137$ & 2{,}982 \\
        10 & LSTM & -- & $2.128\pm0.488$ & 6{,}162 \\
        10 & PM-LSTM & 12 & $1.924\pm0.180$ & 3{,}918 \\
        10 & iTransformer & -- & $1.819\pm0.267$ & 130{,}186 \\
        10 & PatchTST & -- & $1.421\pm0.282$ & 156{,}450 \\
        10 & IQML-PatchTST & 8 & \SetCell{bg=iqmlimprovedbg}$1.239\pm0.211$ & 160{,}208 \\
        24 & IQML-HE & 10 & \SetCell{bg=iqmlimprovedbg}$5.047\pm0.289$ & 2{,}064 \\
        24 & IQML-IQP & 10 & $5.421\pm0.677$ & 3{,}612 \\
        24 & LSTM & -- & $5.919\pm0.505$ & 6{,}512 \\
        24 & PM-LSTM & 12 & $5.679\pm0.682$ & 4{,}604 \\
        24 & iTransformer & -- & $3.306\pm0.411$ & 131{,}992 \\
        24 & PatchTST & -- & $2.990\pm0.545$ & 158{,}144 \\
        24 & IQML-PatchTST & 8 & \SetCell{bg=iqmlimprovedbg}$2.750\pm0.314$ & 161{,}902 \\
    \end{tblr}
\end{table*}

The qubit sweeps showed a simple horizon-dependent pattern. A compact 6-qubit HE circuit was sufficient at $H=10$ (and at $H=5$ in the supplementary sweep), whereas the longer $H=24$ horizon favored 10 qubits. The seed-wise distributions in Fig.~\ref{fig:real_forecasting_ettm1}(e) preserved the IQML-HE lead among the recurrent models, indicating that the trend was not driven by a single run. The paired tests were strongest at the longer horizon: IQML-HE improved over the plain LSTM in all five runs and over the PM-LSTM in four of five runs at $H=24$. At $H=10$, the mean error was still lower, but only three of five seeds improved over each recurrent baseline. We therefore interpret the short-horizon result as a compact-model gain and the longer-horizon result as the clearer statistical signal. HE was also more reliable than IQP on this continuous-valued forecasting task. The corresponding ETTm1 diagnostics explicitly probe the local term that forms $\mathcal{R}_{\mathrm{smooth}}$, namely the adjacent-layer step $\|\boldsymbol{\theta}_{\ell+1}-\boldsymbol{\theta}_{\ell}\|_2$. This step was smaller under learned hidden-state control in all tested ETTm1 settings, showing that the forecasting gains were accompanied by smoother quantum-control trajectories (Supplementary Note~\ref{supp-app:ettm1_quantum_diagnostics} and Supplementary Figure~\ref{supp-fig:ettm1_quantum_diagnostics_app}).

\subsection*{Controlled Machine Translation}
\begin{figure*}[!t]
    \centering
    \includegraphics[width=\mainwidefigwidth]{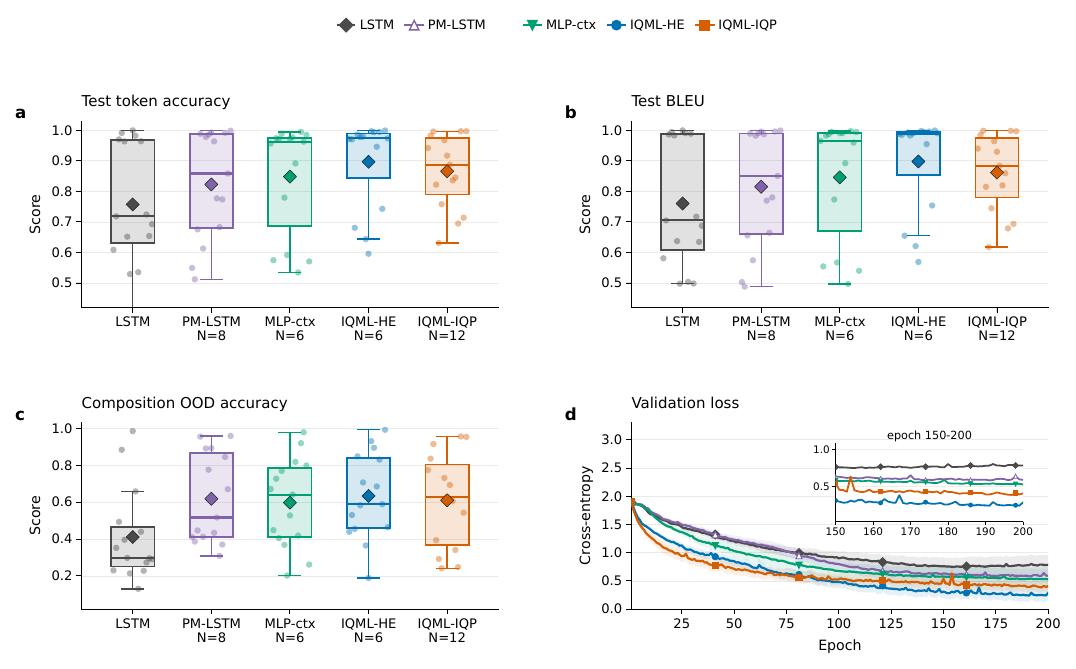}
    \caption{Controlled machine-translation results. (a,b) Greedy test token accuracy and unigram BLEU (bilingual evaluation understudy) on the in-distribution test set. (c) Greedy token accuracy on the composition out-of-distribution (OOD) split. Boxes span the interquartile range of 15 independent training runs; centre lines mark medians, whiskers extend to the most extreme points within 1.5 interquartile ranges, overlaid points show individual runs, and diamonds mark means. (d) Mean validation cross-entropy with standard-error bands across the same 15 runs; the inset magnifies epochs 150--200. Grey, purple, green, blue, and orange denote long short-term memory (LSTM), parameter-matched LSTM (PM-LSTM), multilayer-perceptron context (MLP-ctx), and interactive quantum machine learning with hardware-efficient (IQML-HE) and layered IQP-inspired (IQML-IQP) circuits, respectively. In (d), the corresponding markers are diamonds, upward triangles, downward triangles, circles, and squares; $N$ denotes qubit number.}
    \label{fig:translation_v3}
\end{figure*}

We emphasize at the outset that this task is a controlled testbed for compositional generalization, not an attempt to compete with state-of-the-art translation. Contemporary machine translation is dominated by large Transformer models, whereas our deliberately compact LSTM-based setting is designed to test a narrower question: whether recurrently generated quantum features help a recurrent decoder recombine known structure in unseen ways. To move beyond scalar regression, we evaluated IQML on an autoregressive sequence-to-sequence task in which the model encodes a source sentence and decodes a target sentence token by token. Over 15 repeated runs (Fig.~\ref{fig:translation_v3}), IQML-HE with 6 qubits was the strongest configuration, reaching a mean test token accuracy of 0.897 and a mean unigram BLEU (bilingual evaluation understudy) score of 0.898. The corresponding plain LSTM scores were 0.757 and 0.760, while the best PM-LSTM narrowed the gap to 0.823 and 0.815. IQML-IQP with 12 qubits was also competitive, as shown in Fig.~\ref{fig:translation_v3}(b).

The composition-out-of-distribution (composition-OOD) split provides the more stringent test, because the model must recombine familiar words, modifiers, and phrase orders in unseen configurations. IQML-HE again gave the strongest mean performance, reaching 0.634 greedy token accuracy on this split, compared with 0.411 for the plain LSTM. It also remained above the PM-LSTM and MLP-context controls on average, although these stronger classical context baselines narrowed the margin. Paired tests over 15 runs gave the clearest statistical support against the plain LSTM for in-distribution token accuracy, unigram BLEU, and composition-OOD accuracy. The margins over the stronger context baselines were positive on average, indicating that the quantum models are most clearly beneficial relative to a plain recurrent decoder and more competitive when additional classical context is supplied.

This pattern is consistent with the role of the quantum model in the decoder. The PQC is evaluated at each generation step from the current recurrent state, so it contributes a token-level nonlinear feature rather than a post-hoc correction to the final sentence. The representative composition-OOD examples in Supplementary Note~\ref{supp-app:translation_examples} and Supplementary Table~\ref{supp-tab:translation_examples_app} illustrate the same failure mode qualitatively. The plain LSTM often falls back to a high-frequency template, whereas IQML-HE more often preserves the subject, modifier, negation, adverb, and object structure. Thus, the benefit of recurrently generated quantum features extends beyond regression and can support autoregressive sequence generation. Future work could further connect this mechanism to quantum contextuality, which has been identified as a resource for sequential modeling~\cite{anschuetz2023interpretable}.

\subsection*{Spin-chain VQE}
\begin{figure*}[!t]
    \centering
    \includegraphics[width=\mainwidefigwidth]{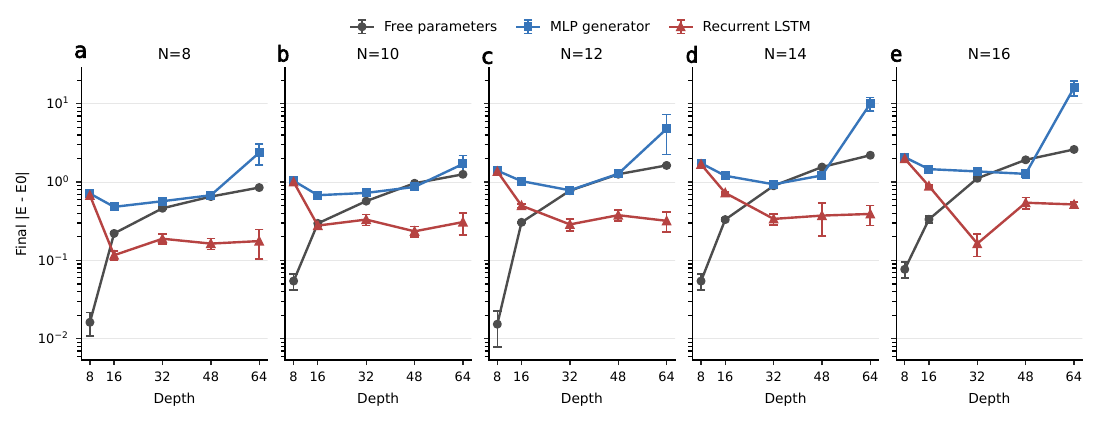}
    \caption{Spin-chain ground-state energy estimation. The mixed-field Hamiltonian in Eq.~(\ref{eq:spin_vqe_hamiltonian}) is optimized with a generic hardware-efficient (HE) ansatz using independent free parameters (grey circles), a feed-forward multilayer perceptron (MLP) generator (blue squares), and a recurrent long short-term memory (LSTM) generator (red triangles). Panels (a--e) correspond to $N=8,10,12,14,16$ qubits, respectively. The horizontal axis denotes circuit depth, and the vertical axis reports the final error $\Delta E=|E_{\mathrm{best}}-E_0|$ on a logarithmic scale. Markers show means across five independent training runs, and error bars show the standard error of the mean.}
    \label{fig:spin_vqe_abs_error}
\end{figure*}

We tested IQML on ground-state energy estimation. Figure~\ref{fig:spin_vqe_abs_error} reports the absolute energy error $\Delta E$ across qubit numbers and circuit depths for three parameterizations of a generic HE ansatz: independent free parameters, a feed-forward MLP generator, and the recurrent LSTM generator. The feed-forward MLP generator is a non-recurrent classical control. It receives the same physical layer descriptors as the LSTM and has a parameter-matched hidden width, but it maps each layer independently and therefore lacks memory across circuit depth (Supplementary Note~\ref{supp-app:spin_vqe_diagnostics}). At depth 8, direct free-parameter optimization remained better, with a mean absolute-error advantage of 1.30 over the recurrent generator. This shows that direct VQE optimization is preferable when the circuit is shallow enough for the energy landscape to remain well conditioned. The separation appeared only as the ansatz became deep, where independently optimized angles are more exposed to barren plateaus.

For depths $D\geq32$, the LSTM generator reached a mean absolute energy error of 0.315 over the full qubit sweep, against 1.249 for independent optimization and 2.975 for the MLP generator. Normalized by system size, the corresponding per-site errors were 0.026, 0.101, and 0.226. Paired tests over the 25 qubit--seed settings confirmed the depth transition. The recurrent generator was not better at depth 16, but was significantly better than free-parameter optimization at depths 32, 48, and 64. The contrast was sharpest at 16 qubits, where the recurrent errors at depths 32, 48, and 64 were 0.164, 0.545, and 0.518, compared with 1.117, 1.924, and 2.612 for independent optimization. The non-recurrent MLP generator, which shares the same physical layer descriptors but lacks a recurrent state, did not show the same stabilization. This comparison indicates that the benefit comes from recurrent coupling across circuit depth, not simply from replacing quantum angles by the output of a classical generator.

The corresponding optimization curves and half-chain entropy diagnostics are reported in Supplementary Note~\ref{supp-app:spin_vqe_diagnostics} and Supplementary Figures~\ref{supp-fig:spin_vqe_checkpointed_app} and~\ref{supp-fig:spin_vqe_entropy_app}. They show that the recurrent generator reached lower deep-circuit energy error while also producing a more controlled entanglement trajectory, rather than driving the circuit toward entropy saturation.

\subsection*{Noise Analysis}
We examined whether the trained IQML model remained useful when local quantum noise was distributed in each quantum layer. The noisy evaluations were performed by statevector Monte Carlo trajectories on fixed clean checkpoints, so they isolate inference-time sensitivity rather than noise-aware retraining (Supplementary Figures~\ref{supp-fig:narma_noise_mc} and~\ref{supp-fig:q8_task_noise_performance}; Supplementary Notes~\ref{supp-app:noise_robustness} and~\ref{supp-app:noise_mc}). On the NARMA benchmarks, the noisy curves stayed close to the clean values at weak noise and degraded smoothly as the channel probability increased. The higher-order NARMA20 and NARMA30 tasks were more sensitive than NARMA10, consistent with their longer nonlinear memory requirement. Across the tested channels, bit-flip and depolarizing noise produced the largest shifts, whereas amplitude damping was generally milder.

The eight-qubit cross-task evaluation showed that the robustness was task dependent. ETTm1 forecasting was stable at the tested noise levels, with percent-level changes in most settings. Fashion-MNIST classification also retained accuracy close to the clean result, especially for the IQP circuit. Controlled translation was the least robust case: token accuracy decreased substantially under bit-flip and depolarizing noise. This degradation is consistent with the autoregressive architecture. The translation model queries the quantum circuit repeatedly in both the encoder and decoder, and each decoded token conditions the next step. Noise in early quantum features can therefore accumulate through the generation process, particularly when the effective quantum depth is larger. These results suggest that IQML can tolerate moderate noise in regression and single-pass classification, while deep autoregressive uses will require shallower quantum branches, noise-aware training, or error-mitigated readout \cite{cai2023quantum}. The noise analysis of the spin-chain VQE benchmark was not included since device noise changes the variational energy landscape during optimization rather than only perturbing a trained predictor.

\subsection*{Direct Gradient and Training Dynamics}
Direct initialization-gradient measurements compare an independent uniform-angle QNN with parameter-matched MLP and LSTM generators in the HE spin chain. Within the tested range, the native LSTM generator shows slower deep-circuit gradient suppression than the matched MLP, accompanied by less saturated half-chain entropy. At the deepest 16-qubit setting, breaking cross-layer dependence while preserving layer-block marginals increases entropy and reduces angle-gradient variance; amplitude controls also recover part of the effect. These tests connect gradient retention to both the amplitude and cross-layer structure of the induced angle distribution (Supplementary Note~\ref{supp-sec:revision_gradient_scaling}, Supplementary Figures~\ref{supp-fig:revision_gradient_scaling} and~\ref{supp-fig:revision_entropy_gradient}, and Supplementary Table~\ref{supp-tab:revision_gradient_controls}).

During training, same-state tangent kernels \cite{liu2022representation} show that the generator Jacobian changes the direction and relative weighting of angle updates, while path averages \cite{incudini2023path} reveal evolving optimization geometry. LSTM reaches lower minimum energies than the native parameter-matched MLP in every tested setting. Free-angle optimization starting from the same LSTM-generated angles reaches lower final energies than continued recurrent optimization, distinguishing the benefit of the generated starting circuit from the effect of continued parameter coupling. The recurrent generator thus influences both the initial circuit distribution and the subsequent optimization geometry (Supplementary Note~\ref{supp-sec:revision_training_geometry}, Supplementary Figure~\ref{supp-fig:revision_training_dynamics}, and Supplementary Tables~\ref{supp-tab:revision_training_comparison}--\ref{supp-tab:revision_common_start}).

\section*{Conclusions}

This work introduced interactive quantum machine learning (IQML), a recurrently controlled hybrid architecture in which RNN hidden states generate the layer-wise parameters of a parameterized quantum circuit. The central aim was to test whether recurrent structure can make the quantum branch useful as a nonlinear feature extractor without independently optimizing every quantum angle. Across four benchmarks, the same picture emerged: the recurrent generator helps most when the task carries nonlinear temporal, compositional, or layer-wise structure. The results support recurrent coupling as a structural prior for learning useful quantum features.

The classical-data benchmarks establish this consistently. On the NARMA nonlinear-memory tasks, the reported best-of-sweep IQML-HE error reduction over the PM-LSTM grew with memory length, from $34.8\%$ on NARMA10 to $87.9\%$ on NARMA30. The direct-input Pure QNN stayed worse than both IQML and PM-LSTM, supporting the use of recurrent classical representations. Separate fusion-removal and parameter-matched replacement experiments support the joint contribution of classical and quantum features. The advantage carried over to noisy real-world ETTm1 forecasting, where IQML-HE reduced the recurrent-model error by up to $34.0\%$ over the pure LSTM. In the stronger Transformer setting, IQML-PatchTST further improved a compact PatchTST backbone with only a small parameter increase. In controlled machine translation, the quantum decoder branch improved compositional generalization over a plain recurrent decoder.

Across these tasks, the correlation and entropy diagnostics showed that the LSTM-driven branch produces smooth, strongly correlated layer-to-layer parameter trajectories and avoids rapid half-chain entropy saturation. This supports the view that recurrent classical memory regularizes the quantum feature map. The spin-chain VQE results extend this analysis to a quantum problem. In shallow circuits, direct VQE optimization remained the better choice. In deeper generic HE ansatzes ($D\geq32$), the LSTM generator achieved lower mean absolute energy errors than independent optimization. Direct gradient measurements show reduced deep-circuit gradient suppression relative to the native parameter-matched feed-forward generator, while tangent-kernel analyses show how recurrent parameterization changes optimization geometry. These findings support recurrent parameter generation as a useful trainability prior for generic deep ansatzes.

Several limitations of our proposed algorithm remain. All results were obtained with statevector simulation, and the noise study (Supplementary Note~\ref{supp-app:noise_robustness}) was performed as inference-time statevector Monte Carlo rather than full hardware execution. The advantage of IQML is also task and ansatz dependent, with IQP competitive in some NARMA settings whereas HE was more stable in the ETTm1 and translation experiments. Finally, IQML avoids independently optimizing all quantum angles, but does not eliminate the quantum-gradient cost of hardware-based end-to-end training when the loss depends on measured quantum features. For the original NARMA HE architecture, a fixed qubit register supports longer windows with linearly increasing gate counts, subject to hardware constraints. Together with resource-saving ensemble approaches~\cite{incudini2023resource} and broader benchmarking results \cite{bowles2024better}, this favors task-specific classical--quantum design over simply increasing entanglement. Future work should test the framework on hardware-compatible shot-based readout, larger real-world sequence datasets, and Hamiltonian families where the relation between entanglement structure, trainability, and task performance can be analyzed more directly.

\section*{Methods}

The study was designed to test whether recurrently generated quantum parameters improve hybrid learning in settings where temporal or layer-wise correlations are important. We therefore used three classical sequence-learning benchmarks and one quantum optimization benchmark. The NARMA tasks provide controlled nonlinear-memory targets, ETTm1 tests noisy multivariate real-world forecasting, and the controlled translation task tests autoregressive sequence-to-sequence learning. The spin-chain VQE task evaluates the same recurrent parameter-generation principle when the loss is a many-body Hamiltonian energy rather than a supervised prediction error. A consolidated summary of the model hyperparameters and simulation settings is provided in Supplementary Note~\ref{supp-app:model_hyperparameters} and Supplementary Tables~\ref{supp-tab:model_hyperparameters_app} and~\ref{supp-tab:supplementary_hyperparameters_app}. The additional image-classification benchmark is reported in Supplementary Note~\ref{supp-app:vision_benchmark} and Supplementary Figure~\ref{supp-fig:vision_fashion_feature_fusion_app}.

\subsection*{Joint Optimization of Classical and Quantum Branches}
All trainable modules belonging to a model are updated jointly from its final task objective. The recurrent models and VQE use Adam; the Transformer-based forecasting models use AdamW. The objectives are MSE for forecasting, masked token cross-entropy for translation, cross-entropy for the supplementary classification task, and the Hamiltonian expectation value for VQE. A single differentiation step obtains gradients for the complete parameter tree, including the fusion or output head where present. Generated angles are intermediate variables in this computation, and the quantum simulator is differentiated together with the classical operations. Fusion parameters are not pretrained or optimized by a separate loss. The task-specific structures below distinguish the NARMA fusion MLP, the ETTm1 residual MLP, and the translation vocabulary projection; VQE has no supervised fusion head.

The reported ETTm1 and spin-chain VQE runs use global gradient-norm clipping at 1.0 and 0.5, respectively; the NARMA and translation training protocols do not apply clipping. Additional NARMA and paired clipped/unclipped VQE diagnostics record module-specific parameter-gradient norms to assess the classical controller's optimization behavior. The monitoring protocols, gradient trajectories, and summary statistics are reported in Supplementary Note~\ref{supp-sec:revision_classical_gradients}, Supplementary Figure~\ref{supp-fig:revision_narma_gradients}, and Supplementary Tables~\ref{supp-tab:revision_narma_gradients} and~\ref{supp-tab:revision_vqe_classical_gradients}.

\subsection*{Sequence Forecasting Benchmarks}

\subsubsection*{NARMA Nonlinear-memory Benchmark}

We used NARMA benchmarks of orders $K=10,20,30$ to probe controlled nonlinear temporal memory. Unlike smooth one-step chaotic forecasting, NARMA explicitly couples the current target to a finite history of previous targets and delayed external inputs. For an external input $u_t \sim \mathcal{U}(0,0.5)$, the target sequence obeys
\begin{equation}
y_{t+1}=
\alpha y_t+\beta_K y_t \sum_{i=0}^{K-1} y_{t-i}
+\gamma u_{t-K+1}u_t+\delta ,
\label{eq:narma}
\end{equation}
with $\alpha=0.3$, $\gamma=1.5$, and $\delta=0.1$. We used the standard $\beta_{10}=0.05$ for NARMA10 and $\beta_K=0.05/K$ for NARMA20 and NARMA30 to keep the generated trajectories bounded and comparable across orders. Each dataset contained 2000 samples, split $60\%/20\%/20\%$ into training, validation, and test sets. The scalar input $u_t$ served as the model input and the NARMA value $y_t$ as the one-step-ahead regression target. The input window was 24 for NARMA10, 25 for NARMA20, and 35 for NARMA30, matched to the respective memory lengths.

For IQML-HE and IQML-IQP, the LSTM hidden dimension was fixed to 16, and the hidden-state sequence was mapped to circuit parameters through Eq.~(\ref{eq:param_encoding}), with the qubit number swept over $N=8,10,12,14,16$. The HE branch applied $R_y$ and $R_z$ rotations followed by a linear nearest-neighbor controlled-NOT (CNOT) entangling layer; the IQP branch applied Hadamard gates and a diagonal block of single-qubit $R_z$ and nearest-neighbor $R_{ZZ}$ rotations. Single-qubit $Z$ expectation values were used as quantum features and fused with the classical output through Eq.~(\ref{eq:fusion}).

Two baselines provide complementary comparisons. The PM-LSTM uses the final LSTM hidden state as input to a one-hidden-layer rectified linear unit (ReLU) MLP prediction head. Its width was selected to match the corresponding IQML total trainable-parameter count within $\approx1\%$; this is parameter-count matching, not validation-based hyperparameter optimization. For example, the NARMA20 HE 10-qubit setting has 1652 IQML parameters and 1657 parameters in the PM-LSTM baseline with head dimensions $16\!\to\!28\!\to\!1$. The Pure QNN baseline instead maps the raw NARMA window directly to circuit angles and uses a classical readout head, with no recurrent encoder or classical--quantum fusion. It therefore differs from an ablation that preserves the recurrent generator and predicts from quantum observables alone. Models in the original NARMA sweep were trained for 100 epochs with batch size 32 and learning rate 0.003; the added full-window comparisons use the schedules specified in Supplementary Note~\ref{supp-sec:revision_classical_replacements}.

\subsubsection*{ETTm1 Real-world Forecasting Benchmark}

We used the ETTm1 electricity transformer temperature dataset to test IQML on noisy multivariate real-world forecasting. Each sample contains seven measured variables, $\{\mathrm{HUFL},\mathrm{HULL},\mathrm{MUFL},\mathrm{MULL},\mathrm{LUFL},\mathrm{LULL},\mathrm{OT}\}$, and the prediction target is the future value of $\mathrm{OT}$. The input window length was fixed to $L=48$, and we considered multi-step forecasting horizons $H=10$ and $H=24$. The dataset was split into training, validation, and test subsets with ratios $60\%$, $20\%$, and $20\%$, respectively.

For this noisy real-world setting we adopted a residual IQML architecture,
\begin{equation}
\hat{\mathbf{y}}
=
\hat{\mathbf{y}}_{\mathrm{LSTM}}
+
f_{\mathrm{res}}\!\left(
\operatorname{LN}(\mathbf{z}_{\mathrm{q}})
\right),
\label{eq:residual_iqml_forecasting}
\end{equation}
where $\hat{\mathbf{y}}_{\mathrm{LSTM}}$ is the classical prediction, $\mathbf{z}_{\mathrm{q}}$ collects the final-layer quantum observables, and $\operatorname{LN}$ normalizes those features across their coordinates without trainable gain or bias (stabilizer $10^{-5}$). The residual MLP receives the normalized quantum features, not their concatenation with the classical prediction. Its output is added to the classical branch, and both branches are optimized jointly from the final forecasting MSE. To provide a normalized hidden-state angle map, we replaced Eq.~(\ref{eq:param_encoding}) with
\begin{equation}
\boldsymbol{\theta}_{t}
=
s\,
\frac{\mathbf{h}_{t}-\mu_t\mathbf{1}}
{\sqrt{\frac{1}{d}\sum_{j=1}^{d}(h_{t,j}-\mu_t)^2+\epsilon}},
\qquad
\mu_t=\frac{1}{d}\sum_{j=1}^{d}h_{t,j},
\label{eq:layer_rms_theta}
\end{equation}
with hidden dimension $d$, scale $s=\pi$, and $\epsilon=10^{-6}$. This map preserves the relative structure of the hidden state while keeping the angles away from saturation. The HE circuit used single-qubit rotations with a linear nearest-neighbor entangling pattern, and the IQP circuit used Hadamard gates followed by $R_z$ and nearest-neighbor $R_{ZZ}$ rotations; the readout combined single-qubit $Z$ and nearest-neighbor $ZZ$ observables. We swept $N=6,8,10,12$ qubits for IQML-HE, IQML-IQP, and the PM-LSTM baselines. The main runs used 50 epochs, batch size 256, learning rate 0.0015, gradient-clipping norm 1.0, and five seeds. The $H=10$, 6-qubit IQML-HE entry in Table~\ref{tab:ettm1_best} uses an additional configuration with 80 epochs, batch size 128, and learning rate 0.001; the architecture, angle map, data split, gradient-clipping norm, and five seeds are unchanged. A supplementary $H=5$ sweep used the same architecture and served only to trace the horizon dependence of the optimal quantum capacity.

As additional classical references, we trained compact Transformer~\cite{Vaswani2017Attention} variants, iTransformer~\cite{liu2024itransformer} and PatchTST~\cite{nie2023time}, on the same data split, input window, horizons, and number of repeated seeds. These Transformer references and IQML-PatchTST used AdamW, whereas the recurrent forecasting models used Adam. The iTransformer reference used model dimension 64, four attention heads, two encoder layers, feed-forward dimension 128, dropout 0.1, batch size 256, learning rate 0.0015, weight decay $10^{-4}$, gradient-clipping norm 1.0, and 50 epochs. The PatchTST reference reported in Table~\ref{tab:ettm1_best} used the same training protocol with feed-forward dimension 120, providing the backbone control for IQML-PatchTST.

To test whether the quantum branch can improve a strong Transformer-style backbone without relying on a larger parameter count, we also trained a compact PatchTST control with feed-forward dimension 120. The corresponding IQML-PatchTST model used the same backbone. Its patch-token hidden states were projected to the HE-circuit parameters, normalized token-wise to $[-1,1]$, and scaled by $\pi/2$ before circuit evaluation. Only the final quantum layer was read out, using $Z$ and nearest-neighbor $ZZ$ observables, and the resulting quantum features were concatenated with the Transformer representation before the prediction head. These PatchTST and IQML-PatchTST controls used five seeds, 50 epochs, and the same data split and forecasting horizons as the other ETTm1 models.

\subsection*{Controlled Machine Translation}

We constructed a controlled bilingual machine-translation benchmark to test whether recurrent quantum features can support autoregressive sequence generation. The task maps synthetic English-like source sentences to German-like target sequences with compositional modifiers, conjunctions, and phrase-order transformations. The training, validation, in-distribution test, and composition-out-of-distribution (composition-OOD) test sets contained 10000, 1200, 1200, and 1200 examples, respectively. The maximum source and target lengths were 28 and 30 tokens.

We compared a standard encoder--decoder LSTM, PM-LSTM baselines, a small MLP-context baseline, and IQML-HE/IQML-IQP variants. All models used embedding dimension 40 and hidden dimension 72, except where parameter matching altered the LSTM size, and were trained for 200 epochs with batch size 64 and learning rate 0.003. The IQML sequence-to-sequence model integrated the quantum branch at both ends of the pipeline. Its angle map differs from the learned affine map of Eq.~(\ref{eq:param_encoding}): hidden vectors are root-mean-square (RMS)-normalized (stabilizer $10^{-6}$ within the mean square), repeated or truncated to the required angle dimension, and mapped by $\pi\tanh(c\,\cdot)$ with context scale $c=1$. This deterministic map has no trainable projection. The encoder hidden sequence supplies an encoder-side quantum context. At each decoder step, the current hidden state supplies the decoder-side angles, and the resulting observables are concatenated with that hidden state before a linear vocabulary projection. The embeddings, recurrent networks, decoder-initialization maps, and output projection are optimized jointly from masked token cross-entropy, without gradient clipping in this protocol. The MLP-context baseline uses the same encoder--decoder interface with classical bottleneck context modules, as detailed in Supplementary Note~\ref{supp-app:translation_mlp_context}. We report greedy token accuracy and unigram BLEU on the in-distribution test set, and greedy token accuracy on the composition-OOD split.

\subsection*{Spin-chain VQE Ground-state Optimization}

To include a task with an intrinsically quantum objective, we evaluated IQML on ground-state energy estimation for a mixed-field spin-chain Hamiltonian. The Hamiltonian was
\begin{equation}
\begin{split}
H_{\mathrm{spin}}
=&
-\sum_{i=1}^{N-1}J^{zz}_{i} Z_i Z_{i+1}
-\sum_{i=1}^{N-1}J^{xx}_{i} X_i X_{i+1}
-h_x\sum_{i=1}^{N}X_i\\
&-\sum_{i=1}^{N}h^z_i Z_i
-\sum_{i=1}^{N-2}J^{zz2}_{i} Z_i Z_{i+2}.
\end{split}
\label{eq:spin_vqe_hamiltonian}
\end{equation}
Unless otherwise stated, we used open boundary conditions with $J^{zz}=1.0$, $J^{xx}=0.3$, $h_x=0.8$, $h^z=0.2$, $J^{zz2}=0.15$, and weak deterministic disorder of strength 0.05 in the couplings and longitudinal fields. The VQE energy objective was
\begin{equation}
\begin{aligned}
E(\boldsymbol{\Theta})
&=
\langle 0|
U^{\dagger}(\boldsymbol{\Theta})
H_{\mathrm{spin}}
U(\boldsymbol{\Theta})
|0\rangle,\\
\Delta E
&=
\left|E_{\mathrm{best}}-E_0\right|,
\end{aligned}
\label{eq:spin_vqe_objective}
\end{equation}
where $E_0$ is the exact ground-state energy and $E_{\mathrm{best}}$ is the lowest energy checkpoint reached during training. The final reported error is evaluated at this checkpoint. Exact energies were computed classically for the simulated system sizes up to 16 qubits, allowing the VQE optimization error to be measured directly.

The ansatz was a generic HE circuit of $D$ repeated layers, each applying trainable $R_y$ and $R_z$ rotations on every qubit followed by a linear nearest-neighbor entangling block. We compared three parameterization strategies. The independent baseline optimized all layer-wise angles directly. The MLP and LSTM generators instead received the same normalized physical layer descriptors, including the layer fraction, a smooth annealing coordinate, trigonometric layer features, the coupling and field ratios, the disorder strength, the system size, the circuit depth, and a boundary-condition flag. The MLP generator is therefore a feed-forward control for the same descriptor-to-angle map, whereas the LSTM generator additionally carries a recurrent state across depth. The recurrent generator updated its LSTM hidden state along the circuit depth and accumulated a residual parameter trajectory,
\begin{equation}
\delta\boldsymbol{\theta}_{\ell}
=
s_{\mathrm{res}}\,\tanh\!\left(W\mathbf{h}_{\ell}+\mathbf{b}\right),
\qquad
\boldsymbol{\theta}_{\ell}
=
\sum_{k=1}^{\ell}\delta\boldsymbol{\theta}_{k},
\label{eq:spin_vqe_recurrent_theta}
\end{equation}
with residual scale $s_{\mathrm{res}}=0.05$. The cumulative sum enforces smooth, correlated angle changes across depth, which is the layer-indexed analog of the temporal correlation exploited in the sequence tasks. The MLP generator used the same residual form without a recurrent state, providing a feed-forward control with identical physical inputs. We swept $N=8,10,12,14,16$ qubits and depths $D=8,16,32,48,64$, trained each setting for 800 epochs with Adam at learning rate 0.003 and gradient-clipping norm 0.5, and repeated each over five seeds.

\subsection*{Quantum-control Diagnostics}
\label{sec:quantum_control_diagnostics}

The quantum-control diagnostics were computed from trained checkpoints and were not used as training losses. For each seed and diagnostic input sample, we recorded the full rotation-angle vector $\boldsymbol{\theta}_{\ell}$ assigned to each quantum layer $\ell$. The adjacent-layer Pearson correlation in Eq.~(\ref{eq:parameter_correlation_smoothness}) was evaluated as
\begin{equation}
r_{\ell}
=
\frac{
\left(\boldsymbol{\theta}_{\ell}-\bar{\theta}_{\ell}\mathbf{1}\right)^{T}
\left(\boldsymbol{\theta}_{\ell+1}-\bar{\theta}_{\ell+1}\mathbf{1}\right)
}{
\left\|\boldsymbol{\theta}_{\ell}-\bar{\theta}_{\ell}\mathbf{1}\right\|_2
\left\|\boldsymbol{\theta}_{\ell+1}-\bar{\theta}_{\ell+1}\mathbf{1}\right\|_2
},
\label{eq:adjacent_pearson_methods}
\end{equation}
where $\bar{\theta}_{\ell}$ is the mean of the angle vector in layer $\ell$. Thus, $r_\ell$ measures the similarity of the angular pattern between two neighboring layers. The companion smoothness diagnostic $\mathcal{R}_{\mathrm{smooth}}$ in Eq.~(\ref{eq:parameter_correlation_smoothness}) sums the squared adjacent-layer angle steps. When plotted separately, as in the ETTm1 diagnostics, we report the local step $\|\boldsymbol{\theta}_{\ell+1}-\boldsymbol{\theta}_{\ell}\|_2$ before summation.

To measure entanglement growth, we saved the statevector after each quantum layer and partitioned the $N$-qubit pure state as $A|B$, with $N_A=\lfloor N/2\rfloor$ and $N_B=N-N_A$. If $\rho_A^{(\ell)}=\mathrm{Tr}_B\ket{\psi_\ell}\bra{\psi_\ell}$ is the reduced density matrix after layer $\ell$, the half-chain von Neumann entropy is
\begin{equation}
S_{\mathrm{half}}(\ell)
=
-\mathrm{Tr}\!\left[
\rho_A^{(\ell)}
\log_2
\rho_A^{(\ell)}
\right].
\label{eq:half_chain_entropy_methods}
\end{equation}
Equivalently, after reshaping $\ket{\psi_\ell}$ into a $2^{N_A}\times2^{N_B}$ matrix, we computed its singular values $\{s_k^{(\ell)}\}$ and used
\begin{equation}
S_{\mathrm{half}}(\ell)
=
-\sum_k
\lambda_k^{(\ell)}
\log_2
\lambda_k^{(\ell)},
\qquad
\lambda_k^{(\ell)}
=
\left(s_k^{(\ell)}\right)^2 .
\label{eq:schmidt_entropy_methods}
\end{equation}
The theoretical upper bound is
\begin{equation}
S_{\max}
=
\log_2
\left[
\min\!\left(2^{N_A},2^{N_B}\right)
\right]
=
\min(N_A,N_B)
\quad\mathrm{bits}.
\label{eq:half_chain_entropy_bound_methods}
\end{equation}
We report the normalized entropy fraction $\eta_S(\ell)=S_{\mathrm{half}}(\ell)/S_{\max}$. Thus, the maximum half-chain entropy is 5 bits for the 10-qubit diagnostics, 6 bits for the 12-qubit diagnostics, and 8 bits for the 16-qubit diagnostics.

For diagnostics that summarize early entanglement growth, we used the least-squares slope of $S_{\mathrm{half}}(\ell)$ over the first $m=\max[2,\min(6,\lfloor L/3\rfloor)]$ layers,
\begin{equation}
v_S
=
\frac{
\sum_{\ell=1}^{m}
(\ell-\bar{\ell})
\left[
S_{\mathrm{half}}(\ell)-\bar{S}_{\mathrm{half}}
\right]
}{
\sum_{\ell=1}^{m}
(\ell-\bar{\ell})^2
}.
\label{eq:entropy_growth_slope_methods}
\end{equation}
For $S$ repeated seeds and $M$ diagnostic samples, the reported layer-wise entropy and adjacent-layer correlation were averaged as
\begin{equation}
\begin{aligned}
\bar{S}_{\mathrm{half}}(\ell)
&=
\frac{1}{SM}
\sum_{s=1}^{S}
\sum_{i=1}^{M}
S_{\mathrm{half}}^{(s,i)}(\ell),\\
\bar{r}
&=
\frac{1}{SM(L-1)}
\sum_{s=1}^{S}
\sum_{i=1}^{M}
\sum_{\ell=1}^{L-1}
r_{\ell}^{(s,i)} .
\end{aligned}
\label{eq:diagnostic_averages_methods}
\end{equation}
Error bars in the diagnostic figures denote standard deviations over repeated runs after sample averaging. They therefore quantify seed-to-seed variability rather than Monte Carlo sampling noise.

\subsection*{Statistics and Reproducibility}

For the regression benchmarks the primary metric was the per-seed test mean squared error,
\begin{equation}
\mathrm{MSE}^{(s)}
=
\frac{1}{T_{\mathrm{test}}}
\sum_{t=1}^{T_{\mathrm{test}}}
\left(\hat{y}_{t}^{(s)}-y_t^{(s)}\right)^2,
\label{eq:test_mse}
\end{equation}
where $s$ indexes the seed, $T_{\mathrm{test}}$ is the number of test points, and $y_t^{(s)}$ and $\hat{y}_{t}^{(s)}$ are the target and prediction; we also report the root mean squared error (RMSE), $\mathrm{RMSE}^{(s)}=\sqrt{\mathrm{MSE}^{(s)}}$.
For a setting repeated over $S$ seeds, the mean and sample standard deviation are defined as
\begin{equation}
\begin{aligned}
\overline{\mathrm{MSE}}
&=
\frac{1}{S}\sum_{s=1}^{S}\mathrm{MSE}^{(s)},\\
\sigma_{\mathrm{MSE}}
&=
\left[
\frac{1}{S-1}
\sum_{s=1}^{S}
\left(
\mathrm{MSE}^{(s)}
-
\overline{\mathrm{MSE}}
\right)^2
\right]^{1/2}.
\end{aligned}
\label{eq:repeat_mse_statistics}
\end{equation}
In Figs.~\ref{fig:narma_qubit_sweep}, \ref{fig:narma_adaptive_quantum_correlation}, and~\ref{fig:spin_vqe_abs_error}, Supplementary Figures~\ref{supp-fig:narma_training_curves_app}--\ref{supp-fig:spin_vqe_entropy_app} and~\ref{supp-fig:narma_noise_mc}, and Supplementary Table~\ref{supp-tab:narma_repeat5_best_app}, standard deviation (SD) uses denominator $S$ rather than $S-1$; the standard error of the mean (SEM) shown in these figures is the corresponding SD divided by $\sqrt{S}$.
When comparing IQML with a PM-LSTM baseline, the relative MSE reduction was
\begin{equation}
\Delta_{\mathrm{rel}}
=
\frac{
\overline{\mathrm{MSE}}_{\text{PM-LSTM}}
-
\overline{\mathrm{MSE}}_{\mathrm{IQML}}
}{
\overline{\mathrm{MSE}}_{\text{PM-LSTM}}
}
\times 100\% .
\label{eq:relative_mse_reduction}
\end{equation}
Unless otherwise stated, the main quantitative comparisons used five repeated runs. A replicate is a complete run with a separately seeded initialization; seed-matched model comparisons use the same task data, and error bars or bands are defined in the corresponding legends. The ETTm1 paired analyses used one-sided paired $t$-tests and Wilcoxon signed-rank tests on five matched seeds. Translation was evaluated by greedy token accuracy and unigram BLEU, and VQE by the best-checkpoint absolute energy error $\Delta E$ of Eq.~(\ref{eq:spin_vqe_objective}).

\section*{Funding Statement}
The authors acknowledge support from the National Key R\&D Program of China (No.~2025YFF0515504), the National Natural Science Foundation of China (No.~62401359), the State Key Laboratory of Photonics and Communications, the Quantum Science and Technology National Science and Technology Major Project (No.~2021ZD0300703), and the Shanghai Municipal Science and Technology Major Project (No.~2019SHZDZX01).

\section*{Data availability}
ETTm1 was obtained from the ETDataset repository (\url{https://github.com/zhouhaoyi/ETDataset}, file \texttt{ETT-small/ETTm1.csv})~\cite{zhou2021informer}, and Fashion-MNIST from its official repository (\url{https://github.com/zalandoresearch/fashion-mnist})~\cite{xiao2017fashionmnist}.
The NARMA, controlled-translation, spin-chain VQE, and noisy-evaluation data were generated computationally using the procedures described in Methods and the Supplementary Information.
The numerical data are provided as CSV files in Supplementary Data~1.

\section*{Code availability}
The custom code used to generate the simulations, train and evaluate the models, aggregate the benchmark results, and reproduce the figures is available at \url{https://github.com/XiaoTailong/IQML/tree/main}. The version accompanying this manuscript is archived in Zenodo~\cite{xiao2026iqmlcode}.

\section*{Author contributions}
T.X. conceived the study, developed the IQML framework, led the implementation of the simulations, analyzed the data, prepared the figures, and wrote the initial manuscript. X.D., J.L., Y.S., Y.Y., H.X., and J.F. contributed to experiment design, benchmark analysis, interpretation of results, and manuscript revision. G.Z. provided scientific guidance and revised the manuscript. All authors discussed the results and approved the manuscript.

\section*{Competing interests}
The authors declare no competing interests.

\renewcommand{\bibsection}{\section*{\texorpdfstring{\NoCaseChange{References}}{References}}}
\bibliography{sample}

\clearpage
\onecolumngrid
\pdfbookmark[0]{Supplementary Information}{supplement}
\begin{center}
{\large\bfseries Supplementary Information\par}
\medskip
{\large Interactive Quantum Machine Learning with Recurrence-Regulated Entanglement\par}
\end{center}

\renewcommand{\theHsection}{supp.\arabic{section}}
\renewcommand{\theHfigure}{supp.\arabic{figure}}
\renewcommand{\theHtable}{supp.\arabic{table}}
\renewcommand{\theHequation}{supp.\arabic{equation}}
\renewcommand{\thesection}{\arabic{section}}
\renewcommand{\thefigure}{\arabic{figure}}
\renewcommand{\figurename}{Supplementary Figure}
\renewcommand{\thetable}{\arabic{table}}
\renewcommand{\tablename}{Supplementary Table}
\renewcommand{\theequation}{S\arabic{equation}}
\setcounter{section}{0}
\setcounter{figure}{0}
\setcounter{table}{0}
\setcounter{equation}{0}

\section*{Supplementary Note 1: Model Hyperparameters and Simulation Settings}
\refstepcounter{section}
\label{supp-app:model_hyperparameters}

Supplementary Table~\ref{supp-tab:model_hyperparameters_app} summarizes the hyperparameters used for the reported main and supplementary benchmarks. For the parameter-matched LSTM (PM-LSTM) baseline, its embedding size, hidden dimension, or head width was selected by a grid search to match the corresponding IQML trainable-parameter count as closely as possible; the matched values therefore vary with qubit number and are not listed as a single fixed setting.
LSTM denotes the standard classical baseline, whereas PM-LSTM denotes the parameter-matched counterpart. The recurrent baselines follow the standard LSTM formulation for gated sequence memory~\cite{Hochreiter1997Long}. The compact Transformer-style ETTm1 references are included because PatchTST and iTransformer are representative strong baselines for modern long-horizon time-series forecasting~\cite{nie2023time,liu2024itransformer}.

\begin{table*}[htbp]
    \centering
    \caption{Model hyperparameters and simulation settings used in the main benchmarks. The table is intended as a compact reproducibility index. HE and IQP denote the hardware-efficient and layered IQP-inspired circuit families defined in Supplementary Note~\ref{supp-app:circuit_families}; PM-LSTM denotes the parameter-matched LSTM baseline.}
    \label{supp-tab:model_hyperparameters_app}
    \begin{tblr}{
        width=\textwidth,
        colspec={X[0.92,l] X[1.03,l] X[1.22,l] X[1.24,l] X[1.25,l]},
        row{1}={font=\bfseries},
        hline{1,2,Z}={0.6pt},
        colsep=3pt,
        rowsep=1.5pt,
    }
        Benchmark & Models & Data and sequence setting & Quantum/control setting & Optimization and evaluation \\
        NARMA nonlinear memory & PM-LSTM, Pure QNN, IQML-HE, IQML-IQP & Orders $K=10,20,30$; 2000 samples; split $60/20/20$; input windows 24/25/35 & $N=8,10,12,14,16$; IQML hidden dimension 16; Eq.~(\ref{eq:param_encoding}); final $Z$ readout; linear entanglement & 100 epochs; batch 32; learning rate 0.003; five repeats; MSE/RMSE \\
        ETTm1 residual forecasting & LSTM, PM-LSTM, IQML-HE, IQML-IQP & Seven variables; target OT; input length 48; horizons $H=10,24$; split $60/20/20$ & $N=6,8,10,12$; hidden-direct parameters; layer-wise RMS normalization, $s=\pi$, $\epsilon=10^{-6}$; final $Z+ZZ$ readout; residual head width 24 & 50 epochs; batch 256; evaluation batch 512; learning rate 0.0015; gradient clipping 1.0; five repeats \\
        ETTm1 Transformer references & iTransformer, PatchTST, IQML-PatchTST & Same ETTm1 split and horizons; PatchTST patch length 8, stride 4 & iTransformer/PatchTST: $d_{\mathrm{model}}=64$, 4 heads, 2 layers; feed-forward width 128 (iTransformer) or 120 (PatchTST). IQML-PatchTST: HE, final $Z+ZZ$ readout, token min--max scaling to $\pm\pi/2$ & 50 epochs; batch 256 for classical references and 192 for IQML-PatchTST; learning rates 0.0015/0.0008; weight decay $10^{-4}$; best-validation checkpoint \\
        Controlled translation & LSTM, PM-LSTM, MLP-context, IQML-HE, IQML-IQP & Controlled English-to-German-style translation; train/val/test/OOD $10000/1200/1200/1200$; maximum source/target lengths 28/30 & $N=6,8,10,12$; embedding 40; hidden dimension 72 unless parameter matched; encoder- and decoder-side quantum branches; MLP-context width 16 & 200 epochs; batch 64; learning rate 0.003; 15 reported repeats; greedy token accuracy, unigram BLEU, and composition-OOD accuracy \\
        Spin-chain VQE & Independent angles, MLP generator, LSTM generator & Open-boundary mixed-field chain; $J^{zz}=1.0$, $J^{xx}=0.3$, $h_x=0.8$, $h^z=0.2$, $J^{zz2}=0.15$, disorder 0.05 & Generic HE ansatz; $N=8,10,12,14,16$; depths $D=8,16,32,48,64$; LSTM hidden dimension 32; MLP width parameter-matched; residual angle scale $\rho=0.05$; exact energies to 16 qubits & 800 epochs; Adam learning rate 0.003; gradient clipping 0.5; five seeds; best-checkpoint $\Delta E$; state normalization \\
    \end{tblr}
\end{table*}

\begin{table*}[htbp]
    \centering
    \caption{Supplementary benchmark and inference-time noise settings. These settings support the auxiliary Fashion-MNIST benchmark and the noisy-evaluation analyses, but they are not used to define the main quantitative claims.}
    \label{supp-tab:supplementary_hyperparameters_app}
    \begin{tblr}{
        width=\textwidth,
        colspec={X[0.95,l] X[1.15,l] X[1.35,l] X[1.35,l] X[1.35,l]},
        row{1}={font=\bfseries},
        hline{1,2,Z}={0.6pt},
        colsep=3pt,
        rowsep=1.5pt,
    }
        Benchmark & Models & Data and sequence setting & Quantum/noise setting & Evaluation protocol \\
        Fashion-MNIST classification & LSTM, PM-LSTM, IQML-HE, IQML-IQP & 50000/10000/10000 train/validation/test images; patch size 7; snake patch order; 16 patch tokens; 49 pixel values plus 3 position features per token & $N=6,8,10,12,16$; hidden-direct parameters; feature-concatenation fusion; final $Z+ZZ$ readout; layer-wise symmetric min--max normalization with scale $\pi/2$ & 50 epochs; batch 128; learning rate 0.001; gradient clipping 1.0; three repeats where available; cross-entropy and test accuracy \\
        Inference-time noisy evaluation & Trained clean IQML models & NARMA noise used the trained NARMA IQML models; cross-task noise used representative 8-qubit ETTm1, Fashion-MNIST, and translation models & Local depolarizing, bit-flip, phase-flip where specified, and amplitude-damping channels after each quantum layer; statevector Monte Carlo trajectories & NARMA: $R=512$, trajectory chunks 64, sample chunks 16. Cross-task evaluation: $R=256$, trajectory chunks 64; clean weights fixed \\
    \end{tblr}
\end{table*}

\section*{Supplementary Note 2: Circuit Families: HE and IQP Schemes}
\refstepcounter{section}
\label{supp-app:circuit_families}

\begin{figure*}[htbp]
    \centering
    \includegraphics[width=1.0\linewidth]{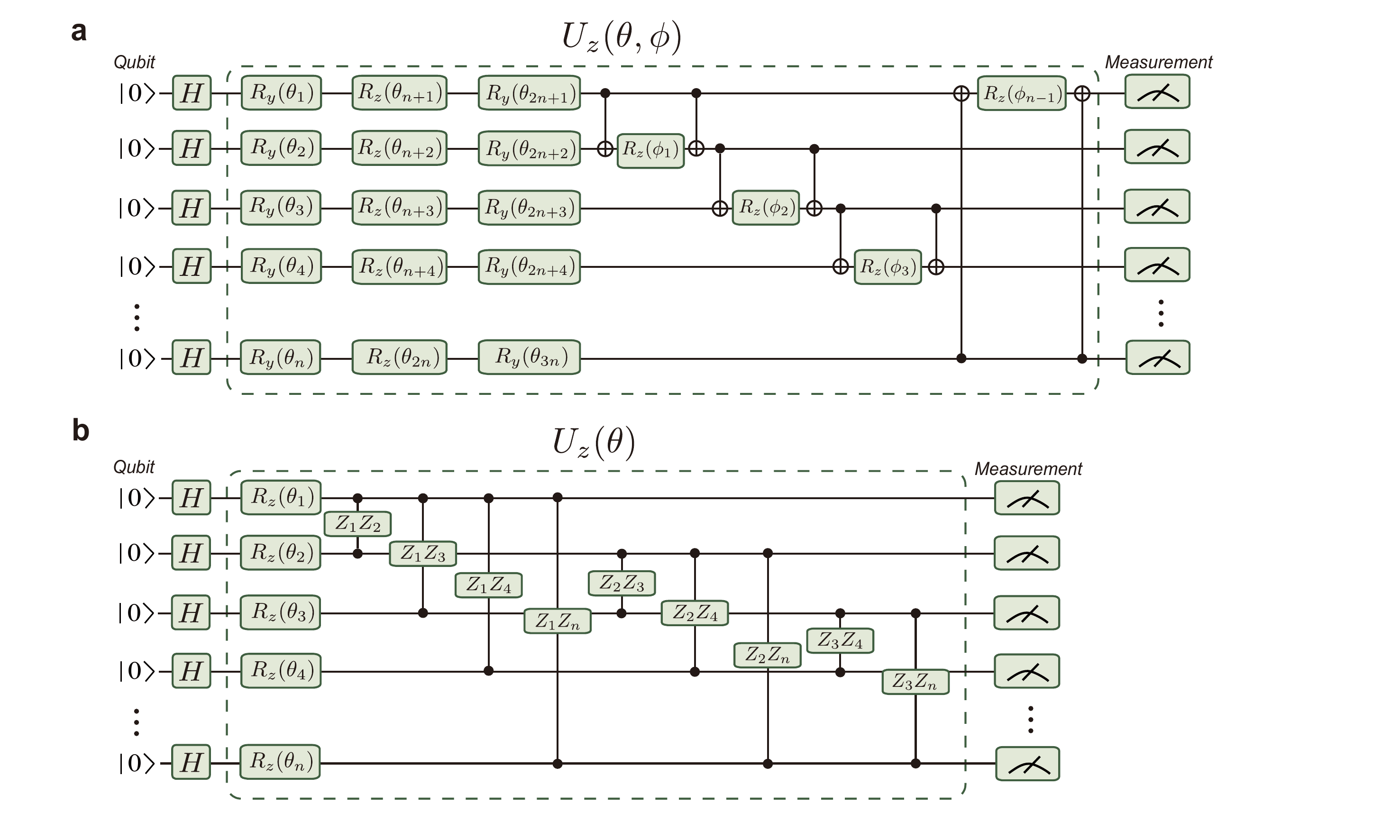}
    \caption{Parameterized quantum circuit gates. (a) Hardware-efficient (HE) circuits interleave parameterized single-qubit rotations with structured entangling layers. (b) An IQP-inspired layer applies Hadamard gates followed by mutually commuting diagonal phase gates. The layered IQP-inspired implementation used in the numerical benchmarks follows Eq.~(\ref{supp-eq:iqp_layered_implementation}).}
    \label{supp-fig:enter-label-2}
\end{figure*}

We instantiate the quantum layer $U_\ell(\boldsymbol{\theta}_\ell)$ with two complementary circuit families (Supplementary Figure~\ref{supp-fig:enter-label-2}): a hardware-efficient (HE) ansatz and a layered IQP-inspired ansatz. This choice follows the standard variational hybrid quantum-classical and quantum feature-map perspective, in which parameterized circuits are optimized or embedded as trainable nonlinear feature maps~\cite{McClean2016Theory,Cerezo2021Variational,Havliek2019Supervised}. Here and in the benchmark labels, ``IQP'' denotes the layered implementation specified below.

The HE circuit interleaves variational and entangling layers, in which parameterized single-qubit rotations encode the normalized angle sequence and a structured nearest-neighbor entangling pattern couples the qubits. This construction keeps the control width linear in the qubit number. We adopt the HE circuit as Scheme A.

In the sequence-model implementation, each qubit receives $R_y(\theta_{\ell,j})$ followed by $R_z(\theta_{\ell,j}/2)$, so the two rotation gates share one generated control value. For a linear chain, each layer therefore uses $N$ generated values, $2N$ single-qubit rotations, and $N-1$ CNOT gates. The recurrent generator supplies the temporal dependence of these values; the entanglers couple the qubits.

The standard IQP construction motivating Scheme B consists of an initial layer of Hadamard gates, a diagonal middle layer of mutually commuting gates, and a final layer of Hadamard gates, commonly termed the ``Hadamard sandwich.'' Its unitary on $N$ qubits is
\begin{equation}
\label{supp-eq:iqp_unitary_final}
U_{\mathrm{IQP}} = H^{\otimes N}\, D\, H^{\otimes N},
\end{equation}
where the diagonal block $D$ is built from commuting generators. A general form is
\begin{equation}
\label{supp-eq:iqp_diagonal_final}
D = \exp\!\left(i \sum_{S \subseteq \{1, \ldots, N\}} \theta_S\, Z_S\right).
\end{equation}
Because the diagonal gates commute, the IQP construction is structurally distinct from the HE ansatz. The output distribution is
\begin{equation}
\label{supp-eq:iqp_prob_final}
P(x) = \left| \bra{x} U_{\mathrm{IQP}} \ket{0}^{\otimes N} \right|^2
\end{equation}
Sampling-complexity results for suitable IQP circuit families motivate the study of such feature maps~\cite{Bremner2011ClassicalCollapse}.

In the numerical implementation, each layer applies Hadamard gates followed by a diagonal block $D_\ell$ containing single-qubit $R_z$ and nearest-neighbor $R_{ZZ}$ rotations. With $H_N=H^{\otimes N}$, the implemented unitary is
\begin{equation}
U_{\mathrm{IQP\text{-}style}}=(D_L H_N)\cdots(D_2 H_N)(D_1 H_N).
\label{supp-eq:iqp_layered_implementation}
\end{equation}
There is no additional terminal Hadamard layer. Although the gates within each $D_\ell$ commute, the intervening Hadamard layers mean that the full stacked circuit need not be a single commuting IQP block. A linear-chain layer has $2N-1$ generated control values, comprising $N$ single-qubit phases and $N-1$ two-qubit phases. Thus the HE and IQP-style constructions both have a control width linear in $N$, but their widths and gate costs differ at the same qubit number. Control width is distinct from the total number of trainable classical weights because the generator is shared across layers.

We use these generic constructions to compare recurrent control across different circuit structures without imposing a task-specific conserved quantity. A symmetry-preserving ansatz could instead be useful when the task or Hamiltonian supplies a known symmetry; it may reduce the accessible state space and the number of values that the generator must produce. Such restrictions should be chosen for the target problem.

\section*{Supplementary Note 3: Detailed NARMA Performance}
\refstepcounter{section}
\label{supp-app:narma_repeat5_best}

Supplementary Table~\ref{supp-tab:narma_repeat5_best_app} lists the best qubit setting selected by mean test MSE for each NARMA order and model family. The corresponding qubit sweeps and mechanism diagnostics are shown in the main text.

\begin{table*}[htbp]
    \centering
    \caption{Supplementary NARMA test errors under five repeated runs. For each task and model family, the best qubit setting is selected by mean test MSE. Pure QNN denotes that the input is directly encoded into the angles of the quantum gate.}
    \label{supp-tab:narma_repeat5_best_app}
    \begin{tblr}{
        width=\textwidth,
        colspec={X[0.95,l] X[1.35,l] c r r r},
        row{1}={font=\bfseries},
        hline{1,2,6,10,14}={0.6pt},
        colsep=4pt,
        rowsep=2pt,
    }
        Task & Model & Qubits & Mean MSE & s.d. & RMSE \\
        NARMA10 & IQML-HE & 12 & \textbf{0.001672} & 0.000622 & 0.040140 \\
        NARMA10 & IQML-IQP & 10 & 0.003865 & 0.000546 & 0.062016 \\
        NARMA10 & PM-LSTM & 8 & 0.002563 & 0.000692 & 0.050145 \\
        NARMA10 & Pure QNN & 8 & 0.010827 & 0.001963 & 0.103603 \\
        NARMA20 & IQML-HE & 10 & \textbf{0.000779} & 0.000133 & 0.027801 \\
        NARMA20 & IQML-IQP & 16 & 0.000785 & 0.000759 & 0.025587 \\
        NARMA20 & PM-LSTM & 16 & 0.002443 & 0.001520 & 0.047031 \\
        NARMA20 & Pure QNN & 16 & 0.007850 & 0.000470 & 0.088558 \\
        NARMA30 & IQML-HE & 10 & \textbf{0.000486} & 0.000090 & 0.021958 \\
        NARMA30 & IQML-IQP & 10 & 0.001733 & 0.000852 & 0.040131 \\
        NARMA30 & PM-LSTM & 16 & 0.004011 & 0.000433 & 0.063239 \\
        NARMA30 & Pure QNN & 10 & 0.007833 & 0.000845 & 0.088374 \\
    \end{tblr}
    \par\smallskip{\footnotesize Bold values indicate the lowest mean MSE for each NARMA order.}\par
\end{table*}

\section*{Supplementary Note 4: NARMA Training Dynamics}
\refstepcounter{section}
\label{supp-app:narma_training_curves}

\begin{figure*}[htbp]
    \centering
    \includegraphics[width=0.95\textwidth]{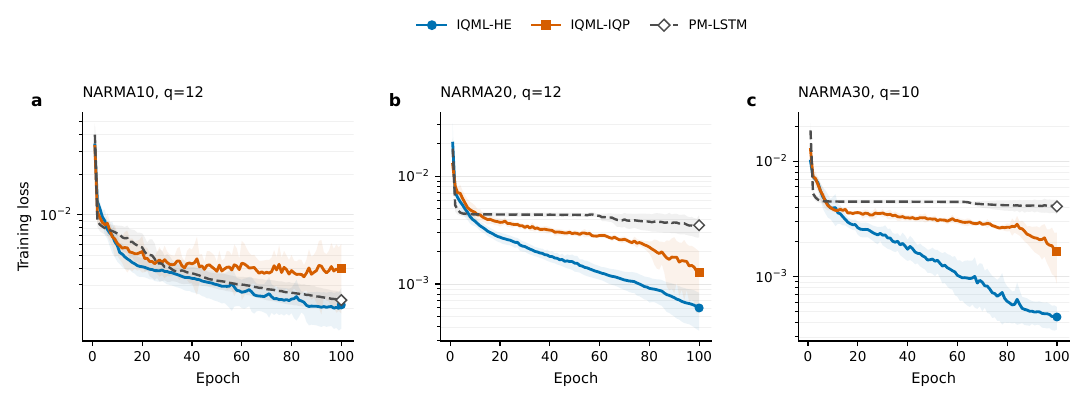}
    \caption{Training loss curves on nonlinear memory tasks. Panels (a), (b), and (c) show NARMA10 at 12 qubits, NARMA20 at 12 qubits, and NARMA30 at 10 qubits, respectively. For each task, the displayed qubit number is selected to maximize the contrast among IQML-HE, IQML-IQP, and PM-LSTM in final test MSE. Blue, orange, and gray curves denote IQML-HE, IQML-IQP, and the parameter-matched LSTM (PM-LSTM). Curves show the mean over five runs, shaded regions show one standard deviation, and terminal markers indicate the final mean training loss.}
    \label{supp-fig:narma_training_curves_app}
\end{figure*}

Supplementary Figure~\ref{supp-fig:narma_training_curves_app} compares the training dynamics on the most discriminative qubit setting for each NARMA order. The selected settings are 12 qubits for NARMA10, 12 qubits for NARMA20, and 10 qubits for NARMA30. Across these cases, IQML-HE converges to a lower training loss than the PM-LSTM baseline and maintains a comparatively narrow variance band. The gap is especially clear for NARMA20 and NARMA30, where the PM-LSTM baseline plateaus at a higher loss. Together with the recurrent-control ablations in Supplementary Note~\ref{supp-app:narma_recurrent_control_ablation}, these results support the quantum branch as an additional nonlinear feature channel for long-memory NARMA dynamics~\cite{Chen2020Temporal,hu2024overcoming}.

Direct module-gradient observations for NARMA and VQE are reported in Supplementary Note~\ref{supp-sec:revision_classical_gradients}.

\section*{Supplementary Note 5: NARMA Recurrent-control Ablations}
\refstepcounter{section}
\label{supp-app:narma_recurrent_control_ablation}

To separate the effect of recurrent quantum control from parameter count and fusion capacity, we ran two additional NARMA ablations at the qubit settings selected in the main NARMA comparison. The non-recurrent IQML ablation keeps the same trainable parameter tree as IQML but resets the LSTM hidden and cell states when generating each quantum-parameter vector, thereby removing recurrent layer-to-layer memory from the PQC control sequence. The classical-projection ablation keeps the same recurrent encoder and fusion interface but replaces the quantum observables by a same-width learned classical projection. Thus, both controls use the same nominal supervised training settings while removing either recurrent quantum control or the PQC feature map.

\begin{table}[!t]
    \centering
    \caption{Supplementary NARMA recurrent-control ablations. The recurrent IQML values are the main repeat-5 results at the selected qubit settings. Non-recurrent IQML resets the parameter-generator memory while keeping the same parameter count. Classical projection replaces the quantum observables by a same-width classical feature projection. Ratios above one indicate larger error than recurrent IQML.}
    \label{supp-tab:narma_recurrent_control_ablation_app}
    \begin{tblr}{
        width=\textwidth,
        colspec={l l c X[1.0,r] X[1.25,r] X[1.25,r] X[1.45,r] X[1.35,r]},
        row{1}={font=\bfseries},
        hline{1,2,Z}={0.6pt},
        colsep=3pt,
        rowsep=2pt,
    }
        Task & Circuit family & Qubits & Recurrent IQML MSE & Non-recurrent IQML MSE & Classical projection MSE & Non-recurrent to recurrent ratio & Projection to recurrent ratio \\
        NARMA10 & HE  & 12 & 0.001672 & 0.002574 & 0.002616 & 1.54 & 1.56 \\
        NARMA10 & IQP & 10 & 0.003865 & 0.002465 & 0.002703 & 0.64 & 0.70 \\
        NARMA20 & HE  & 10 & 0.000779 & 0.001053 & 0.002719 & 1.35 & 3.49 \\
        NARMA20 & IQP & 16 & 0.000785 & 0.002580 & 0.004296 & 3.29 & 5.47 \\
        NARMA30 & HE  & 10 & 0.000486 & 0.002067 & 0.004052 & 4.25 & 8.33 \\
        NARMA30 & IQP & 10 & 0.001733 & 0.002817 & 0.004166 & 1.63 & 2.40 \\
    \end{tblr}
\end{table}

The controls are not intended to replace the main PM-LSTM and Pure QNN comparisons, but they provide a complementary mechanism check because the input pipeline and fusion head remain closely matched. The higher-order NARMA20 and NARMA30 settings show the clearest pattern: the non-recurrent and classical-projection variants have $1.35\times$--$4.25\times$ and $2.40\times$--$8.33\times$ the recurrent IQML error, respectively. The NARMA10 IQP setting is an exception; the recurrent-control advantage is more consistent on the higher-order tasks in this comparison. Supplementary Notes~\ref{supp-sec:revision_fusion_ablation} and~\ref{supp-sec:revision_classical_replacements} give further paired fusion-removal and parameter-matched MLP replacement experiments for the layer-wise model and its full-window extension, respectively.

\section*{Supplementary Note 6: Spin-VQE Optimization and Entanglement Diagnostics}
\refstepcounter{section}
\label{supp-app:spin_vqe_diagnostics}

The spin-chain VQE comparison uses the feed-forward MLP generator as a non-recurrent control for the LSTM generator. Both generators receive the same per-layer physical descriptor vector $\mathbf{x}_{\ell}$, which contains the layer coordinate, annealing features, Hamiltonian coupling and field ratios, disorder strength, system size, circuit depth, and boundary-condition flag. The MLP maps each layer descriptor independently,
\begin{equation}
\begin{aligned}
\mathbf{m}_{\ell}
&=
\tanh\!\left(
\mathbf{x}_{\ell}W_1+\mathbf{b}_1
\right),\\
\delta\boldsymbol{\theta}_{\ell}^{\mathrm{MLP}}
&=
\rho\,
\tanh\!\left(
\mathbf{m}_{\ell}W_2+\mathbf{b}_2
\right),\\
\boldsymbol{\theta}_{\ell}^{\mathrm{MLP}}
&=
\sum_{k=1}^{\ell}
\delta\boldsymbol{\theta}_{k}^{\mathrm{MLP}} .
\end{aligned}
\label{supp-eq:spin_vqe_mlp_generator_app}
\end{equation}
Here $\rho=0.05$ is the residual angle scale. The hidden width of the MLP head was selected separately for each qubit setting to match the trainable-parameter count of the corresponding LSTM generator as closely as possible. Thus, the MLP baseline tests whether a classical nonlinear descriptor-to-angle map is sufficient, while the LSTM baseline tests the additional effect of recurrent memory across circuit depth.

The checkpointed optimization curves in Supplementary Figure~\ref{supp-fig:spin_vqe_checkpointed_app} show the absolute energy deviation of the best-so-far energy checkpoint for the hardest 16-qubit settings. The recurrent generator decreases the energy error more smoothly in deep circuits, whereas the independent and MLP parameterizations often plateau at higher errors. This diagnostic is motivated by the known trainability limitations of deep variational quantum circuits and barren-plateau phenomena~\cite{mcclean2018barren,larocca2025barren}. Direct gradient measurements are reported in Supplementary Notes~\ref{supp-sec:revision_gradient_scaling} and~\ref{supp-sec:revision_training_geometry}.

\begin{figure*}[htbp]
    \centering
    \includegraphics[width=0.95\textwidth]{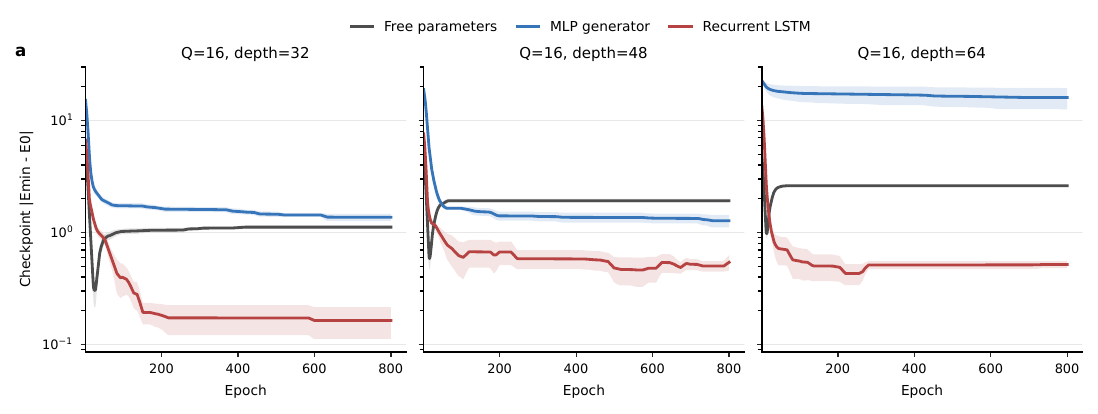}
    \caption{Checkpointed optimization curves for 16-qubit spin chains. Panel (a) contains the depth-32, depth-48, and depth-64 curves from left to right. Each curve reports the absolute deviation of the lowest-energy checkpoint observed up to a given epoch, $|\min_{\tau\leq t}E(\boldsymbol{\Theta}_{\tau})-E_0|$. Gray, blue, and red denote free parameters, the MLP generator, and the recurrent LSTM generator, respectively. Lines and shaded regions show the mean and one standard error of the mean across five independent training runs; both the mean and standard error are smoothed with a 15-epoch moving average.}
    \label{supp-fig:spin_vqe_checkpointed_app}
\end{figure*}

The half-chain entropy diagnostics in Supplementary Figure~\ref{supp-fig:spin_vqe_entropy_app} show that the LSTM generator keeps the maximum half-chain entropy at a small fraction of the theoretical bound in the 16-qubit deep circuits: 0.035, 0.021, and 0.012 for depths 32, 48, and 64, respectively. By contrast, independent optimization reaches approximately 0.26--0.29 of the maximum entropy, and the MLP generator reaches 0.508 at depth 64. Thus, the recurrent parameterization is associated with controlled entanglement growth rather than simply stronger entanglement, consistent with the intended deep-PQC trainability mechanism.

\begin{figure*}[htbp]
    \centering
    \includegraphics[width=0.95\textwidth]{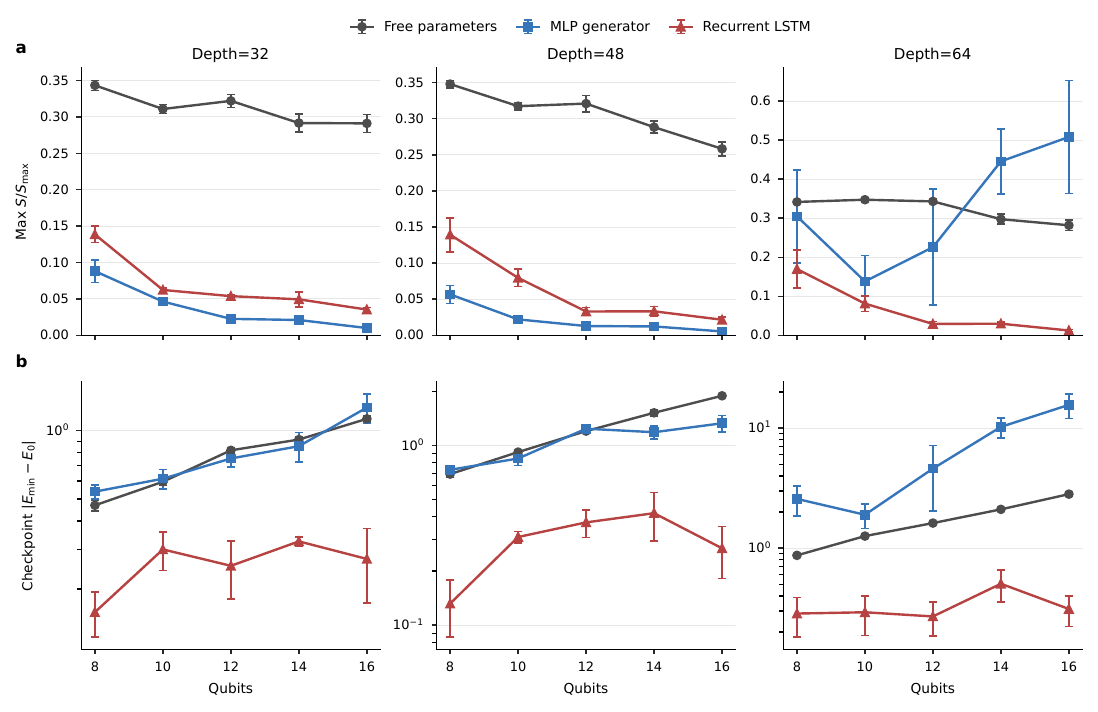}
    \caption{Entanglement and energy-error diagnostics for spin chains. Panel (a) shows the maximum half-chain entropy reached along the optimized circuit, normalized by the theoretical upper bound $S_{\max}=\lfloor N/2\rfloor$ bits. Panel (b) shows the absolute energy error of the lowest-energy checkpoint, $|E_{\min}-E_0|$. Columns show depths 32, 48, and 64. Gray circles, blue squares, and red triangles denote free parameters, the MLP generator, and the recurrent LSTM generator, respectively. Markers and error bars show the mean and standard error over five seeds. The recurrent LSTM generator maintains low entropy fractions in deep circuits. Independent optimization reaches higher fractions across the displayed settings, while the MLP generator shows stronger entanglement growth at depth 64.}
    \label{supp-fig:spin_vqe_entropy_app}
\end{figure*}

\section*{Supplementary Note 7: NARMA Adaptive Quantum Correlation and Entanglement Diagnostics}
\refstepcounter{section}
\label{supp-app:narma_diagnostics}

The definitions and averaging protocol for the adjacent-layer Pearson correlation, the smoothness diagnostic, the half-chain entropy fraction, and the early entanglement-growth slope are given under ``Quantum-control Diagnostics in the main-text Methods. Here we report the task-specific NARMA diagnostic results and their association with predictive performance.

The main-text diagnostics in Fig.~\ref{fig:narma_adaptive_quantum_correlation} compare learned recurrent control with direct-input quantum encoding across NARMA orders and circuit families. Together with the spin-chain VQE entropy sweep in Supplementary Figure~\ref{supp-fig:spin_vqe_entropy_app}, these values indicate that IQML does not simply increase entanglement. Instead, the recurrent module transforms raw temporal inputs or physical control descriptors into smooth and strongly correlated quantum-control parameters, and the resulting circuit states do not rapidly saturate the available half-chain entropy in these diagnostics. This behavior is consistent with the intended trainability mechanism, in which recurrent structure correlates layer parameters and shapes the state trajectory. Direct trainability measurements are reported in Supplementary Notes~\ref{supp-sec:revision_gradient_scaling} and~\ref{supp-sec:revision_training_geometry}.

\begin{figure*}[htbp]
    \centering
    \includegraphics[width=0.95\textwidth]{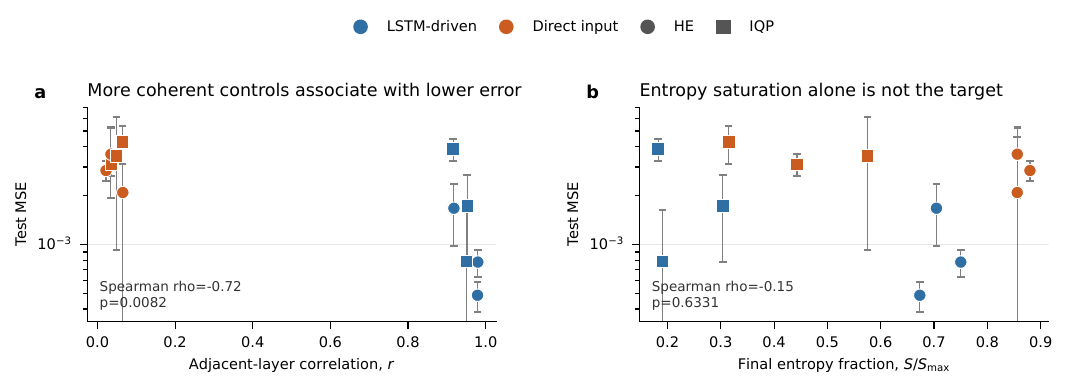}
    \caption{Prediction error and quantum-control diagnostics on nonlinear memory tasks. Each point corresponds to a NARMA order, circuit family, and encoding variant from the diagnostic experiments. The vertical axis reports mean test MSE over five independent training runs on a logarithmic scale; error bars show one standard deviation. Blue and orange indicate LSTM-driven and direct-input encoding, while circles and squares indicate HE and IQP circuits. Panel (a) shows that higher adjacent-layer parameter correlation is associated with lower test error. Panel (b) shows that the final half-chain entropy fraction alone does not explain prediction quality. The annotations give Spearman rank correlations across the 12 configuration means and their two-sided $p$ values.}
    \label{supp-fig:narma_mechanism_performance_link_app}
\end{figure*}

\section*{Supplementary Note 8: ETTm1 Quantum Diagnostics}
\refstepcounter{section}
\label{supp-app:ettm1_quantum_diagnostics}

\begin{figure*}[htbp]
    \centering
    \includegraphics[width=0.95\textwidth]{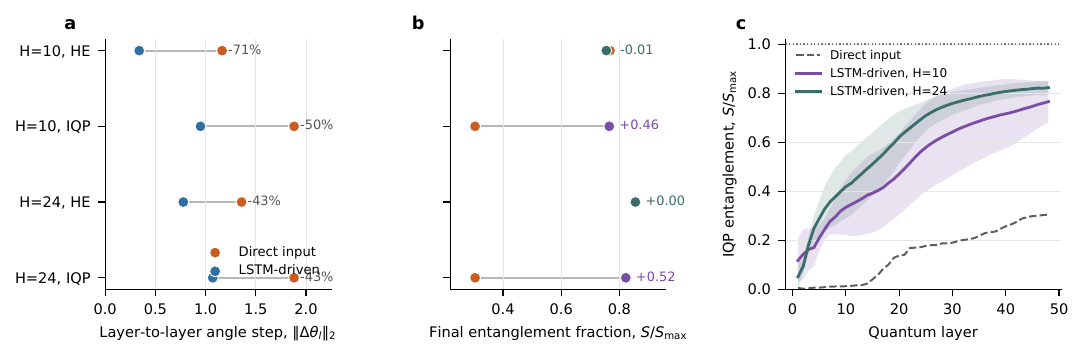}
    \caption{Quantum-control diagnostics for electricity-transformer forecasting. Panel (a) reports the mean adjacent-layer angle step $\|\boldsymbol{\theta}_{\ell+1}-\boldsymbol{\theta}_{\ell}\|_2$ for direct-input (orange) and LSTM-driven (blue) parameter generation. Percent annotations show the relative reduction in the LSTM-driven trajectory. Panel (b) compares the final half-chain entropy fraction $S/S_{\max}$ between the same encodings; teal and purple mark the LSTM-driven HE and IQP circuits. Gray segments in (a,b) join corresponding encodings, with circles for HE and squares for IQP. Panel (c) shows the mean IQP entanglement dynamics across quantum layers: the gray dashed line denotes direct input, and purple and teal lines denote LSTM-driven trajectories at horizons $H=10$ and $H=24$. Diagnostics are averaged over test inputs within each run and then over five independently trained seeds. Shaded regions denote one standard deviation across these five runs; the dotted line marks maximal half-chain entropy.}
    \label{supp-fig:ettm1_quantum_diagnostics_app}
\end{figure*}

We additionally evaluated the layer-wise quantum-control diagnostics on the real-world ETTm1 forecasting benchmark. Because the raw multivariate input windows already vary smoothly in time, the adjacent-layer Pearson correlation is less discriminative than in the synthetic NARMA direct-input comparison. We therefore focus on the layer-to-layer angle step $\|\boldsymbol{\theta}_{\ell+1}-\boldsymbol{\theta}_{\ell}\|_2$ and on the resulting half-chain entropy dynamics. Supplementary Figure~\ref{supp-fig:ettm1_quantum_diagnostics_app} shows that the recurrent hidden-state generator reduces the typical angle jump in all tested ETTm1 settings. For the IQP circuit, the direct-input encoding remains weakly entangling, whereas the recurrent generator produces a substantially higher final entropy fraction and a smoother growth trajectory. The HE circuit already reaches a high entropy fraction under direct input, so the ETTm1 diagnostic should be interpreted as evidence for smoother recurrent control rather than as a universal increase of entanglement.

\section*{Supplementary Note 9: Additional Image-classification Benchmark}
\refstepcounter{section}
\label{supp-app:vision_benchmark}

As an additional non-sequential supervised benchmark, we evaluated IQML on Fashion-MNIST. Each image was partitioned into patch tokens and processed by an LSTM, whose recurrent hidden states generated the quantum parameters; the final LSTM feature and quantum observables were fused before classification. The result is included as a supplementary benchmark rather than a main claim because the full LSTM baseline remains strongest in absolute accuracy. Nevertheless, the qubit sweep in Supplementary Figure~\ref{supp-fig:vision_fashion_feature_fusion_app} shows that the quantum branch is competitive with parameter-matched recurrent baselines at substantially smaller parameter counts, and that the IQP variant improves monotonically over the tested qubit range. In particular, IQML-IQP reached a mean test accuracy of 0.869 at 16 qubits with approximately $1.51\times10^4$ trainable parameters, close to the full LSTM accuracy of 0.880 with $3.48\times10^4$ parameters and above the best PM-LSTM accuracy of 0.866 in the same sweep.

\begin{figure}[t]
    \centering
    \includegraphics[width=0.82\textwidth,height=0.72\textheight,keepaspectratio]{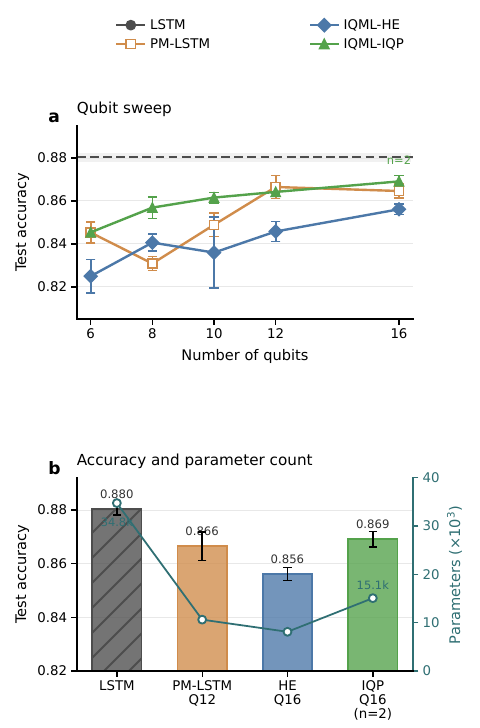}
    \caption{Supplementary Fashion-MNIST image-classification benchmark. Patch-tokenized images are processed by the recurrent branch, and quantum features are fused with the final classical feature before classification. Panel (a) compares test accuracy across qubit settings; blue diamonds, green triangles, orange open squares, and the gray dashed line denote IQML-HE, IQML-IQP, parameter-matched LSTM (PM-LSTM), and full LSTM, respectively. Panel (b) compares the best mean-accuracy setting of each family: colored bars show test accuracy, and the teal line with open circles shows parameter count on the right axis. Error bars and the gray band show one standard deviation around the mean over three seeds, except for 16-qubit IQML-IQP, which uses two seeds.}
    \label{supp-fig:vision_fashion_feature_fusion_app}
\end{figure}

\section*{Supplementary Note 10: Representative Translation Examples}
\refstepcounter{section}
\label{supp-app:translation_examples}

Supplementary Table~\ref{supp-tab:translation_examples_app} shows representative composition-OOD examples from the controlled machine-translation benchmark. The English source gloss is rendered in grammatical form for readability; the controlled source tokens encode the same lexical and compositional content.

\begin{table*}[htbp]
    \centering
    \caption{Supplementary representative composition-OOD translation examples. Light red and green cells distinguish the plain LSTM and IQML-HE predictions, respectively. The accuracy gain is the per-sentence difference in token accuracy between IQML-HE and the plain LSTM.}
    \label{supp-tab:translation_examples_app}
    \begin{tblr}{
        width=\textwidth,
        colspec={X[0.85,l] X[1.05,l] X[1.05,l] X[1.05,l] r},
        row{1}={font=\bfseries},
        hline{1,2,Z}={0.6pt},
        colsep=3.5pt,
        rowsep=3pt,
    }
        English source gloss & German reference & LSTM prediction & IQML-HE prediction & Gain \\
        the green nurse will not study a very old painting tomorrow &
        der gruene pfleger morgen wird nicht studiert ein sehr alte gemaelde &
        \SetCell{bg=lstmerrorbg}
        der kleine arzt gestern nicht bewegt ein sehr silberne apfel &
        \SetCell{bg=iqmlimprovedbg}
        der gruene pfleger morgen wird nicht studiert ein sehr alte gemaelde &
        \SetCell{bg=gainbg}
        0.909 \\
        the blue writer will not repair a very happy machine tomorrow &
        der blaue schriftsteller morgen wird nicht repariert ein sehr froehliche maschine &
        \SetCell{bg=lstmerrorbg}
        der junge schriftsteller gestern hat nicht traegt ein sehr leise markt &
        \SetCell{bg=iqmlimprovedbg}
        der blaue schriftsteller morgen wird nicht repariert ein sehr froehliche maschine &
        \SetCell{bg=gainbg}
        0.545 \\
        the young cat will not clean a very red book quickly &
        der junge katze schnell wird nicht reinigt ein sehr rote buch &
        \SetCell{bg=lstmerrorbg}
        der silberne ingenieur vorsichtig nicht oeffnet ein sehr junge bruecke &
        \SetCell{bg=iqmlimprovedbg}
        der junge katze schnell wird traegt ein sehr rote buch &
        \SetCell{bg=gainbg}
        0.364 \\
        the difficult teacher will not study a very young movie tomorrow &
        der schwierige lehrer morgen wird nicht studiert ein sehr junge film &
        \SetCell{bg=lstmerrorbg}
        der gruene roboter morgen nicht schliesst ein sehr gruene stadt &
        \SetCell{bg=iqmlimprovedbg}
        der schwierige lehrer morgen wird traegt ein sehr junge film &
        \SetCell{bg=gainbg}
        0.273 \\
    \end{tblr}
\end{table*}

\section*{Supplementary Note 11: MLP-context Baseline for Translation}
\refstepcounter{section}
\label{supp-app:translation_mlp_context}

The MLP-context baseline was included to test whether the translation gains could be explained simply by giving the recurrent decoder an additional low-dimensional classical context vector, rather than by evaluating a quantum circuit. It uses the same encoder--decoder LSTM backbone, token embeddings, hidden dimension, training split, optimizer, and autoregressive decoding protocol as the IQML translation models, but it replaces the PQC by a two-layer classical bottleneck network. For a hidden state $\mathbf{h}$, the additional context feature is
\begin{equation}
\begin{aligned}
\mathbf{z}(\mathbf{h})
&=
\mathrm{GELU}
\left(
W_1^{T}\,\mathrm{RMSNorm}(\mathbf{h})+\mathbf{b}_1
\right),\\
\mathbf{c}_{\mathrm{MLP}}(\mathbf{h})
&=
\tanh\!\left[
W_2^{T}\,\mathbf{z}(\mathbf{h})+\mathbf{b}_2
\right],
\end{aligned}
\label{supp-eq:mlp_context_feature}
\end{equation}
where $W_1\in\mathbb{R}^{d_h\times d_b}$, $W_2\in\mathbb{R}^{d_b\times N}$, $d_h=72$ is the LSTM hidden dimension, $d_b=16$ is the bottleneck width, and $N$ is the nominal qubit number used to set the feature width. Thus $\mathbf{c}_{\mathrm{MLP}}\in[-1,1]^N$ has the same dimension as the measured quantum feature vector in the corresponding IQML run, but it is produced entirely by a classical feed-forward network.

The baseline is inserted at the same two locations as the quantum branch. First, the final encoder hidden state is mapped to $\mathbf{c}_{\mathrm{MLP}}(\mathbf{h}^{\mathrm{enc}}_T)$ and repeated across decoder time steps, so that the decoder input at step $t$ is
\begin{equation}
\mathbf{x}^{\mathrm{dec}}_t
=
\left[
\mathbf{e}(y_{t-1})
\parallel
\mathbf{h}^{\mathrm{enc}}_T
\parallel
\mathbf{c}_{\mathrm{MLP}}(\mathbf{h}^{\mathrm{enc}}_T)
\right].
\label{supp-eq:mlp_context_decoder_input}
\end{equation}
Second, after the decoder LSTM produces its hidden state $\mathbf{h}^{\mathrm{dec}}_t$, the same bottleneck network is applied stepwise and concatenated with the decoder state before the output projection:
\begin{equation}
\mathbf{o}_t
=
W_{\mathrm{out}}
\left[
\mathbf{h}^{\mathrm{dec}}_t
\parallel
\mathbf{c}_{\mathrm{MLP}}(\mathbf{h}^{\mathrm{dec}}_t)
\right]
\!+\mathbf{b}_{\mathrm{out}} .
\label{supp-eq:mlp_context_output}
\end{equation}

This baseline adds a nonlinear context path at both the encoder and decoder sides, with the added feature width explicitly tied to $N$. However, it does not contain a quantum state, entangling circuit, measurement, or layer-wise recurrent quantum-control trajectory. Its role is to compare an extra low-dimensional nonlinear context module with the PQC feature branch.

\section*{Supplementary Note 12: Noise Robustness Analysis}
\refstepcounter{section}
\label{supp-app:noise_robustness}

\subsection*{Noise Configuration}

When deploying quantum circuits on real quantum computers, the system is subjected to interference from various types of noise. We consider a tensor product of local noise channels after each layer of the quantum branch, with the clean-trained weights fixed. Let $\mathcal{U}=\mathcal{U}_L\circ\cdots\circ\mathcal{U}_1$ denote the ideal unitary channel and $\mathcal{F}=\mathcal{N}_L\circ\mathcal{U}_L\circ\cdots\circ\mathcal{N}_1\circ\mathcal{U}_1$ the noisy circuit channel. For a fixed circuit, the effective output channel $\mathcal{E}=\mathcal{F}\circ\mathcal{U}^{-1}$ is CPTP and maps the ideal output $\rho_M$ to the noisy output; $\mathcal{U}^{-1}$ is the inverse unitary channel. For an observable $O$ and ideal expectation $\mu=\mathrm{Tr}(O\rho_M)$, the noisy observation is
\begin{equation}
\tilde{\mu}
\;=\; \mathrm{Tr}\!\big(O\,\mathcal{E}(\rho_M)\big)
\;=\; \mathrm{Tr}\!\big(\mathcal{E}^\ast(O)\,\rho_M\big),
\label{supp-eq:noisy_expectation}
\end{equation}
where $\mathcal{E}^\ast$ is the Heisenberg dual representation. To analyze the effect of noise on the expectation value, we expand $O$ in the Pauli basis as $O=\sum_\nu c_\nu P_\nu$, with $P_\nu=\bigotimes_j \sigma_j$. This paper involves four types of channels, whose Heisenberg action on single-qubit Pauli operators is as follows.

\paragraph{Depolarizing.}
Using the Pauli-error probability $p$ of the numerical simulations, let $\mathcal{D}_p(\rho)=(1-p)\rho+\tfrac{p}{3}(X\rho X+Y\rho Y+Z\rho Z)$. Then we have
\begin{equation}
\begin{split}
        & \mathcal{D}_p^\ast(I)=I,\qquad  \\
     & \mathcal{D}_p^\ast(\sigma_a)=\lambda_{\mathrm{dep}}\sigma_a,\quad  \\
    & \lambda_{\mathrm{dep}}=1-\frac{4p}{3}.
\end{split}
\label{supp-eq:depolarizing_dual}
\end{equation}

\paragraph{Phase Damping.}
Decay of Z-basis coherence:
\begin{equation}
    \begin{split}
        &\mathcal{P}_{p_z}^\ast(I)=I,\quad \\
&\mathcal{P}_{p_z}^\ast(X)=\lambda_\perp X,\quad  \\
&\mathcal{P}_{p_z}^\ast(Y)=\lambda_\perp Y,\quad  \\
&\mathcal{P}_{p_z}^\ast(Z)=Z,
    \end{split}
\label{supp-eq:phase_dual}
\end{equation}
The phase-flip channel has $\lambda_\perp=1-2p_z$, whereas phase damping with parameter $\lambda$ has $\lambda_\perp=\sqrt{1-\lambda}$.

\paragraph{Bit Flip}
Let $\mathcal{B}_{p_x}(\rho)=(1-p_x)\rho+p_x X\rho X$. Then we have
\begin{equation}
    \begin{split}
       & \mathcal{B}_{p_x}^\ast(I)=I,\quad \\
& \mathcal{B}_{p_x}^\ast(X)=X,\quad \\
& \mathcal{B}_{p_x}^\ast(Y)=\lambda_{\mathrm{bf}} Y,\quad \\
& \mathcal{B}_{p_x}^\ast(Z)=\lambda_{\mathrm{bf}} Z,\quad \\
& \lambda_{\mathrm{bf}}=1-2p_x.
    \end{split}
\label{supp-eq:bitflip_dual}
\end{equation}

\paragraph{Amplitude Damping}
In Kraus form with parameter $\gamma$:
\begin{equation}
K_0=\begin{pmatrix}1&0\\0&\sqrt{1-\gamma}\end{pmatrix},\qquad
K_1=\begin{pmatrix}0&\sqrt{\gamma}\\0&0\end{pmatrix},
\label{supp-eq:amplitude_kraus}
\end{equation}
Then we have
\begin{equation}
   \begin{split}
        & \mathcal{A}_\gamma^\ast(I)=I,\quad  \\
& \mathcal{A}_\gamma^\ast(X)=\sqrt{1-\gamma}\,X,\quad  \\
& \mathcal{A}_\gamma^\ast(Y)=\sqrt{1-\gamma}\,Y,\quad \\
& \mathcal{A}_\gamma^\ast(Z)=(1-\gamma)\,Z+\gamma\,I. \\
   \end{split}
\label{supp-eq:amplitude_dual}
\end{equation}
Unlike the first three "pure contraction" channels, amplitude damping introduces an affine bias towards $I$ on $Z$ axis.

Intervening circuit gates can mix Pauli components, so the effective channel need not be diagonal in the Pauli basis. With $P_0=I$, its exact action is
\begin{equation}
\begin{aligned}
\mathcal{E}^\ast(P_\nu)&=\sum_\mu T_{\mu\nu}P_\mu,\\
T_{\mu\nu}&=2^{-N}\mathrm{Tr}\!\left[P_\mu\mathcal{E}^\ast(P_\nu)\right].
\end{aligned}
\label{supp-eq:pauli_effective_noise}
\end{equation}
The identity component gives a constant shift, while the other components retain the effects of Pauli mixing and the lower-weight terms generated by amplitude damping. Thus
\begin{equation}
\mathcal{E}^\ast(O)=\sum_{\mu,\nu}c_\nu T_{\mu\nu}P_\mu .
\label{supp-eq:noisy_observable_pauli}
\end{equation}

In the numerical experiments, the noise channels are evaluated by statevector Monte Carlo trajectories rather than by density-matrix propagation. This choice keeps the simulation compatible with the pure-state TensorCircuit/JAX backend and avoids the $4^N$ density-matrix memory scaling. The trajectory estimator, channel sampling rules, and finite-trajectory averaging are described in Supplementary Note~\ref{supp-app:noise_mc}.

\begin{figure*}[htbp]
    \centering
    \includegraphics[width=0.95\textwidth]{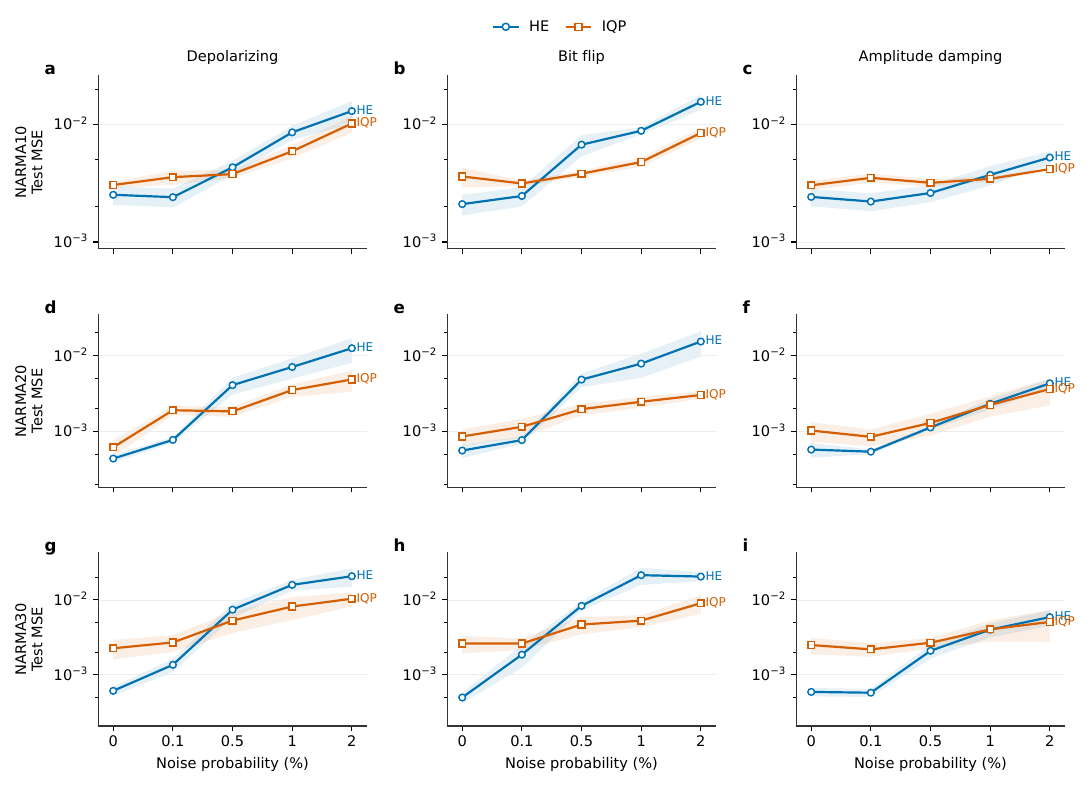}
    \caption{Inference-time noise robustness on nonlinear memory tasks. Panels (a--c), (d--f), and (g--i) show NARMA10, NARMA20, and NARMA30, respectively; within each row, columns show depolarizing, bit-flip, and amplitude-damping noise. Blue circles and orange squares denote HE and IQP circuits. Each noise channel is applied locally after every quantum layer. Curves show the mean noisy test MSE over five repeated runs, and shaded regions indicate the standard error of the mean. The reported simulations use $R=512$ trajectories, trajectory chunks of 64, and sample chunks of 16.}
    \label{supp-fig:narma_noise_mc}
\end{figure*}

\begin{figure*}[htbp]
    \centering
    \includegraphics[width=0.95\textwidth]{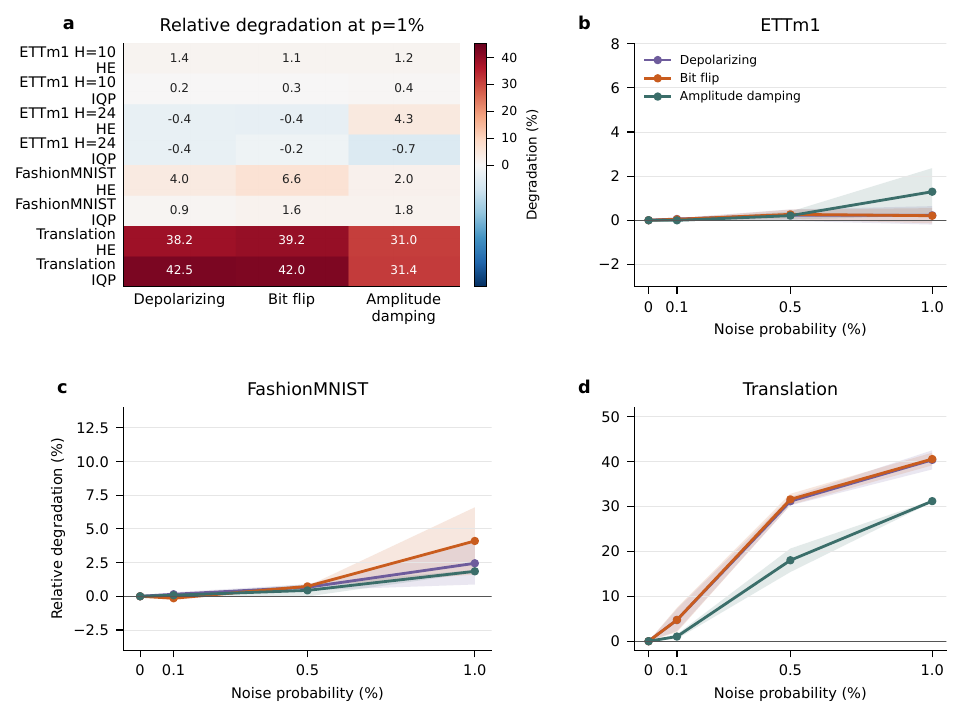}
    \caption{Cross-task inference-time noisy evaluation at eight qubits. The trained clean IQML models are evaluated under local depolarizing, bit-flip, and amplitude-damping channels applied after each quantum layer. Panel (a) reports the relative performance degradation at $p=1\%$ for ETTm1 forecasting, Fashion-MNIST classification, and controlled translation, separated by circuit family; colors and cell values show the percentage degradation. For forecasting, degradation is the relative increase in MSE; for classification and translation, it is the relative decrease in accuracy. Each task--circuit configuration uses three independent training runs. Panels (b), (c), and (d) show the corresponding task-level degradation curves, averaging the four configuration means for ETTm1 (two horizons and two circuit families) and the two circuit-family means for each of Fashion-MNIST and translation. Purple, orange, and teal denote depolarizing, bit-flip, and amplitude-damping noise; shaded regions indicate one standard error across these configuration means. Each quantum evaluation uses $R=256$ statevector Monte Carlo trajectories with trajectory chunks of 64.}
    \label{supp-fig:q8_task_noise_performance}
\end{figure*}

\subsection*{Semi-quantitative Characterization of Observable System Bias and Noisy Loss Function}

The Monte Carlo results in Supplementary Figure~\ref{supp-fig:narma_noise_mc} confirm that the clean and noisy evaluations coincide at $p=0$, validating the trajectory estimator and the evaluation pipeline. As the noise probability increases, bit-flip and depolarizing channels induce the strongest degradation, while amplitude damping is generally milder in the tested settings. The degradation is most visible on the higher-order NARMA20 and NARMA30 tasks, indicating that the quantum feature extractor remains useful but becomes increasingly sensitive to inference-time local noise when the prediction target depends on longer nonlinear memory.

The supplementary cross-task evaluation in Supplementary Figure~\ref{supp-fig:q8_task_noise_performance} shows that this sensitivity is task dependent. ETTm1 forecasting and Fashion-MNIST classification remain comparatively stable at the tested noise levels, whereas the autoregressive translation model degrades much more sharply, especially under bit-flip and depolarizing noise. This is consistent with the architecture: the translation model uses quantum features in both the encoder and decoder, so perturbations to the quantum branch can compound across token-generation steps.

We next give a semi-quantitative characterization of the noisy results. For the noise channels defined above, the ideal and noisy expectations are $\mu=\mathrm{Tr}(O\rho_M)$ and $\tilde{\mu}=\mathrm{Tr}(\mathcal{E}^\ast(O)\rho_M)$, respectively. The systematic bias is
\begin{equation}
\begin{aligned}
b
&\equiv
\tilde{\mu}-\mu\\
&=
\sum_{\mu,\nu}c_\nu(T_{\mu\nu}-\delta_{\mu\nu})
\langle P_\mu\rangle_{\rho_M} .
\end{aligned}
\label{supp-eq:noise_bias}
\end{equation}
Since $|\langle P_\mu\rangle_{\rho_M}|\le 1$, this gives the upper bound
\begin{equation}
\begin{aligned}
|b|
&\le
\sum_\nu |c_\nu|\sum_\mu|T_{\mu\nu}-\delta_{\mu\nu}| .
\end{aligned}
\label{supp-eq:noise_bias_bound}
\end{equation}
For comparison, consider $L$ concatenated layers of local noise without intervening circuit gates. Define $k_{X,Y}(P_\nu)$ as the count of transverse ($X/Y$) components, $k_Z(P_\nu)$ as the count of $Z$ components, $w(P_\nu)$ as the non-identity weight, and $k_{Y,Z}(P_\nu)$ as the count of $Y/Z$ components. In this restricted case, the coefficient of the original Pauli string is
\begin{equation}
\begin{aligned}
\Lambda_\nu
&=
\prod_{\ell=1}^{L}\Big[
\lambda_{\mathrm{dep},\ell}^{\,w(P_\nu)}
\lambda_{\perp,\ell}^{\,k_{X,Y}(P_\nu)}
\lambda_{\mathrm{bf},\ell}^{\,k_{Y,Z}(P_\nu)}
\\
&\quad\times
(1-\gamma_\ell)^{\,k_Z(P_\nu)}
\left(\sqrt{1-\gamma_\ell}\right)^{\,k_{X,Y}(P_\nu)}\Big].
\end{aligned}
\label{supp-eq:pauli_contraction}
\end{equation}
Amplitude damping also generates lower-weight terms, retained in Eq.~(\ref{supp-eq:pauli_effective_noise}). A terminal phase-damping channel leaves a $Z$-type observable unchanged. This invariance does not extend to noise inserted between circuit layers, because subsequent gates can mix longitudinal and transverse components. The layerwise simulations retain the full noisy circuit evolution.

A finite number of independent measurement shots $S$ would introduce statistical noise with zero mean and variance at most $\|O\|^2/S$. Finite-shot measurement is an analytical extension here, not an additional sampling step in the reported statevector calculations. For a fixed input and trained model, write a noisy scalar observation as $\tilde{\mu}=\mu+b+\zeta$, where $\mathbb{E}[\zeta]=0$ and $\mathrm{Var}(\zeta)=\sigma^2$. Consider the illustrative observable-level squared error $L_2=(y-\mu)^2$; this is not an auxiliary quantum-branch loss used in training. Direct expansion gives the upper bound
\begin{equation}
\begin{aligned}
\mathbb{E}\!\left[
L_2(\mathrm{noisy})
\right]
-
L_2(\mathrm{clean})
&\le
b^2
+
2\,|y-\mu|\,|b|
+
\sigma^2 .
\end{aligned}
\label{supp-eq:noisy_loss_general}
\end{equation}
If $|y|\le 1$ and $|\mu|\le 1$, then $|y-\mu|\le 2$, and we get
\begin{equation}
\begin{aligned}
\mathbb{E}\!\left[
L_2(\mathrm{noisy})
\right]
-
L_2(\mathrm{clean})
&\le
b^2
+
4|b|
+
\sigma^2 .
\end{aligned}
\label{supp-eq:noisy_loss_bounded}
\end{equation}
For the actual hybrid regression model, let $\hat y$ be the clean final prediction and $\mathbf{z}_q$ its quantum-feature vector. Suppose the feature perturbation is $\delta\mathbf{z}_q=\mathbf{b}+\boldsymbol{\zeta}$, with $\mathbb{E}[\boldsymbol{\zeta}]=0$ and covariance $\Sigma$. Holding the trained weights and classical input fixed, a local linearization gives $\delta\hat y\approx\mathbf{g}_q^T\delta\mathbf{z}_q$, where $\mathbf{g}_q=\nabla_{\mathbf{z}_q}\hat y$ includes any feature normalization and readout operations. With $e=y-\hat y$, the corresponding squared-error change is approximated by
\begin{equation}
\begin{aligned}
\mathbb{E}\!\left[
L(\mathrm{noisy})
\right]
-
L(\mathrm{clean})
&\approx -2e\,\mathbf{g}_q^T\mathbf{b}\\
&\quad +(\mathbf{g}_q^T\mathbf{b})^2+\mathbf{g}_q^T\Sigma\mathbf{g}_q,
\end{aligned}
\label{supp-eq:hybrid_noisy_loss_bound}
\end{equation}
This expression applies to the locally linearized prediction, with higher-order head-response terms omitted; it is not a global bound for the nonlinear fusion model. It separates bias, variance, and readout sensitivity, but does not guarantee that a residual architecture is more noise-robust. The Monte Carlo evaluations reported above use the full trained prediction function rather than this approximation.

\section*{Supplementary Note 13: Statevector Monte Carlo Noise Simulation}
\refstepcounter{section}
\label{supp-app:noise_mc}

The NARMA noise robustness experiments use a statevector Monte Carlo trajectory method. This choice is motivated by the circuit sizes used in the main experiments, since propagating density matrices would require memory scaling as $4^N$, whereas trajectory simulation keeps the statevector scaling $2^N$ and is therefore compatible with the JAX-compiled TensorCircuit implementation. For each trained IQML model and each selected test sample, we first compute the LSTM-generated parameter sequence $\boldsymbol{\Theta}=\{\boldsymbol{\theta}_1,\ldots,\boldsymbol{\theta}_L\}$. The noisy quantum feature is then estimated by averaging over $R$ stochastic pure-state trajectories,
\begin{equation}
\begin{aligned}
\widehat{\mathbf{z}}_{\mathrm{noisy}}(\boldsymbol{\Theta})
&=
\frac{1}{R}\sum_{r=1}^{R}
\mathbf{z}^{(r)}(\boldsymbol{\Theta}),\\
\mathbf{z}^{(r)}_\nu
&=
\bra{\psi_L^{(r)}}Z_\nu\ket{\psi_L^{(r)}} .
\end{aligned}
\label{supp-eq:mc_feature_estimator}
\end{equation}
In the reported NARMA noise runs, $R=512$ trajectories were used for the completed $t512$ batch, with trajectory chunks of 64 and sample chunks of 16 in the JAX implementation. Subsequent runs can use $R=256$ when a lower-variance estimate is not required, but the reported $t512$ results are kept internally consistent.

Each trajectory evolves by alternating an ideal parameterized quantum layer and a stochastic local noise layer. If $U_\ell(\boldsymbol{\theta}_\ell)$ denotes the HE or IQP unitary at layer $\ell$, the trajectory state satisfies
\begin{equation}
\begin{aligned}
\ket{\phi_\ell^{(r)}}
&=
U_\ell(\boldsymbol{\theta}_\ell)
\ket{\psi_{\ell-1}^{(r)}},\\
\ket{\psi_\ell^{(r)}}
&=
\mathcal{N}_{\ell}^{(r)}
\ket{\phi_\ell^{(r)}} ,
\end{aligned}
\label{supp-eq:noisy_trajectory_update}
\end{equation}
where $\mathcal{N}_{\ell}^{(r)}$ denotes the sampled sequence of local updates, including conditional state normalization for amplitude damping. For bit-flip noise, the sampled operator on qubit $j$ is
\begin{equation}
M_{j}^{(r)}
=
\begin{cases}
X_j, & \xi_j^{(r)}<p,\\
I_j, & \xi_j^{(r)}\ge p,
\end{cases}
\qquad
\xi_j^{(r)}\sim \mathcal{U}(0,1).
\label{supp-eq:mc_bitflip}
\end{equation}
For phase-flip noise, $X_j$ in Eq.~(\ref{supp-eq:mc_bitflip}) is replaced by $Z_j$. For depolarizing noise, the sampled single-qubit event is
\begin{equation}
M_j^{(r)}
=
\begin{cases}
I_j, & \xi_j^{(r)}<1-p,\\
X_j, & 1-p\le \xi_j^{(r)}<1-\frac{2p}{3},\\
Y_j, & 1-\frac{2p}{3}\le \xi_j^{(r)}<1-\frac{p}{3},\\
Z_j, & 1-\frac{p}{3}\le \xi_j^{(r)}.
\end{cases}
\label{supp-eq:mc_depolarizing}
\end{equation}
This sampling convention realizes the channel
\begin{equation}
\mathcal{D}_p^{\mathrm{MC}}(\rho)
=(1-p)\rho+\frac{p}{3}\left(X\rho X+Y\rho Y+Z\rho Z\right),
\label{supp-eq:mc_depolarizing_channel}
\end{equation}
This is the convention used in Eq.~(\ref{supp-eq:depolarizing_dual}); it equals $(1-q)\rho+qI/2$ with $q=4p/3$.

Amplitude damping is implemented using quantum-jump trajectories with the Kraus operators in Eq.~(\ref{supp-eq:amplitude_kraus}). Set $\ket{\chi_{\ell,0}^{(r)}}=\ket{\phi_\ell^{(r)}}$. For the sequential event on qubit $j$, the jump probability is
\begin{equation}
p_{\mathrm{jump},j}
=
\gamma\,\bra{\chi_{\ell,j-1}^{(r)}}\Pi_{1}^{(j)}\ket{\chi_{\ell,j-1}^{(r)}},
\qquad
\Pi_{1}^{(j)}=\ket{1}\bra{1}_j .
\label{supp-eq:mc_amplitude_jump_probability}
\end{equation}
If the jump occurs, $K_1$ is applied; otherwise $K_0$ is applied. The conditional state is normalized after each sampled Kraus event:
\begin{equation}
\ket{\chi_{\ell,j}^{(r)}}
=
\frac{K_{a_j}^{(j)}\ket{\chi_{\ell,j-1}^{(r)}}}
{\left\|K_{a_j}^{(j)}\ket{\chi_{\ell,j-1}^{(r)}}\right\|_2},
\qquad
a_j\in\{0,1\}.
\label{supp-eq:mc_amplitude_update}
\end{equation}
After all qubits, $\ket{\psi_\ell^{(r)}}=\ket{\chi_{\ell,N}^{(r)}}$. The estimator in Eq.~(\ref{supp-eq:mc_feature_estimator}) is unbiased for the noisy expectation value associated with the sampled channel, and its standard error decreases as $O(R^{-1/2})$ for fixed circuit, observable, and input sample. The resulting noisy quantum features are passed through the same trained fusion network as the clean features, so the noise analysis isolates inference-time quantum noise rather than retraining effects.

\section*{Supplementary Note 14: Classical-generator gradient observations}
\refstepcounter{section}
\label{supp-sec:revision_classical_gradients}

\begin{figure*}[htbp]
\centering
\includegraphics[width=0.95\textwidth]{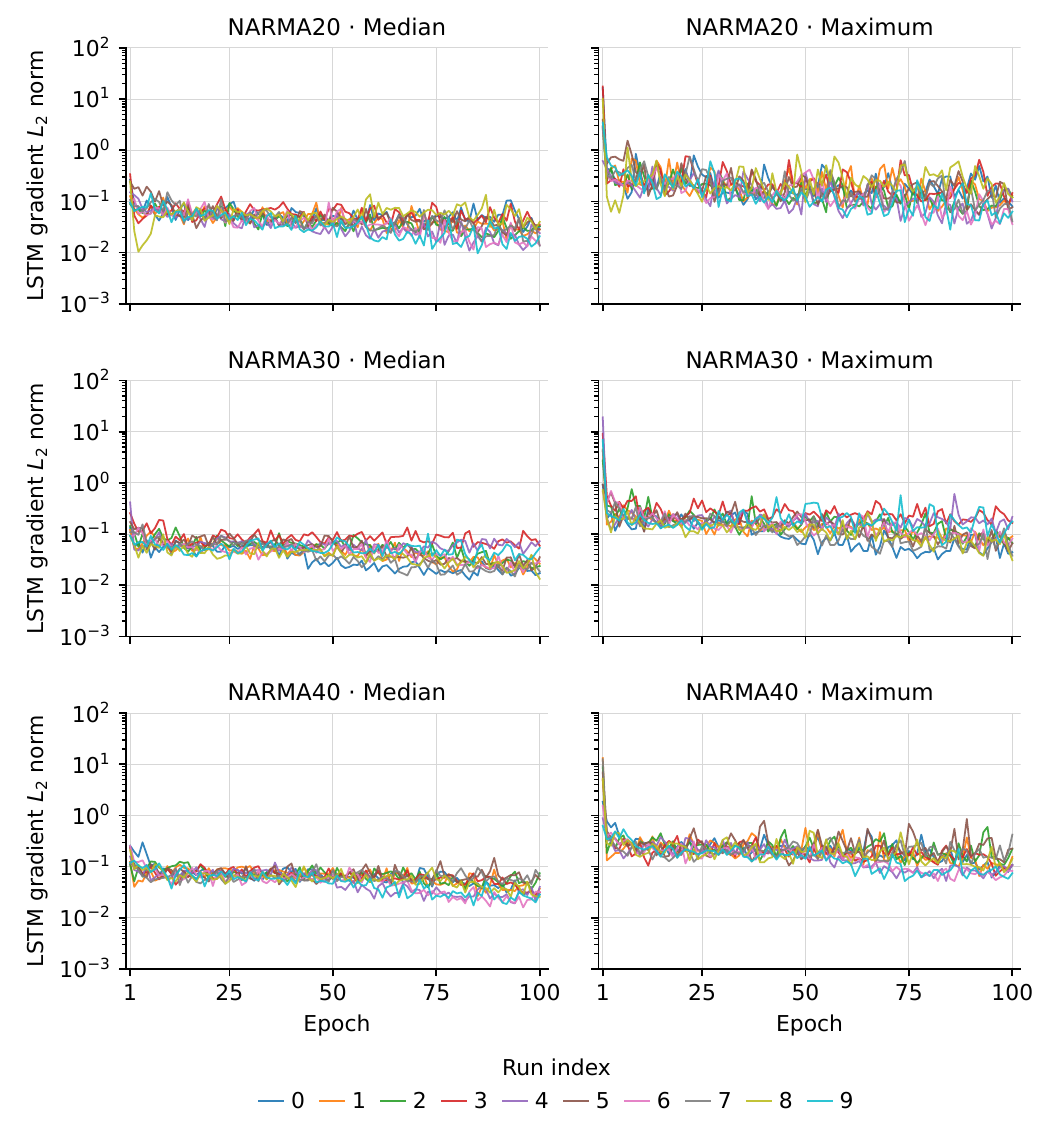}
\caption{Recurrent-network parameter-gradient trajectories without clipping. Rows show NARMA20, NARMA30, and NARMA40, with ten repetitions per task. Columns show the median and maximum minibatch norm in each epoch; all minibatches, including smaller final batches, enter these unsmoothed summaries. Colors identify repetitions within each task and do not imply shared seeds across tasks. Vertical axes have a common logarithmic scale.}
\label{supp-fig:revision_narma_gradients}
\end{figure*}

We recorded module-specific parameter gradients during training to examine the classical controller's optimization behavior. Ten complete-IQML runs per NARMA task used 10 qubits, hidden width 16, 1,652 trainable parameters, Adam at 0.003, 100 epochs, batch size 32, and no gradient clipping. Window lengths and circuit depths were 25, 35, and 45 for NARMA20, NARMA30, and NARMA40. All 112,000 recorded minibatch losses and module-gradient norms were finite. Supplementary Table~\ref{supp-tab:revision_narma_gradients} reports the Euclidean norm over all LSTM weights and biases before each update. The within-epoch median declined from the first ten to the last ten epochs in 29 of 30 runs; the maximum occurred at epoch 1 in 29 runs and at epoch 3 in one NARMA30 run (Supplementary Figure~\ref{supp-fig:revision_narma_gradients}). Brief gradient spikes therefore occurred without preventing loss reduction in these runs.

\begin{table}[htbp]
\centering\small
\caption{Unclipped LSTM parameter-gradient norms for complete IQML. Each task contains ten runs and includes every minibatch update.}
\label{supp-tab:revision_narma_gradients}
\begin{tabular}{lrrr}
\toprule
Task & Updates & Median & Maximum \\
\midrule
NARMA20 & 38,000 & 0.04166 & 17.52363 \\
NARMA30 & 37,000 & 0.04675 & 19.03076 \\
NARMA40 & 37,000 & 0.05838 & 13.20149 \\
\bottomrule
\end{tabular}
\end{table}

Separate VQE diagnostics used the original training entrypoint and its physical input features at 8 qubits/32 layers and 16 qubits/48 layers. Each configuration was run for 800 Adam updates at 0.003, with and without global clipping at 0.5, using the same initialization within each pair. Recording the LSTM and angle-projection gradients separately reproduced the original-entrypoint generator-gradient trajectory at every clipped update. All four runs had finite gradients and final energies below their initial values. The unclipped 16-qubit LSTM's median gradient norm rose 4.44-fold between the first and last 100 updates (Supplementary Table~\ref{supp-tab:revision_vqe_classical_gradients}). Clipping was active at every update when enabled and gave a lower final energy within both pairs. These measurements identify classical gradient fluctuations that remain relevant to IQML training; they use one initialization per configuration and measure parameter gradients rather than recurrent-state Jacobians.

\begin{table}[htbp]
\centering\small
\caption{VQE LSTM parameter-gradient norms before clipping. Each row contains 800 observations. The clipped and unclipped runs share their initialization within each circuit configuration.}
\label{supp-tab:revision_vqe_classical_gradients}
\begin{tabular}{llrrr}
\toprule
Qubits/layers & Clipping & First 100 median & Last 100 median & Maximum \\
\midrule
8/32 & 0.5 & 2.2199 & 3.8788 & 22.8823 \\
8/32 & None & 1.0796 & 1.7715 & 22.8760 \\
16/48 & 0.5 & 8.0076 & 8.4739 & 54.0356 \\
16/48 & None & 2.1936 & 9.7349 & 54.0372 \\
\bottomrule
\end{tabular}
\end{table}

\section*{Supplementary Note 15: Fusion removal and a parameter-matched classical replacement}
\refstepcounter{section}
\label{supp-sec:revision_fusion_ablation}

The fixed-readout ablation retains the recurrent encoder, shared angle generator, and PQC of the layer-wise NARMA model, while removing the classical prediction head and fusion MLP. Its prediction is
\begin{equation}
\hat y_{\rm fixed}(\mathbf x)=\frac{1}{10}\sum_{\nu=1}^{10}\operatorname{Tr}\!\left[Z_\nu\rho_L(\mathbf x)\right].
\label{supp-eq:revision_fixed_readout}
\end{equation}
There are no trainable readout weights or affine calibration; the encoder and angle generator are trained jointly from prediction MSE. Removing the heads reduces the total parameter count from 1,652 to 1,322. This differs from the Pure QNN baseline, which removes the recurrent encoder and retains a classical readout.

We trained five paired repetitions on NARMA20 and ten each on NARMA30/40. Each pair shares its data, initial values of common parameters, and minibatch order. The 2,000-point sequences were windowed and split chronologically 60/20/20; all models used 10 qubits, hidden width 16, windows/depths of 25/35/45, 100 Adam epochs at 0.003, batch size 32, and no clipping. Test MSE is evaluated at the lowest-validation-MSE checkpoint. Complete IQML reduces mean test error by 64.0\%, 62.7\%, and 77.1\% relative to the fixed readout (Supplementary Table~\ref{supp-tab:revision_fusion_ablation}). The fixed readout still beats the training-target-mean predictor in every repetition, showing that the recurrently generated quantum observables contain predictive information.

A complementary comparison retains both heads and replaces the angle generator and PQC by a $16\to6\to10$ MLP applied to the arithmetic mean of the hidden sequence. The MLP has a ReLU hidden layer and linear output. The resulting model has 1,654 parameters, a 0.12\% difference from IQML. Each task has ten paired repetitions with the same protocol; these are separate training runs from the fusion-removal experiment and are not pooled. IQML has lower mean MSE on all three tasks, with lower error in 3/10, 8/10, and 10/10 pairs. Together, the comparisons support the contribution of the complete hybrid architecture, with the most consistent replacement benefit on NARMA30/40.

\begin{table}[htbp]
\centering\small
\caption{Fusion-removal and classical-replacement experiments for the original layer-wise model. Entries are test MSE ($\times10^{-3}$), mean $\pm$ sample standard deviation. The two experiments have their own IQML runs; the fusion-removal comparison uses five/ten/ten repetitions and the replacement comparison uses ten per task. Parameter counts are 1,652 (IQML), 1,322 (fixed readout), and 1,654 (MLP replacement).}
\label{supp-tab:revision_fusion_ablation}
\begin{tabular}{llrr}
\toprule
Experiment & Task & Complete IQML & Ablated/replaced model \\
\midrule
Fusion removal & NARMA20 & $0.506\pm0.146$ & $1.407\pm1.223$ \\
 & NARMA30 & $0.458\pm0.275$ & $1.229\pm0.759$ \\
 & NARMA40 & $0.627\pm0.401$ & $2.740\pm1.179$ \\
\midrule
MLP replacement & NARMA20 & $0.573\pm0.364$ & $0.711\pm1.174$ \\
 & NARMA30 & $0.489\pm0.398$ & $1.786\pm1.243$ \\
 & NARMA40 & $0.602\pm0.400$ & $3.330\pm1.081$ \\
\bottomrule
\end{tabular}
\end{table}

\FloatBarrier
\section*{Supplementary Note 16: Full-window generators, classical replacement, and quantum resources}
\refstepcounter{section}
\label{supp-sec:revision_classical_replacements}

We also evaluate two extensions that generate all circuit angles jointly from the complete recurrent hidden sequence $H=(\mathbf h_1,\ldots,\mathbf h_T)$. They are distinct from the original shared layer-wise angle map. In full-window LSTM-PQC, learned temporal weights form a summary,
\begin{equation}
\alpha_t=\frac{e^{a_t}}{\sum_{s=1}^{T}e^{a_s}},\qquad
\mathbf z=\sum_{t=1}^{T}\alpha_t\mathbf h_t,\qquad
\Theta=\operatorname{reshape}\!\left[\pi\tanh(A\mathbf z+\mathbf b)\right].
\label{supp-eq:revision_full_window_angles}
\end{equation}
The $T$ weights are shared across samples and initialized uniformly. The PQC returns ten final $Z$ expectations. A parameter-matched classical replacement receives the same $\mathbf z$ and replaces the angle generator and PQC together with a $16\to m\to10$ MLP, using a sigmoid hidden layer and linear output. The widths $m=157,220,283$ match total model counts within one parameter (Supplementary Table~\ref{supp-tab:revision_full_window_replacement}). Both models retain the scalar classical prediction from $\mathbf h_T$ and the same width-24 ReLU fusion head; all modules are jointly trained.

The LSTM-TT-PQC extension uses a tensor-train (TT) map of $\operatorname{vec}H$ directly as circuit angles, without an additional activation or scale. We compare it with task adaptations of TensorHyper-VQC~\cite{qi2026tensorhyper} and neural-network-encoded VQA~\cite{miao2024neural}. Both literature-based generators receive the full raw input window and retain the common width-16 LSTM classical branch and width-24 fusion head. TensorHyper and LSTM-TT-PQC use rank-2 TT maps with output bias and a trainable global-angle vector. Writing $k=T/5$, the input/output tensor modes are $(1,5,1,k)/(2,5,5,k)$ for TensorHyper and $(5,k,4,4)/(5,k,2,5)$ for LSTM-TT-PQC. The NN-encoded adaptation uses a 40-unit ReLU hidden layer, training-only dropout of 0.2, and a $6.3\,\mathrm{sigmoid}$ angle output. These comparisons transfer the published parameter-generation mechanisms to a common NARMA circuit and prediction scaffold; they do not reproduce the papers' original tasks.

All models use the NARMA protocol of Supplementary Note~\ref{supp-sec:revision_fusion_ablation}, with ten repetitions per task and the same data, common-module initial values, and minibatch order within a repetition. The full-window LSTM-PQC and LSTM-TT-PQC results use the first 100 epochs of a 300-epoch cosine schedule from 0.006 toward 0.0003. If $B$ is the number of updates per epoch, the zero-based update $u$ uses
\begin{equation}
\eta_u=0.0003+\frac{0.006-0.0003}{2}\left[1+\cos\!\left(\frac{\pi u}{300B-1}\right)\right],\qquad 0\leq u<100B.
\label{supp-eq:revision_cosine_schedule}
\end{equation}
The retained classical-replacement, TensorHyper, and NN-encoded results use fixed learning rate 0.003 for 100 epochs. Thus Supplementary Tables~\ref{supp-tab:revision_full_window_replacement} and~\ref{supp-tab:revision_four_generators} compare the listed architecture and optimization configurations. All ten repetitions enter the statistics, and every checkpoint is selected by validation MSE; no test-based subset of runs is selected.

\begin{table}[htbp]
\centering\small
\caption{Parameter-matched classical replacement of full-window LSTM-PQC. Test MSE is the mean $\pm$ sample standard deviation over ten paired repetitions; bold entries have the lower mean. Both retain the width-16 LSTM, learned temporal pooling, classical prediction and width-24 fusion head. All runs use 100 Adam epochs. LSTM-PQC uses the cosine schedule in Eq.~(\ref{supp-eq:revision_cosine_schedule}); the classical replacement uses fixed learning rate 0.003.}
\label{supp-tab:revision_full_window_replacement}
\begin{tabular}{llrr}
\toprule
Task & Model & Parameters & Test MSE ($\times 10^{-5}$) \\
\midrule
NARMA20 & Full-window LSTM-PQC ($\pi\tanh$) & 5,757 & $\mathbf{8.960 \pm 4.718}$ \\
 & Classical MLP replacement & 5,756 & $19.328 \pm 3.225$ \\
\midrule
NARMA30 & Full-window LSTM-PQC ($\pi\tanh$) & 7,467 & $\mathbf{7.107 \pm 4.040}$ \\
 & Classical MLP replacement & 7,467 & $21.347 \pm 2.535$ \\
\midrule
NARMA40 & Full-window LSTM-PQC ($\pi\tanh$) & 9,177 & $\mathbf{9.678 \pm 2.957}$ \\
 & Classical MLP replacement & 9,178 & $22.513 \pm 4.898$ \\
\bottomrule
\end{tabular}
\end{table}

The full-window quantum model has lower test MSE in all ten pairs for each task and reduces mean MSE by 53.64\%, 66.71\%, and 57.01\% relative to this parameter-matched replacement. LSTM-TT-PQC has the lowest mean error among the four quantum configurations in Supplementary Table~\ref{supp-tab:revision_four_generators}, with fewer parameters than temporally pooled LSTM-PQC. This supports combining recurrent sequence representations with a compact TT angle map under the reported settings. The replacement in Supplementary Table~\ref{supp-tab:revision_full_window_replacement} tests temporally pooled LSTM-PQC; it does not separately isolate the quantum contribution of LSTM-TT-PQC.

\begin{table}[htbp]
\centering\small
\caption{Full-window angle generators on NARMA. Entries are mean $\pm$ sample standard deviation over ten repetitions; bold identifies the lowest mean per task. Total trainable parameters include every module and are not matched across rows. LSTM-PQC and LSTM-TT-PQC use Eq.~(\ref{supp-eq:revision_cosine_schedule}); TensorHyper and NN-encoded VQA retain fixed learning rate 0.003. All models use 100 epochs and the same circuit resources within each task.}
\label{supp-tab:revision_four_generators}
\begin{tabular}{llrr}
\toprule
Task & Model & Parameters & Test MSE ($\times 10^{-5}$) \\
\midrule
NARMA20 & Full-window LSTM-PQC ($\pi\tanh$) & 5,757 & $8.960 \pm 4.718$ \\
 & TensorHyper (adapted) & 2,156 & $7.288 \pm 3.496$ \\
 & NN-encoded VQA (adapted) & 12,772 & $28.495 \pm 15.736$ \\
 & LSTM-TT-PQC & 2,204 & $\mathbf{2.408 \pm 0.749}$ \\
\midrule
NARMA30 & Full-window LSTM-PQC ($\pi\tanh$) & 7,467 & $7.107 \pm 4.040$ \\
 & TensorHyper (adapted) & 2,404 & $2.893 \pm 1.309$ \\
 & NN-encoded VQA (adapted) & 17,272 & $32.099 \pm 16.404$ \\
 & LSTM-TT-PQC & 2,500 & $\mathbf{1.255 \pm 0.448}$ \\
\midrule
NARMA40 & Full-window LSTM-PQC ($\pi\tanh$) & 9,177 & $9.678 \pm 2.957$ \\
 & TensorHyper (adapted) & 2,668 & $5.875 \pm 3.761$ \\
 & NN-encoded VQA (adapted) & 21,772 & $41.473 \pm 17.697$ \\
 & LSTM-TT-PQC & 2,828 & $\mathbf{2.699 \pm 1.120}$ \\
\bottomrule
\end{tabular}
\end{table}

All four quantum configurations use the same HE circuit per task: each layer applies $R_y(\theta_j)$ and $R_z(\theta_j/2)$ to each qubit, followed by a linear nearest-neighbor CNOT chain. A fixed $n$-qubit register therefore requires $2nT$ rotations and $(n-1)T$ CNOTs for a window of length $T$ (Supplementary Table~\ref{supp-tab:revision_quantum_resources}). All $Z_i$ readouts share one computational-basis measurement setting and can be estimated from the same $S$ shots per input. Training on hardware also requires angle-sensitivity measurements. The original layer-wise map has $n(h+1)$ trainable weights and biases, independent of $T$; the temporally pooled full-window extension instead has $1,482+171T$ total parameters at $h=16,n=10$. Fixed register width, local connectivity, and linear gate growth specify the logical resource scaling; usable window lengths on hardware depend on compiled depth, fidelity, coherence, and measurement precision.

\begin{table}[htbp]
\centering\small
\caption{Logical resources per forward quantum circuit for each full-window model. Layers are HE blocks, rather than hardware-compiled depth. Ten final $Z_i$ observables share one measurement setting.}
\label{supp-tab:revision_quantum_resources}
\begin{tabular}{lrrrrr}
\toprule
Task & Qubits & Layers & Rotations & CNOTs & Total gates \\
\midrule
NARMA20 & 10 & 25 & 500 & 225 & 725 \\
NARMA30 & 10 & 35 & 700 & 315 & 1,015 \\
NARMA40 & 10 & 45 & 900 & 405 & 1,305 \\
\bottomrule
\end{tabular}
\end{table}

\section*{Supplementary Note 17: Direct gradient scaling and induced entanglement}
\refstepcounter{section}
\label{supp-sec:revision_gradient_scaling}

We measure initialization-gradient statistics directly for the mixed-field spin-chain Hamiltonian and physical descriptors in Supplementary Note~\ref{supp-app:spin_vqe_diagnostics}. The HE circuit here has independent $R_Y$ and $R_Z$ angles and an ordered nearest-neighbor CNOT chain in each layer, starting from $|0\rangle^{\otimes N}$. At fixed $N$, all depths and methods share one Hamiltonian. The complete grid is $N\in\{4,8,12,16\}$ and $D\in\{4,8,16,24,32,48,64\}$, with 512 independent initializations per ensemble and setting. The MLP and LSTM generate accumulated $0.05\tanh(\cdot)$ increments, clipped to $[-\pi,\pi]$, with total trainable counts differing by less than 0.18\% (6,932/6,944 at $N=16$). The QNN reference samples $2ND$ independent angles uniformly from $[-\pi,\pi]$. Varying $D$ changes both circuit depth and the native generators' depth-dependent input descriptors and angle distributions.

We distinguish angle gradients $g_\theta=\nabla_\theta E$ from trainable-generator gradients $g_\phi=\nabla_\phi E$. Variance is taken across initializations for each fixed coordinate, with denominator 511. The primary coordinate is the $R_Y$ angle at zero-based indices $(D//2,N//2)$; we also use the mean coordinate-wise variance,
\begin{equation}
\overline V_\theta=\frac{1}{2ND}\sum_{j=1}^{2ND}\operatorname{Var}_{s}[(g_{\theta,s})_j],\qquad
\overline V_\phi=\frac{1}{P}\sum_{j=1}^{P}\operatorname{Var}_{s}[(g_{\phi,s})_j].
\label{supp-eq:revision_mean_gradient_variance}
\end{equation}
Here $P$ is the number of trainable parameters. Signed means and second moments are retained alongside variances. Reported gradients use total energy $E$; the corresponding energy-density statistics are also retained. Pointwise 95\% bootstrap intervals use 1,000 resamples of complete initialization rows. The calculations use exact state vectors, complex128 quantum states and float64 angle derivatives, without shot noise; generator parameters retain float32. Independent state and parameter-shift checks validate the measurements.

\begin{figure*}[htbp]
\centering
\includegraphics[width=0.92\textwidth]{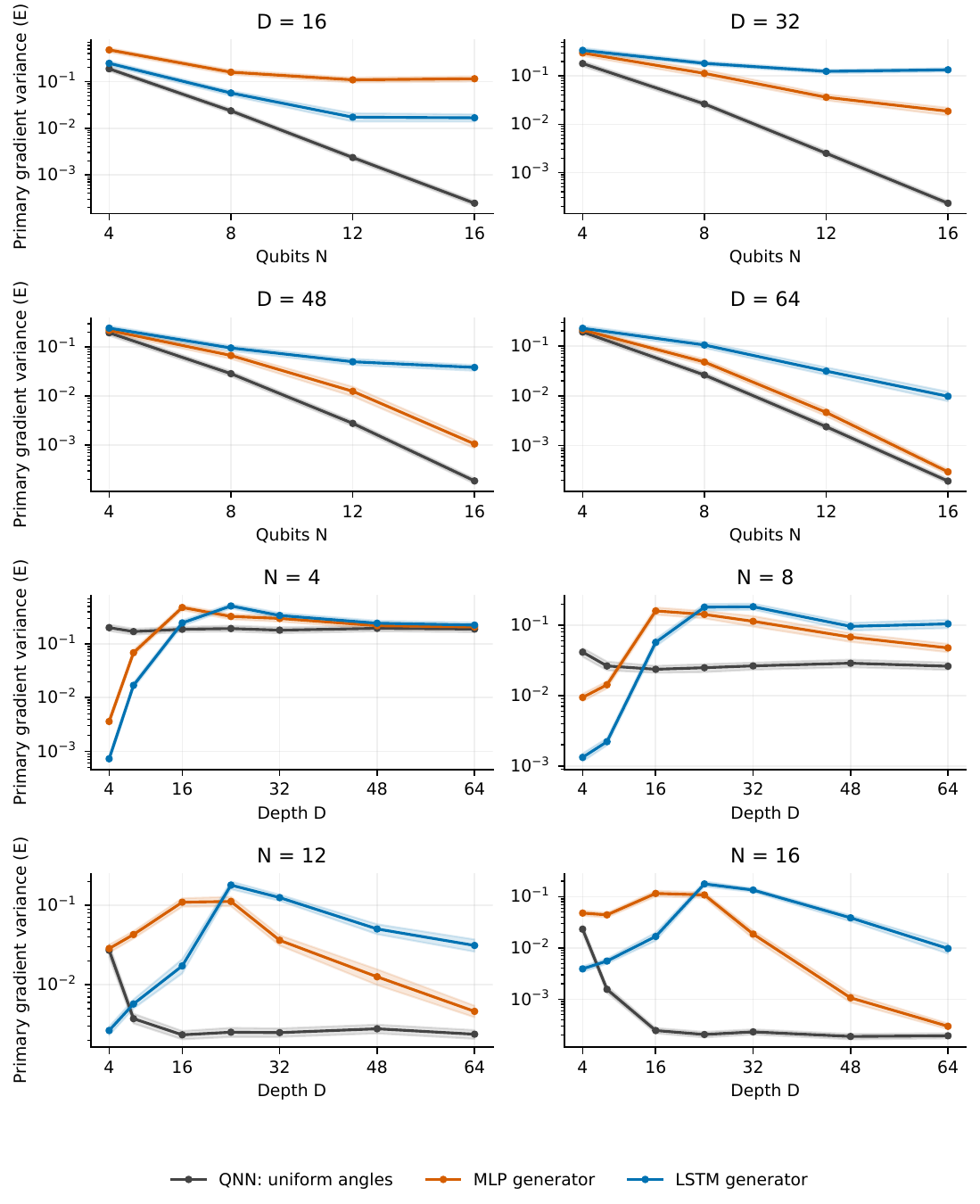}
\caption{Direct gradient-variance scaling in hardware-efficient spin-chain circuits. Upper panels show qubit scaling at four depths; lower panels show all seven depths at each qubit count. Each point includes 512 independent initializations; bands are pointwise 95\% bootstrap intervals. Gray, orange, and blue curves denote QNN, MLP, and LSTM, respectively. The plotted quantity is the derivative of total energy with respect to the prespecified central $R_Y$ angle. Its absolute layer position changes with depth. QNN uses independent uniform angles; MLP and LSTM use their native generated angle distributions.}
\label{supp-fig:revision_gradient_scaling}
\end{figure*}

At $D=64$, fits of $\log\operatorname{Var}(g_*)=a+bN$ over the four tested sizes give $b=-0.576$ $[-0.591,-0.561]$ for QNN, $-0.550$ $[-0.564,-0.534]$ for MLP, and $-0.266$ $[-0.286,-0.245]$ for LSTM (Supplementary Figure~\ref{supp-fig:revision_gradient_scaling}). At $N=16,D=64$, the LSTM/MLP variance ratio is 32.78 $[25.05,42.12]$ for the primary coordinate and 54.84 $[48.87,61.82]$ for $\overline V_\theta$. Increasing depth from 32 to 64 reduces $\overline V_\theta$ by factors of 4.19 and 84.05 for LSTM and MLP, respectively. These finite-grid measurements show reduced deep-circuit gradient suppression under the native recurrent parameterization.

Trainable-parameter gradients show the same retention across sizes: at $D=64$, LSTM's $\overline V_\phi$ is 1.436, 1.302, 1.244, and 1.293 for $N=4,8,12,16$, versus MLP's 4.499, 1.607, 0.227, and 0.05762. At 16 qubits, their 95\% intervals are $[1.181,1.399]$ and $[0.04930,0.06871]$. These parameterization-dependent statistics establish an observed finite-size improvement rather than an asymptotic absence of barren plateaus.

Replaying the same angles gives the entropy and gradient comparison in Supplementary Figure~\ref{supp-fig:revision_entropy_gradient}. At $N=16,D=64$, LSTM's mean final half-chain entropy is 5.604 bits $[5.519,5.686]$, versus MLP's 7.125 bits $[7.102,7.144]$, out of 8 bits. Within the LSTM ensemble, final entropy and the sample's mean squared angle gradient have Spearman correlation $-0.753$. This association can be positive at shallower depths, so low entropy alone is not a general trainability criterion.

An independent-layer control assembles each circuit from layer blocks drawn from separate generator initializations, preserving each layer's marginal distribution while removing cross-layer dependence. For LSTM at $N=16,D=64$, this raises entropy to 6.499 bits and reduces $\overline V_\theta$ to 0.008714 (Supplementary Table~\ref{supp-tab:revision_gradient_controls}). A separate calibration using 4,096 independent MLP and LSTM initializations per setting estimates one fixed RMS gain per layer and rotation type. Applying these gains to new MLP samples reproduces much of LSTM's entropy and gradient behavior. Angle amplitude and cross-layer dependence therefore both contribute to the observed statistics, consistent with the role of entanglement in gradient concentration~\cite{ortiz2021entanglement}. The controls identify properties of the induced angle ensemble rather than a unique causal role for a particular LSTM gate.

\begin{table}[htbp]
\centering\small
\caption{Initialization statistics at 16 qubits and 64 layers, with all 512 initializations per ensemble. The maximum half-chain entropy is 8 bits. Variances use total-energy gradients in angle and trainable-parameter space [Eq.~(\ref{supp-eq:revision_mean_gradient_variance})]. For QNN, $\phi=\theta$; independently sampled layer blocks have no single trainable generator. Network-gradient magnitudes depend on parameterization.}
\label{supp-tab:revision_gradient_controls}
\begin{tabular}{lrrr}
\toprule
Ensemble & Mean $S_{\mathrm{half}}$ (bits) & $\overline V_\theta$ & $\overline V_\phi$ \\
\midrule
QNN: uniform angles & 7.279 & $1.955\times 10^{-4}$ & $1.955\times 10^{-4}$ \\
MLP generator & 7.125 & $4.604\times 10^{-4}$ & $5.762\times 10^{-2}$ \\
LSTM generator & 5.604 & $2.525\times 10^{-2}$ & $1.293\times 10^{0}$ \\
Independent LSTM layers & 6.499 & $8.714\times 10^{-3}$ & n/a \\
Independent MLP layers & 7.278 & $1.688\times 10^{-4}$ & n/a \\
\bottomrule
\end{tabular}
\end{table}

\begin{figure*}[htbp]
\centering
\includegraphics[width=0.98\textwidth]{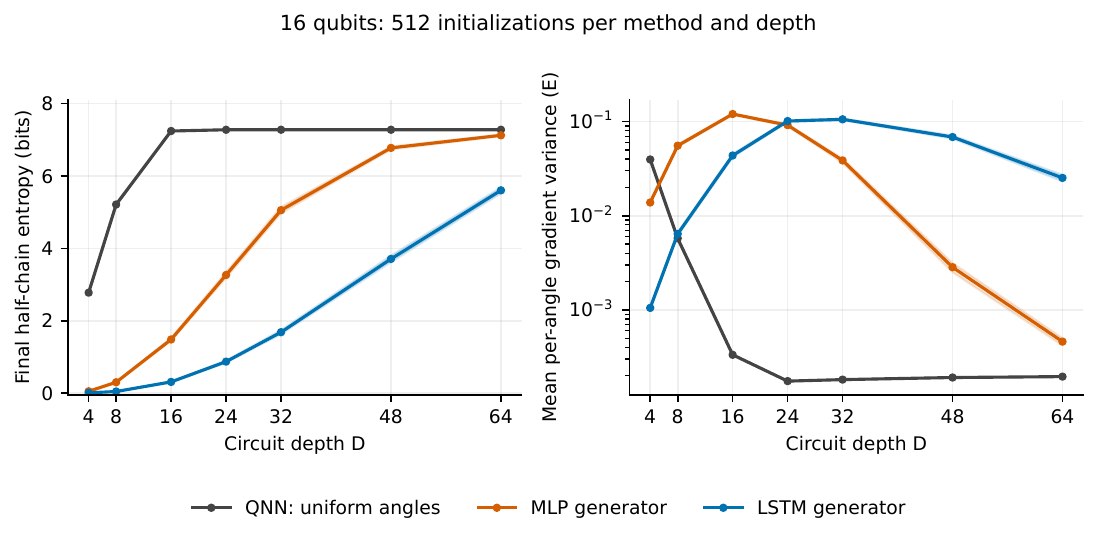}
\caption{Entanglement and gradient statistics from the same initialization samples at 16 qubits. Left: mean final half-chain entropy. Right: mean coordinate-wise angle-gradient variance, Eq.~(\ref{supp-eq:revision_mean_gradient_variance}). Each depth uses its own 512 initializations, rather than prefixes of a common trajectory. Gray, orange, and blue curves denote QNN, MLP, and LSTM, respectively. Shading gives pointwise 95\% bootstrap intervals.}
\label{supp-fig:revision_entropy_gradient}
\end{figure*}

\section*{Supplementary Note 18: Training trajectories and tangent geometry}
\refstepcounter{section}
\label{supp-sec:revision_training_geometry}

A separate experiment follows actual VQE training at $N\in\{8,16\}$ and $D\in\{16,32,64\}$, using the same Hamiltonians and HE ansatz as Supplementary Note~\ref{supp-sec:revision_gradient_scaling}. Five methods each have ten repetitions: uniform-angle QNN, native MLP and LSTM generators, an independently amplitude-calibrated MLP, and free angles initialized from each corresponding LSTM circuit. All 300 runs completed 500 Adam updates at 0.003 with global clipping at 0.5, minimizing total energy. New seeds are used for these training ensembles; MLP and LSTM seeds are independent, while the copied-angle control is paired with LSTM. All runs enter the statistics. Generator parameters retain float32, quantum calculations use complex128/float64, and matrix products use the highest available JAX precision. Independently calculated ground-state energies enter only the reported gaps.

\begin{figure*}[htbp]
\centering
\includegraphics[width=0.98\textwidth]{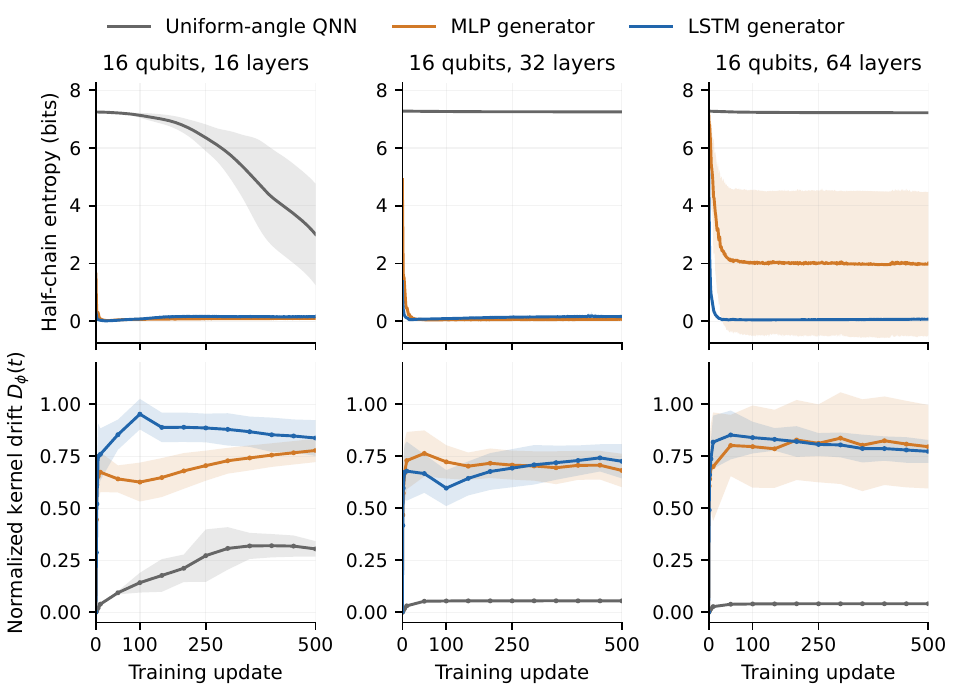}
\caption{Entanglement and tangent-kernel evolution during training at 16 qubits. Columns show three circuit depths. Upper panels give the final-state half-chain entropy at every update; lower panels give trace-normalized kernel drift at all 15 measured checkpoints. Gray, orange, and blue denote QNN, MLP, and LSTM, respectively; circular markers identify kernel checkpoints. Lines and shading show the mean and sample standard deviation across ten runs, without smoothing. Training uses Adam at 0.003 and global clipping at 0.5. These training ensembles have new seeds and are separate from the initialization study.}
\label{supp-fig:revision_training_dynamics}
\end{figure*}

Supplementary Table~\ref{supp-tab:revision_training_comparison} reports $\min_{0\leq t\leq500}E_t-E_{\rm gs}$. In all six settings, every LSTM minimum lies below every MLP minimum. At 16 qubits and 64 layers, mean gaps are $2.2889\pm0.0955$ and $10.4634\pm7.8950$, respectively. LSTM's mean final-state entropy falls from $5.293\pm1.025$ to $0.074\pm0.039$ bits during training, whereas MLP ends at $2.006\pm2.481$ bits. Uniform-angle QNN changes from $7.277\pm0.002$ to $7.221\pm0.005$ bits (Supplementary Figure~\ref{supp-fig:revision_training_dynamics}). At shallower depths MLP can reach lower entropy yet higher energy than LSTM, so entropy alone does not rank optimization quality.

\begin{table}[htbp]
\centering\small
\caption{Energy gap $\min_{0\leq t\leq500}E_t-E_{\rm gs}$ under 500 Adam updates, mean $\pm$ sample standard deviation over ten runs. Reduction compares group means. At 8 qubits MLP/LSTM have 6,406/6,416 parameters; at 16 qubits they have 6,932/6,944, differing by less than 0.18\%. Both are generators of the same quantum circuit; MLP here is not a purely classical predictor.}
\label{supp-tab:revision_training_comparison}
\begin{tabular}{rrrrr}
\toprule
Qubits & Layers & MLP generator & LSTM generator & Reduction \\
\midrule
8 & 16 & $0.605 \pm 0.024$ & $0.355 \pm 0.028$ & 41.3\% \\
8 & 32 & $0.806 \pm 0.066$ & $0.485 \pm 0.081$ & 39.8\% \\
8 & 64 & $3.731 \pm 2.496$ & $0.739 \pm 0.101$ & 80.2\% \\
16 & 16 & $2.159 \pm 0.030$ & $1.580 \pm 0.026$ & 26.8\% \\
16 & 32 & $2.317 \pm 0.051$ & $1.820 \pm 0.117$ & 21.4\% \\
16 & 64 & $10.463 \pm 7.895$ & $2.289 \pm 0.095$ & 78.1\% \\
\bottomrule
\end{tabular}
\end{table}

Following the quantum neural tangent-kernel perspective~\cite{liu2022representation}, let $\theta=\mathcal G_\phi(z)$ for fixed physical input features $z$, let $o(\theta)$ collect Hamiltonian Pauli expectation values, and write $E=c^{\mathsf T}o$. With $G_\theta=\partial o/\partial\theta$ and $J_g=\partial\mathcal G_\phi/\partial\phi$,
\begin{equation}
G_\phi=G_\theta J_g,\qquad K_\theta=G_\theta G_\theta^{\mathsf T},\qquad
K_\phi=G_\theta J_gJ_g^{\mathsf T}G_\theta^{\mathsf T}.
\label{supp-eq:revision_tangent_geometry}
\end{equation}
For each model and checkpoint, $K_\theta$ and $K_\phi$ are evaluated at identical circuit angles, holding the state and entropy fixed. This isolates the generator Jacobian's effect within that model; it does not impose a common quantum state across the differently initialized MLP and LSTM generators. At $N=16,D=64$, the initial cosine between $g_\theta$ and $J_gJ_g^{\mathsf T}g_\theta$ is $0.585\pm0.067$ for LSTM, and the trace-normalized energy-direction fraction increases by a factor of $1.686\pm0.295$ (Supplementary Table~\ref{supp-tab:revision_kernel_geometry}). Thus the induced angle-space update changes direction and relative weighting beyond a scalar gradient rescaling.

Following the path-kernel viewpoint~\cite{incudini2023path}, we calculate an observable tangent-Gram path average and trace-normalized drift,
\begin{equation}
\overline K_\phi=\frac{1}{11}\sum_{k=0}^{10}K_\phi(50k),\qquad
D_\phi(t)=\left\|\frac{K_\phi(t)}{\operatorname{tr}K_\phi(t)}-\frac{K_\phi(0)}{\operatorname{tr}K_\phi(0)}\right\|_{\rm F}.
\label{supp-eq:revision_path_geometry}
\end{equation}
All 300 path averages use these same eleven checkpoints; extra measurements at updates 1, 2, 5, and 10 give 4,500 kernel checkpoints in total. At $N=16,D=64$, the final drift is $0.773\pm0.055$ for LSTM, $0.796\pm0.201$ for MLP, and $0.0403\pm0.0009$ for QNN. The generator kernels therefore evolve substantially during optimization. The path-average magnitude alone does not predict the energy ranking: $c^{\mathsf T}\overline K_\phi c$ is $2325\pm1018$ for LSTM and $7141\pm6955$ for MLP. Checks of $\Delta E\simeq c^{\mathsf T}G_\phi\Delta\phi$ against actual Adam increments show finite-step residuals; these kernels characterize local geometry and its evolution rather than supplying an Adam convergence formula.

\begin{table}[htbp]
\centering\small
\caption{Same-state kernel geometry at 16 qubits and 64 layers, mean $\pm$ sample standard deviation over ten runs. At initialization, $\rho_0=\cos(g_\theta,J_gJ_g^{\mathsf T}g_\theta)$ and $a_0=(c^{\mathsf T}K_\phi c/\operatorname{tr}K_\phi)/(c^{\mathsf T}K_\theta c/\operatorname{tr}K_\theta)$. Kernel drift is defined in Eq.~(\ref{supp-eq:revision_path_geometry}). Within each model, the two kernels use the same saved angles.}
\label{supp-tab:revision_kernel_geometry}
\begin{tabular}{lrrr}
\toprule
Parameterization & $\rho_0$ & $a_0$ & $D_\phi(500)$ \\
\midrule
Uniform-angle QNN & $1.000 \pm 0.000$ & $1.000 \pm 0.000$ & $0.040 \pm 0.001$ \\
MLP generator & $0.357 \pm 0.143$ & $1.301 \pm 0.471$ & $0.796 \pm 0.201$ \\
LSTM generator & $0.585 \pm 0.067$ & $1.686 \pm 0.295$ & $0.773 \pm 0.055$ \\
\bottomrule
\end{tabular}
\end{table}

The copied-initial-angle control distinguishes the initial circuit from continued recurrent constraints (Supplementary Table~\ref{supp-tab:revision_common_start}). At $N=16,D=64$, LSTM has lower energy in all ten pairs at update 25, but free-angle optimization has lower energy in all ten at update 500. Across all six settings, free optimization from the LSTM initial angles attains lower minimum and final energies in all 60 pairs. Equal Adam settings produce different angle-space steps under the two parameterizations. The native-generator comparison establishes improved training relative to the matched MLP; the common-start control limits a stronger attribution of that advantage to continued recurrence alone.

\begin{table}[htbp]
\centering\small
\caption{Optimization from identical LSTM-generated initial angles at 16 qubits and 64 layers. Entries are $E_t-E_{\rm gs}$, mean $\pm$ sample standard deviation over ten paired runs. Free-angle optimization copies each initial angle tensor exactly, then updates those angles directly. LSTM wins count pairs with lower LSTM energy at the stated update. Both use the same Adam settings, which do not imply equal steps in angle space.}
\label{supp-tab:revision_common_start}
\begin{tabular}{rrrr}
\toprule
Update & LSTM generator & Free-angle optimization & LSTM wins \\
\midrule
25 & $3.003 \pm 0.275$ & $7.946 \pm 3.047$ & 10/10 \\
50 & $2.725 \pm 0.177$ & $3.104 \pm 1.362$ & 6/10 \\
500 & $2.342 \pm 0.101$ & $0.127 \pm 0.070$ & 0/10 \\
\bottomrule
\end{tabular}
\end{table}

\FloatBarrier

\end{document}